\documentclass[aps,prx,floatfix,reprint,superscriptaddress,longbibliography]{revtex4-2}
\usepackage{amsmath,amssymb,bm}
\usepackage{physics}
\usepackage{xcolor}
\usepackage{graphicx}
\usepackage{array}
\definecolor{navyblue}{RGB}{0,0,128}
\usepackage[colorlinks=true,linkcolor=navyblue,citecolor=navyblue,urlcolor=navyblue]{hyperref}

\let\U\relax

\def\qq{\mathbf{q}}
\def\pp{\mathbf{p}}
\def\PP{\mathbf{P}}

\def\RR{\mathbf{R}}
\def\rr{\mathbf{r}}
\def\KK{\mathbf{K}}
\def\aa{\mathbf{a}}
\def\abs#1{\left|{#1}\right|} 

\def\bs#1{\boldsymbol{#1}}%
\def\e#1{\mathrm{e}^{#1}}%

\newcolumntype{P}[1]{>{\raggedleft\arraybackslash}p{#1}}
\newcolumntype{R}[1]{>{\centering\arraybackslash}p{#1}}

\newcommand{\ii}{\mathrm{i}}

\renewcommand{\Re}{\mathop{\mathrm{Re}}}

\newcommand{\U}{\mathrm{U}}

\let\oldAA\AA
\renewcommand{\AA}{\text{\normalfont\oldAA}}

\renewcommand{\Tr}{\mathop{\mathrm{Tr}}}

\newcommand{\diag}{\text{diag}}

\newcommand{\eqnref}[1]{Eq.\,\eqref{#1}}
\newcommand{\figref}[1]{Fig.\,\ref{#1}}
\newcommand{\tabref}[1]{Tab.\,\ref{#1}}

\newcommand{\bk}{\mathbf{k}}
\newcommand{\bq}{\mathbf{q}}
\newcommand{\bG}{\mathbf{G}}
\newcommand{\bQ}{\mathbf{Q}}
\newcommand{\bkbar}{\bar{\mathbf{k}}}
\newcommand{\bqbar}{\bar{\mathbf{q}}}

\renewcommand{\Tr}{\mathop{\mathrm{Tr}}}

\newcommand{\Ry}{\mathrm{Ry}} %
\newcommand{\mRy}{\,\mathrm{mRy}}

\newcommand{\FF}{\mathcal{F}} %
\newcommand{\mucr}{\mu_{\mathrm{cr}}} %
\newcommand{\Auc}{A_{\mathrm{uc}}} %
\newcommand{\Nuc}{N_{\mathrm{uc}}} %
\newcommand{\dWC}{\mathrm{dWC}}

\graphicspath{{figures/}}

\graphicspath{{figures/}}

\usepackage{enumitem}

\usepackage[normalem]{ulem}
\definecolor{revpurple}{RGB}{128,0,170}
\definecolor{REVPURPLE}{RGB}{128,0,170} %

\newcommand{\SMfigPhonons}{S3}
\newcommand{\SMfigCriterion}{S2}

\newcommand{\SMsecModel}{I}
\newcommand{\SMsecHFB}{II}

\makeatletter
\def\@author@join@#1#2#3{%
  \def\@author{{#1}{#2\ss@authornote{#3}}}%
}
\protected\def\ss@authornote#1{%
  \ss@noteseparator
  \frontmatter@footnote{#1}%
  \def\ss@noteseparator{\textsuperscript{,}}%
}
\def\doauthor#1#2#3{%
  \ignorespaces#1\unskip\@listcomma
  \begingroup
    #3%
  \def\ss@notes{#2}%
  \ifx\ss@notes\@empty
    \endgroup{}{}%
  \else
    \endgroup{\comma@space}{}%
    \begingroup
      \let\ss@noteseparator\@empty
      #2%
    \endgroup
  \fi
  \space\@listand
}
\makeatother

\usepackage{etoolbox}
\makeatletter
\def\l@subsubsection#1#2{}
\newcommand{\SMtocoff}{\let\SMsavedcontentsline\contentsline\def\contentsline##1##2##3##4{}}
\newcommand{\SMtocon}{\let\contentsline\SMsavedcontentsline}
\makeatother

\begin{document}

\title{{Excitonic Supersolidity Driven by Quantum Geometry}}

\author{Wangqian Miao}
\thanks{These authors contributed equally to this work.}
\email{wqmiao@psu.edu}
\affiliation{Department of Physics, The Pennsylvania State University, University Park, Pennsylvania 16802, USA}
\affiliation{Center for Theory of Emergent Quantum Matter,
The Pennsylvania State University, University Park, Pennsylvania 16802, USA}

\author{Mu-Yang Chen}
\thanks{These authors contributed equally to this work.}
\email{mvc6739@psu.edu}
\affiliation{Department of Physics, The Pennsylvania State University, University Park, Pennsylvania 16802, USA}

\author{Ambuj Jain}
\affiliation{Department of Physics and Astronomy, University of Kentucky, Lexington, Kentucky 40506-0055, USA}

\author{Binghai Yan}
\affiliation{Department of Physics, The Pennsylvania State University, University Park, Pennsylvania 16802, USA}
\affiliation{Center for Theory of Emergent Quantum Matter,
The Pennsylvania State University, University Park, Pennsylvania 16802, USA}

\author{Chao-Xing Liu}
\email{cxl56@psu.edu}
\affiliation{Department of Physics, The Pennsylvania State University, University Park, Pennsylvania 16802, USA}
\affiliation{Center for Theory of Emergent Quantum Matter,
The Pennsylvania State University, University Park, Pennsylvania 16802, USA}

\date{\today}

\begin{abstract}
A supersolid is a quantum crystal that supports superfluid flow. Although realized in ultracold atomic gases after decades of searches in solid helium, this phase remains elusive in electronic materials. Here, we propose a route to excitonic supersolidity in electron--hole bilayers where the electron band carries nontrivial quantum geometry. In a parent dipolar Wigner crystal, this band geometry favors delocalized exciton vacancies that form spontaneously and Bose-condense into a supersolid. The resulting phase has lower energy than the competing uniform exciton condensate and the commensurate dipolar crystal. It retains crystalline order while developing excitonic coherence and positive counterflow superfluid stiffness. We find two distinct supersolids, with condensate quasimomentum at either the Brillouin-zone center $\Gamma$ or a corner $K$, where the $K$ supersolid is chiral and carries total angular momentum $-\hbar$. The collective-mode spectrum of the supersolid exhibits three gapless Goldstone modes, in contrast to one in the uniform exciton condensate and two in the parent dipolar Wigner crystal. We suggest dual-gated rhombohedral graphene/transition-metal dichalcogenide bilayers and charge-transfer heterostructures as two classes of candidate experimental platforms. These findings open a route to exploring how coherent defects influence the dynamics and melting of quantum crystals, as well as their potential in quantum technologies.
\end{abstract}
\maketitle
\addtocontents{toc}{\protect\SMtocoff}

\section{Introduction}
\label{sec:intro}

Must a quantum crystal melt before its constituents can flow without dissipation? For over half a century, this question has driven the search for a supersolid, a phase in which crystalline order coexists with superfluidity~\cite{Boninsegni2012,Recati2023}. Early theories proposed a defect-driven route in bosonic crystals, in which mobile zero-point vacancies or interstitials Bose-condense without melting the lattice~\cite{Andreev1969,Chester1970,Prokofev2005}. Predictions of nonclassical rotational inertia~\cite{Leggett1970} motivated decades of torsional-oscillator experiments in solid helium~\cite{KimChan2004,Eyal2016}, but a supersolid phase has not been established in this system~\cite{DayBeamish2007,KimChan2012,Boninsegni2012}. Clean realizations instead emerged in ultracold atomic gases~\cite{Leonard2017,Li2017}, most notably in dipolar quantum gases, where interparticle interactions alone drive spontaneous density modulations alongside global phase coherence~\cite{Bottcher2019,Tanzi2019,Chomaz2019,Norcia2021,He2025_Stripe2D}. Extending supersolidity to electronic systems, however, raises a basic question for the defect-condensation picture: how can defects in a fermionic crystal condense to establish superfluid coherence?

\begin{figure*}[!t]
\includegraphics[width=\textwidth]{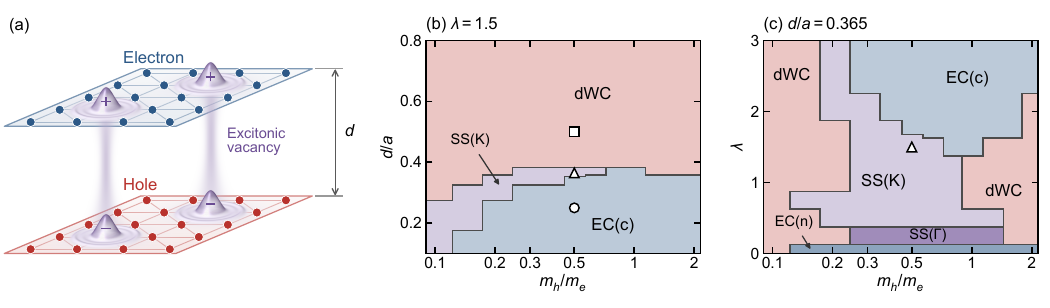}
\caption{{Electron--hole bilayer concept and phase diagram.
(a) Triangular electron and hole layers separated by $d$.
Wave packets depict mobile vacancies, with charges $+e$ and $-e$ relative to the respective crystalline backgrounds. Shaded columns illustrate their binding into interlayer excitonic vacancies.
(b,c) Phase diagrams at $\lambda=1.5$ and at $d/a=0.365$.
Colors indicate the lowest-energy phase at each sampled point: EC($n$) and EC($c$) are the uniform condensates with $J_{\rm int}=0$ and $J_{\rm int}=-\hbar$ (Sec.~\ref{sec:condensate-orbital}), and SS($\Gamma$) and SS($K$) the supersolids with condensate quasimomentum $\Gamma$ and $K$, respectively.
The circle, triangle, and square at $m_h/m_e=0.5$ mark the EC, {SS($K$)}, and dWC states of Fig.~\ref{fig:modes}(a--c). The triangle is also the representative state studied in Fig.~\ref{fig:texture}.
The calculation uses an $18\times18$ $k$-mesh.
}}
\label{fig:setup}
\end{figure*}

Electron--hole bilayers have long been studied for exciton condensation~\cite{Lozovik1975,Lozovik1976,Zhu1995,Butov2004Review,Snoke2011,Eisenstein2004}. Interlayer attraction binds electrons and holes into spatially indirect excitons, and residual dipolar repulsion leads to a competition between an exciton condensate (EC) and a dipolar Wigner crystal (dWC)~\cite{DePalo2002,NashabehFu2026,Jain2026_Roton}, with an excitonic supersolid (SS) proposed between them~\cite{Joglekar2006,Ye2010,Conti2023,Conti2026,DaiFu2024,DasSarmaChou2026}. In semiconductor quantum wells, experiments have observed spontaneous coherence~\cite{High2012} and signatures of condensation~\cite{Fukuzawa1990,Butov1994,Alloing2014}, but recombination, screening, and disorder make coherent phases hard to stabilize~\cite{SaberiPouya2020,Conti2021}. 
Although excitonic supersolidity has recently been demonstrated in an imposed electrostatic lattice~\cite{Morin2025}, stabilizing it in an electron–hole bilayer without an external periodic potential remains difficult~\cite{Jain2026_Roton}.

Recent experiments in van der Waals heterostructures motivate approaching this challenge from the crystalline side. In two-dimensional (2D) electron--hole bilayers, measurements in the strongly correlated regime have revealed excitonic insulators~\cite{Ma2021}, perfect Coulomb drag~\cite{NguyenEtAl2025Science, Qi2025_ExcitonTransport}, evidence of coherent excitonic phases~\cite{Wang2019_ExcitonCondensation, Zeng2026}, and moiré exciton crystals~\cite{Qi2026,Guo2026}.
In parallel, transport and scanning tunneling microscopy (STM) measurements in rhombohedral multilayer graphene show that mobile carriers can coexist with electronic charge order~\cite{Han2026_MetallicWC,Zhou2026_CompetingOrders,Sun2026_RealSpace}. Such metallic electronic crystals can arise through self-doping, where the lattice constant adjusts at fixed carrier density to generate mobile vacancies or interstitials~\cite{Bernu2008,Bernu2011,Kim2024,Dong2026,Feng2026}. Nontrivial band geometry can favor this self-doping instability, as shown in rhombohedral graphene multilayers and the $\lambda$-jellium model~\cite{Dong2026,Feng2026,Soejima2025}. Unlike the bosonic defects in the early defect-condensation picture~\cite{Andreev1969,Chester1970}, these fermionic vacancies cannot condense individually and need pairing~\cite{MiaoHuang2026_Cooper,Desrochers2026_Superconductivity,Hofmann2023,Zhang2026_Goldstone}. In a 2D electron--hole bilayer, interlayer attraction naturally binds mobile electron and hole vacancies into neutral excitonic pairs, which can Bose-condense without melting the underlying crystal.

Here, we investigate this defect-condensation route to excitonic supersolidity in a bilayer system comprising electrons in a band with nontrivial quantum geometry ($\lambda$-jellium) and holes in a conventional parabolic band, at equal carrier densities and interlayer separation $d$. Figure~\ref{fig:setup}(a) illustrates the physical mechanism, which starts from Wigner crystals in both layers. Quantum geometry in the electron layer can favor a lattice constant smaller than that of a fully filled one-particle-per-site crystal~\cite{Dong2026,Feng2026}, and interlayer attraction locks the hole crystal to the same periodicity. At fixed carrier densities, this compressed shared lattice leaves matching vacancies in both layers. Carrying opposite effective charges relative to their crystalline backgrounds, electron and hole vacancies bind into neutral dipolar pairs, which we term excitonic vacancies of the underlying dWC. Quantum geometry can also favor the delocalization of these neutral bosons, thereby facilitating their Bose condensation without melting the crystal~\cite{Hu2022_QMEC,Verma2024_GeomStiffness}. The resulting supersolid is energetically favored when the energy gained from interlayer binding and condensation outweighs the cost of lattice compression and vacancy formation.

Using self-consistent Hartree--Fock--Bogoliubov (HFB) theory and its time-dependent extension (TDHFB), we map out the zero-temperature phase diagram and collective excitations. Our main findings are as follows:

\begin{enumerate}[label=(\roman*),leftmargin=*]
\item \emph{Supersolid phase in the phase diagram.} Our self-consistent HFB phase diagram reveals the SS phases between the uniform EC and the commensurate dWC over a finite window of quantum-geometry parameter $\lambda$, the hole-to-electron mass ratio $m_h/m_e$, and the layer separation $d$ [Figs.~\ref{fig:setup}(b,c)]. In this phase, bound electron--hole vacancies condense within an incommensurate crystal, establishing coherence while preserving crystalline order. Its positive counterflow superfluid stiffness demonstrates phase rigidity against small twists [Fig.~\ref{fig:texture}(b)] (Secs.~\ref{sec:phase} and~\ref{sec:emergence}).

\item \emph{Quantum-geometry mechanism.} Electron-band quantum geometry plays two complementary roles in stabilizing supersolidity. First, it reshapes the crystal-band dispersion to lower the formation energy of excitonic vacancies, thereby favoring self-doping of the parent dWC. Second, the quantum metric [Fig.~\ref{fig:states}(e)] and Berry curvature are concentrated in the electron vacancy states. This concentration supports a picture in which the vacancies resist localization and remain available for condensation (Sec.~\ref{sec:quantum-geometry-HFB-spectrum}).

\item \emph{Thermodynamic criterion to form supersolid.} We derive a fixed-density instability criterion for the commensurate dWC from the initial slope of the SS energy with respect to vacancy fraction. A negative slope signals condensation of dilute excitonic vacancies. Evaluating this criterion independently from the dWC chemical potential and TDHFB pair-removal spectrum reproduces the dWC--SS transition boundary [Fig.~\ref{fig:criterion}(a) and Sec.~\ref{sec:vacancy-self-doping}].

\item \emph{Condensate quasimomentum.} The phase diagram hosts the SS phases with condensate quasimomentum at either $\Gamma$ or $K$, labeled as SS($\Gamma$) or SS($K$) in Figs.~\ref{fig:setup}(b,c). In the representative SS($K$) state, the momentum mismatch between the electron vacancy pocket near $\Gamma$ and the hole vacancy pockets near $K$ and $K'$ selects condensation at $K$ (or $K'$) [Figs.~\ref{fig:states}(d,e)]~\cite{Fulde1964,Larkin1964}. The condensate therefore develops a three-sublattice phase pattern, while the carrier densities and the order-parameter magnitude retain the primitive lattice periodicity [Figs.~\ref{fig:texture}(e--h)] (Secs.~\ref{sec:emergence} and~\ref{sec:condensate-orbital}).

\item \emph{Chiral exciton condensation.} At large $\lambda$, the uniform EC is chiral with internal angular momentum $-\hbar$, and the same chiral component dominates the on-site internal structure of SS($K$). Together with the orbital character and crystal symmetries, this chirality constrains the order-parameter zeros and phase windings within each unit cell of SS($K$) [Figs.~\ref{fig:texture}(e--h) and Sec.~\ref{sec:condensate-orbital}].

\item \emph{Goldstone modes and dynamical stability.} TDHFB calculations reveal three gapless Goldstone modes in the SS, from the breaking of excitonic $\U(1)$ symmetry and two continuous translation symmetries, in contrast to one in the EC and two in the dWC [Fig.~\ref{fig:modes}]. The SS is locally dynamically stable: the TDHFB energy Hessian is positive definite at all sampled momenta apart from the three Goldstone modes [Sec.~\ref{sec:modes}].
\end{enumerate}

The vacancy-condensation mechanism established here differs from earlier theoretical proposals~\cite{Joglekar2006,Ye2010,Conti2023,Conti2026,DaiFu2024,DasSarmaChou2026} and a recent experiment with an imposed lattice~\cite{Morin2025}. An early qualitative study anticipated an excitonic supersolid between the uniform condensate and the crystal~\cite{Joglekar2006}, but did not identify the microscopic role of vacancies.
Subsequent theories treated bound electron--hole pairs as effective bosonic particles with strong short-range repulsion~\cite{Conti2023,Conti2026}, a starting point also used to study supersolidity in helium and ultracold atomic gases~\cite{Chester1970,Roccuzzo2019}. These proposals describe a commensurate supersolid with one exciton per lattice site, where coherence does not require a finite vacancy density. Our theory instead identifies electron-band quantum geometry as a key ingredient that favors the formation and condensation of bosonic excitonic vacancies in an {\it incommensurate} electronic crystal. Moreover, we retain electrons and holes as microscopic degrees of freedom in the HFB theory without assuming preformed excitons as individual bosonic particles. This treatment allows us to examine the competition between interlayer binding and crystallization as the layer separation and band geometry vary. Unlike the experiment of Ref.~\cite{Morin2025}, where crystalline order is imposed externally and coherence relies on photon-mediated long-range hopping, here crystalline order arises spontaneously from interactions and excitonic coherence emerges through self-doping.

The paper is organized as follows. Section~\ref{sec:bilayer-phase} introduces the bilayer model and HFB framework, presents the phase diagram, and demonstrates the emergence and stability of the {SS} phase. Section~\ref{sec:criterion} develops the vacancy-condensation mechanism and its thermodynamic criterion, elucidates the role of quantum geometry through an analysis of the HFB band spectrum, and also discusses the orbital structure and the quasimomentum of the condensate. It concludes with a TDHFB analysis of the gapless collective modes and local dynamical stability. Section~\ref{sec:discussion} discusses experimental signatures and candidate material platforms. More derivations and numerical results are provided in the Supplemental Material (SM)~\cite{SM}.

\section{\texorpdfstring{Quantum-Geometric Electron--Hole Bilayer}{Quantum-Geometric Electron--Hole Bilayer}}
\label{sec:bilayer-phase}

\subsection{Model setup}
\label{sec:model}

As illustrated in Fig.~\ref{fig:setup}(a), we consider an electron--hole bilayer with interlayer spacing $d$. Interlayer tunneling and electron--hole recombination are absent, so the two layers are coupled through Coulomb attraction and carrier number in each layer is separately conserved. Assuming a single spinless fermionic species per layer at matched density $n$, the Hamiltonian is given by
\begin{align}
H={}&{H_e}+{H_h}+{H_{eh}}, \label{eq:H}\\
{H_e}={}&\sum_{\bk}\frac{\hbar^2k^2}{2m_e}{e^\dagger_{\bk}e_{\bk}}
+\frac{1}{2S}\sum_{\bq}v_0(q):\!{\rho_e}(\bq){\rho_e}(-\bq)\!:, \notag\\
{H_h}={}&\sum_{\bk}\frac{\hbar^2k^2}{2m_h}{h^\dagger_{\bk}h_{\bk}}
+\frac{1}{2S}\sum_{\bq}v_0(q):\!{\rho_h}(\bq){\rho_h}(-\bq)\!:, \notag\\
{H_{eh}}={}&-\frac{1}{S}\sum_{\bq}v_1(q){\rho_h}(\bq){\rho_e}(-\bq), \notag
\end{align}
where $e_{\bk}$ and $h_{\bk}$ annihilate an electron and a positively charged hole with momentum $\bk$, respectively. $S$ is the sample area, and $m_e$ and $m_h$ are the electron and hole effective masses. Colons denote normal ordering with respect to the electron--hole vacuum. The hole layer is an ordinary parabolic band with density operator ${\rho_h}(\bq)=\sum_{\bk}{h^\dagger_{\bk+\bq}h_{\bk}}$. The electron layer is the lower energy band of the $\lambda$-jellium model~\cite{Soejima2025}. Its dispersion is also parabolic, but its Bloch states carry a two-component spinor, which enters the projected density operator through a form factor (SM Sec.I.B~\cite{SM}):
\begin{equation}
\begin{aligned}
&{\rho_e}(\bq)=\sum_{\bk}\FF(\bk+\bq,\bk)\,{e^\dagger_{\bk+\bq}e_{\bk}},\\
&\FF(\bk',\bk)=u^\dagger(\bk')u(\bk),\\
&u(\bk)=\frac{1}{\sqrt{1+\lambda^2a^2k^2}}
\begin{pmatrix}1\\ \lambda a\,(k_x+\ii k_y)\end{pmatrix},
\end{aligned}
\label{eq:spinor}
\end{equation}
where the upper and lower components of $u(\bk)$, denoted as $u_0(\bk)$ and $u_1(\bk)$, are the amplitudes of the electron $s$ and $p_x-\ii p_y$ orbitals, denoted as $s_e$ and $p_{-,e}$, respectively.
Here $a$ is the characteristic interparticle distance, which we use as the unit of length $a=1/\sqrt{\pi n}$ with carrier density $n$ in each layer. The dimensionless quantum-geometry parameter $\lambda$ controls the momentum dependence of the electron-band Bloch spinor and thereby its quantum geometry. In particular, it sets the momentum scale $1/(\lambda a)$ over which the electron-band Berry curvature is concentrated. For nonzero $\lambda$, the $\lambda$-jellium model of electron bands explicitly breaks time-reversal symmetry. Energies are measured in units of the effective Rydberg energy $\Ry=\hbar^2/(2m_ea_B^{*2})$, where $a_B^*=\epsilon_r\hbar^2/(m_ee_C^2)$ is the effective Bohr radius, $e_C^2=e^2/(4\pi\epsilon_0)$, and $r_s^e=a/a_B^*$. The hole layer has the same density, but its own interaction parameter is $r_s^h=(m_h/m_e)\,r_s^e$: a light hole (small $m_h$) is closer to the liquid--crystal boundary of its layer. The intralayer and interlayer Coulomb interactions $v_0(q)$ and $v_1(q)$ take the gate-screened form (SM Sec.~\SMsecModel.A~\cite{SM}). Throughout the paper, we choose $r_s^e=20$. The model is then specified by the quantum-geometry parameter $\lambda$, the mass ratio $m_h/m_e$, and the layer separation $d/a$.

The lattice constant of the electronic crystal is determined self-consistently by minimizing the energy at a fixed carrier density $n$. For the triangular lattice, we denote the nearest-neighbor lattice spacing by $a_c$ and choose the primitive vectors as $\aa_1=a_c\left(1/2,-\sqrt3/2\right)$, $\aa_2=a_c\left(1/2,\sqrt3/2\right)$. The corresponding unit-cell area is $\Auc=(\sqrt{3}/2)\,a_c^2$. Each layer holds $\nu=n\Auc$
carriers per unit cell. At fixed carrier density $n$, $\nu=1$ corresponds to one carrier per site, whereas $\nu<1$ describes a crystal with vacancy fraction $x=1-\nu$ in each layer. We consider electron and hole crystals with the same lattice periodicity, favored by the interlayer attraction. Their equal carrier densities then imply equal vacancy fractions. We treat $\nu$ as a variational parameter and minimize the energy per electron--hole pair, $\mathcal{E}=E/N$, where $E$ is the total energy and $N=nS$ is the number of pairs.

\subsection{\texorpdfstring{Hartree--Fock--Bogoliubov theory and its time-dependent extension}{Hartree--Fock--Bogoliubov theory and its time-dependent extension}}
To treat crystalline order and interlayer excitonic coherence on an equal footing, we employ self-consistent HFB theory in a folded plane-wave basis~\cite{Bernu2008,jain_huang2025,Guo2025_AHC,Lu2026_GWmoire}, as in our companion work~\cite{Jain2026_Roton}. We further consider a nonzero condensate quasimomentum $\PP$, defined modulo reciprocal lattice vectors of the crystal, which enters through the Nambu spinor
\begin{equation}
\Psi_{\bkbar,\alpha\bG}=
\begin{cases}
e_{\bkbar+\bG+\PP/2},&\alpha=e,\\
h^\dagger_{-\bkbar+\bG+\PP/2},&\alpha=h,
\end{cases}
\label{eq:basis}
\end{equation}
where $\bkbar$ lies in the first Brillouin zone and $\bG$ runs over the $N_G$ retained reciprocal lattice vectors in each layer (Sec.II.A in SM~\cite{SM}). The generalized density matrix $\Gamma_{\alpha\bG,\beta\bG'}(\bkbar)=\langle \Psi^\dagger_{\bkbar,\beta\bG'}\Psi_{\bkbar,\alpha\bG}\rangle$ has the block form (SM Sec.II.B~\cite{SM})
\begin{equation}
\Gamma(\bkbar)=
\begin{pmatrix}
\rho^e(\bkbar)&\Phi(\bkbar)\\
\Phi^\dagger(\bkbar)&I-[\rho^h(-\bkbar)]^{\mathrm{T}}
\end{pmatrix},
\label{eq:nambu-blocks}
\end{equation}
where $\rho^e$ and $\rho^h$ are the electron and hole density matrices and the anomalous block $\Phi$ describes excitonic coherence. Here and below, we suppress the electron--hole indices
$\alpha,\beta\in\{e,h\}$ and reciprocal-lattice-vector indices
$\mathbf{G},\mathbf{G}'$ in the $2N_G\times 2N_G$ matrix
$\Gamma(\bar{\mathbf{k}})$.

The HFB matrix is (SM Sec.II.C~\cite{SM})
\begin{equation}
\mathcal H(\bkbar)=
\begin{pmatrix}
h_e(\bkbar)-\mu_e&\Sigma^{\mathrm{X}}(\bkbar)\\
\Sigma^{\mathrm{X}\dagger}(\bkbar)&\mu_h-h_h^{\mathrm{T}}(-\bkbar)
\end{pmatrix},
\label{eq:HF}
\end{equation}
where $h_\alpha=T_\alpha+\Sigma^{\mathrm{H}}_\alpha+\Sigma^{\mathrm{F}}_\alpha$ contains the kinetic energy in Eq.~\eqref{eq:H}, the Hartree potential of both layers, and the intralayer Fock term. $\Sigma^{\mathrm{X}}$ is the off-diagonal block generated by $\Phi$. $\mu_e$ and $\mu_h$ are the electron and hole chemical potentials that fix carrier density $n$ in each layer, and $2\mu_X = \mu_e + \mu_h$ defines the exciton chemical potential. The total energy of the self-consistent solution is (SM Sec.II.D~\cite{SM})
\begin{eqnarray}
E&=&\sum_{\bkbar,\alpha=e,h}\Tr\!\left[\left(T_\alpha(\bkbar)+\frac{1}{2}\Sigma^{\mathrm{H}}_\alpha(\bkbar)
+\frac{1}{2}\Sigma^{\mathrm{F}}_\alpha(\bkbar)\right)\rho^\alpha(\bkbar)\right]\nonumber\\
&+&\Re\sum_{\bkbar}\Tr[\Sigma^{\mathrm{X}}(\bkbar)\Phi^\dagger(\bkbar)],\label{eq:EHF}\end{eqnarray}
where the factors of $1/2$ prevent double counting. Explicit expressions for the blocks of $\Gamma$, the interaction channels, and the self-consistency procedure are given in Sec.~\SMsecHFB.C and D of SM~\cite{SM}. Unless otherwise specified, all calculations include three shells of reciprocal lattice vectors (37 plane waves).

To determine the collective excitations and local stability of the self-consistent states, we further employ TDHFB theory~\cite{THOULESS1960225,Thouless1961,rin80}. Linearizing the equation of motion $\ii\hbar\,\partial_t\Gamma=[\mathcal H[\Gamma],\Gamma]$ about the stationary state yields the generalized random-phase approximation (gRPA),
\begin{equation}
\hbar\omega_{\ell\bqbar}
\begin{pmatrix}X^\ell(\bqbar)\\ Y^\ell(-\bqbar)\end{pmatrix}
=\begin{pmatrix}A(\bqbar)&B(\bqbar)\\ -B^*(-\bqbar)&-A^*(-\bqbar)\end{pmatrix}
\begin{pmatrix}X^\ell(\bqbar)\\ Y^\ell(-\bqbar)\end{pmatrix},
\label{eq:gRPA}
\end{equation}
where $X^\ell$ and $Y^\ell$ denote the forward and backward two-quasiparticle amplitudes at momentum $\bqbar$, and $A$ and $B$ contain the quasiparticle-pair energies and residual interactions (SM Sec.III.A and B~\cite{SM}). Left-multiplying the matrix in Eq.~\eqref{eq:gRPA} by $\operatorname{diag}(I,-I)$ recovers the energy Hessian of Eq.~\eqref{eq:EHF} with respect to the pair fluctuations (SM Sec.III.C~\cite{SM}). The stationary state is a local minimum when this Hessian is positive definite, which guarantees real gRPA frequencies~\cite{THOULESS1960225}.

The eigenvectors characterize the mode forms. For a one-body probe $\hat O_{\bqbar}$ that transfers momentum $\bqbar$, the residue of mode $\ell$ in the corresponding response function is $R^\ell_O(\bqbar)=|\langle\ell|\hat O_{\bqbar}|\mathrm{HFB}\rangle|^2$, evaluated from $X^\ell$ and $Y^\ell$ (SM Sec.III.D~\cite{SM}). We characterize each mode by its normalized spectral weight
\begin{equation}
\mathcal W^\ell_O(\bqbar)=\frac{R^\ell_O(\bqbar)}{\sum_{\ell'}R^{\ell'}_O(\bqbar)},
\label{eq:spectral-weight}
\end{equation}
which gives the fraction of the response in channel $O$ at momentum $\bqbar$ carried by mode $\ell$, with the sum over the computed modes.

\subsection{{Phase diagram}}
\label{sec:phase} 

Figure~\ref{fig:setup}(b,c) maps the lowest-energy HFB states as functions of the quantum-geometry parameter $\lambda$, the hole-to-electron mass ratio $m_h/m_e$, and the layer separation $d/a$: panel (b) varies $d/a$ and $m_h/m_e$ at a fixed $\lambda=1.5$, and panel (c) varies $\lambda$ and $m_h/m_e$ at a fixed $d/a=0.365$. 

\begin{figure*}[!tbp]
\includegraphics[width=\textwidth]{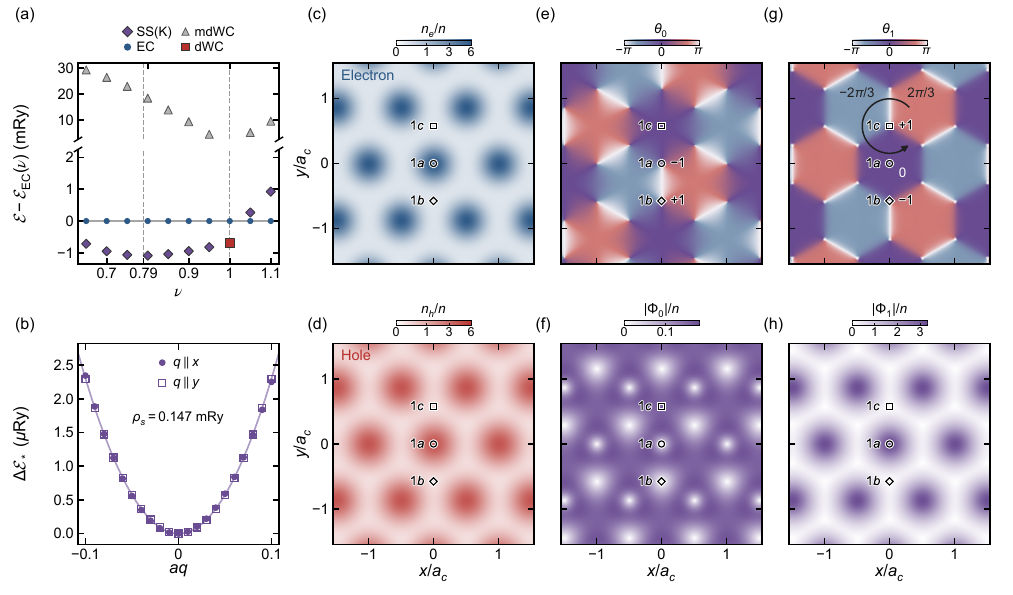}
\caption{{Energetics and structure of the {SS($K$)} at $\lambda=1.5$, $m_h/m_e=0.5$, and $d/a=0.365$.
(a) Energy per pair $\mathcal{E}$ of each phase relative to the EC at the same filling $\nu$. Dashed lines: $\nu=0.79$ and $\nu=1$.
(b) Relaxed twist energy per pair, $\Delta\mathcal{E}_*=[E_*(\KK+\qq)-E_*(\KK)]/N$, for twists $\qq$ along $x$ and $y$.
The fitted line is $(\pi/2)\rho_s(aq)^2$, with $\rho_s=0.147\,\mathrm{mRy}$.
(c,d) Electron and hole densities at $\nu=0.79$, normalized by the mean density $n$. The circle, diamond, and square mark the $C_{3z}$ centers $1a$ (lattice site), $1b$, and $1c$ of Table~\ref{tab:wyckoff}. The latter two are the triangle centers directly below and above the lattice site. 
(e,g) Phases $\theta_0$ and $\theta_1$ of the components $\Phi_0$ ($s_e$) and $\Phi_1$ ($p_{-,e}$), in a common gauge with $\theta_1=0$ at the central site. The winding labels $\pm1$ denote phase changes of $\pm2\pi$ around counterclockwise loops. In (g), $0,\pm2\pi/3$ label the phases at the three lattice sites surrounding $1c$, and the arrow indicates increasing $\theta_1$.
(f,h) Magnitudes $|\Phi_0|/n$ and $|\Phi_1|/n$, on separate scales. 
}}
\label{fig:texture}
\end{figure*}

We distinguish three phases by their carrier densities and excitonic coherence: the EC is uniform and coherent, the dWC is periodic with one carrier per lattice site ($\nu = 1$) and incoherent, and the SS is periodic and coherent with filling $\nu<1$, corresponding to vacancies in both layers.
Let $n_\alpha(\rr)$ denote the local carrier density in layer $\alpha$ ($\alpha=e,h$),
\begin{equation}
n_e(\rr)=\sum_{a=0, 1}\langle \hat{e}_a^{\dagger}(\rr)\hat{e}_a(\rr)\rangle,\quad
n_h(\rr)=\langle \hat h^{\dagger}(\rr)\hat h(\rr)\rangle,
\label{eq:local-electron-density-hole-density}
\end{equation}
where $\hat h(\rr)=S^{-1/2}\sum_{\bk}\e{\ii\bk\cdot\rr}h_{\bk}$ is the hole field and $\hat{e}_a(\rr)=S^{-1/2}\sum_{\bk}u_a(\bk)\,\e{\ii\bk\cdot\rr}e_{\bk}$ expresses the lower-band operators $e_{\bk}$ in the two-component plane-wave basis of the $\lambda$-jellium model in Eq.~\eqref{eq:spinor}. 
We characterize excitonic coherence by an order parameter resolved in the electron--hole center coordinate $\rr$ and relative in-plane displacement $\boldsymbol\rho$:
\begin{equation}
\Phi_a(\rr,\boldsymbol\rho)=
\langle\hat h(\rr-\boldsymbol\rho/2)\hat e_a(\rr+\boldsymbol\rho/2)\rangle.
\label{eq:exciton-coherence-two-coordinates}
\end{equation}
Reconstructing this order parameter from the momentum-space excitonic coherence matrix in Eq.~\eqref{eq:nambu-blocks} gives
\begin{equation}
\begin{aligned}
\Phi_a(\rr,\boldsymbol\rho)
={}&\frac{1}{S}\sum_{\bkbar,\bG,\bG'}
u_a\!\left(\bkbar+\bG+\frac{\PP}{2}\right)
\Phi_{\bG\bG'}(\bkbar)\\
&\times\e{\ii(\PP+\bG+\bG')\cdot\rr}
\e{\ii[\bkbar+(\bG-\bG')/2]\cdot\boldsymbol\rho}.
\end{aligned}
\label{eq:exciton-coherence-fourier}
\end{equation}
Its dependence on $\boldsymbol\rho$ describes the internal relative-motion structure of the electron-hole pairs, and its dependence on $\rr$ describes the variation of condensate within the crystal unit-cell. At zero relative in-plane displacement ($\boldsymbol\rho = 0$), we obtain the local two-component order parameter:
\begin{equation}
\bs\Phi(\rr) =
\begin{pmatrix}\Phi_0(\rr,\mathbf 0)\\\Phi_1(\rr,\mathbf 0)\end{pmatrix}
=\langle\hat h(\rr)\hat{\bs e}(\rr)\rangle.
\label{eq:Phi}
\end{equation}
For any crystal lattice vector $\RR_L$, this local order parameter obeys
\begin{equation}
\bs\Phi(\rr+\RR_L)=\e{\ii\PP\cdot\RR_L}\bs\Phi(\rr).
\label{eq:local-exciton-translation}
\end{equation}

Figure~\ref{fig:setup}(b) shows how the mass ratio and interlayer distance control the phase competition at $\lambda=1.5$. For relatively heavy holes, with $m_h/m_e\gtrsim0.8$, increasing the layer separation drives a direct transition from the uniform EC to the dWC near $d/a\approx0.36$. At small separation, strong interlayer attraction favors EC, whereas increasing the separation weakens this attraction and favors the crystalline order. Because of the nontrivial band geometry, this EC is a chiral condensate~\cite{Xue2018_NematicInsulator,Yang2024_HighAngularEC,Zeng2025_TopoExcitonInsulator}, denoted EC($c$), with total internal angular momentum $J_{\rm int}=-\hbar$ (Sec.~\ref{sec:condensate-orbital} and SM Sec.V.A~\cite{SM}). When the mass ratio is reduced below approximately $0.8$, the direct transition splits into an EC--SS transition and an SS--dWC transition, with an intermediate SS phase in which excitonic coherence coexists with crystalline order. For example, at $m_h/m_e=0.5$, the SS is the ground state for $0.355\leq d/a\leq0.380$ on the sampled grid, between the EC at smaller and the dWC at larger separations. Lighter holes (small $m_h$) broaden this SS window and shift it toward smaller layer separations.
Within our HFB analysis, the phase boundaries in Figs.~\ref{fig:setup}(b) and~\ref{fig:setup}(c) fall into two distinct classes. The $\mathrm{dWC}$--$\mathrm{SS}$ transition is continuous. The commensurate $\mathrm{dWC}$ already breaks continuous translational symmetry, and the $\mathrm{SS}$ develops from it by spontaneously breaking the excitonic $\U(1)$ symmetry generated by the total carrier number $N_e+N_h$. The vacancy fraction $x=1-\nu$ and the excitonic order parameter grow continuously from zero (Sec.~\ref{sec:criterion} and SM Sec.II.E and Fig.S1(b,f)). The transitions between the uniform $\mathrm{EC}$ and either crystalline phase are first order~\cite{Jain2026_Roton}. 

Band geometry also tunes this phase competition, as shown in \figref{fig:setup}(c) at fixed $d/a=0.365$. At $\lambda=0$, both layers have ordinary parabolic bands with trivial quantum geometry. The uniform normal EC, denoted EC($n$), is favored at intermediate mass ratios, whereas the dWC is favored at extreme mass ratios. Increasing the quantum-geometry parameter $\lambda$ enlarges the dWC regime.
In the intermediate-mass-ratio region, the EC first gives way to {an SS} with zero condensate quasimomentum at the Brillouin-zone center $\Gamma$, denoted SS($\Gamma$) (SM Sec.V.C~\cite{SM} and Fig.S7). Despite its zero condensate quasimomentum, its spatially modulated carrier densities and lattice-periodic excitonic order parameter distinguish this state from the uniform EC. 
With a further increase in $\lambda$, the condensate quasimomentum moves to a Brillouin-zone corner $K$, producing SS($K$). Whereas SS($\Gamma$) retains $C_{6z}$ symmetry, SS($K$) preserves $C_{3z}$ but spontaneously breaks $C_{2z}$, giving two degenerate states, SS($K$) and SS($K'$), related by a $C_{2z}$ rotation (SM Sec.V.B and Fig.S5~\cite{SM}). At sufficiently large $\lambda$, crystalline order disappears and a uniform EC is recovered over a broad range of mass ratios. This reentrant phase is the chiral condensate EC($c$).

\par

\subsection{{Emergence and stability of the supersolid}}
\label{sec:emergence}

We examine the representative state for SS($K$) marked by triangles in \figref{fig:setup}(b,c), at $\lambda=1.5$, $m_h/m_e = 0.5$, and $d/a=0.365$ [Fig.~\ref{fig:texture}]. Its optimized filling $\nu$ is approximately $0.79$ [Fig.~\ref{fig:texture}(a)], and its condensate quasimomentum $\PP$ lies at the Brillouin-zone corner $K$.

The electron and hole densities in Figs.~\ref{fig:texture}(c) and (d) form a triangular lattice. We characterize this charge modulation by the dimensionless amplitude $\bar\eta_\alpha = \sum_{j=1}^{6}\abs{n_\alpha(\bQ_j)}/(6n)$, %
averaged over the first shell of nonzero reciprocal lattice vectors $\bQ_j$, where $n_\alpha(\bQ)=S^{-1}\int d^2r\,\e{-\ii\bQ\cdot\rr}n_\alpha(\rr)$ is the Fourier component of the real-space density of layer $\alpha\in\{e,h\}$, so that $n_\alpha(\mathbf{0})=n$ is the carrier density of each layer. The amplitudes $\bar\eta_\alpha$ are $0.497$ for electrons and $0.388$ for holes, compared with $0.608$ and $0.513$ in the dWC at the same physical parameters.  Thus, the SS retains substantial crystalline order in both layers. These density modulations arise self-consistently in the continuum model without an imposed periodic potential, different from the recent excitonic supersolid experiment~\cite{Morin2025}. Both layers share the same lattice periodicity, and their coinciding density maxima define the lattice sites of the spontaneously formed crystal, labeled as $1a$ in Figs.~\ref{fig:texture}(c) and (d). The density profiles nevertheless differ: the lighter holes are less localized, with lower peak densities and smaller density Fourier amplitudes. 

At the same time, excitonic coherence develops within the crystal, as characterized by the local order parameter defined in Eq.~\eqref{eq:Phi}. 
The minor component $\Phi_0$ vanishes at both the lattice sites ($1a$) and the lower triangle centers ($1b$), while remaining finite at the upper triangle centers ($1c$) [Fig.~\ref{fig:texture}(f)]. Along counterclockwise loops around $1a$ and $1b$, its phase winds by $-2\pi$ and $+2\pi$, respectively, forming a periodic array of vortices and antivortices with opposite winding [Fig.~\ref{fig:texture}(e)]. The dominant component $\Phi_1$ peaks at the lattice sites ($1a$) and vanishes at the lower ($1b$) and upper ($1c$) triangle centers [\figref{fig:texture}(h)]. Its magnitude is suppressed but remains finite along the edges connecting these triangle centers [Fig.~\ref{fig:texture}(h)]. The phase at the lattice sites forms three sublattices with values $0$ and $\pm2\pi/3$ in the chosen gauge [Fig.~\ref{fig:texture}(g)]. This three-sublattice phase pattern follows from the translation law in Eq.~\eqref{eq:local-exciton-translation} for condensation at $\KK$: each primitive translation advances the condensate phase by $\KK\cdot\aa_i = 2\pi/3 \pmod{2\pi}$, while the carrier densities and order-parameter magnitude retain the primitive lattice periodicity. The SS state therefore breaks pure lattice translation symmetry but remains invariant under combined primitive translations and compensating $\U(1)$ phase rotations. Along counterclockwise loops around $1b$ and $1c$, the phase of SS winds by $-2\pi$ and $+2\pi$, respectively [Fig.~\ref{fig:texture}(g)]. The corresponding pattern for condensation at $\KK^{\prime}$ is shown in SM Fig.~S5 of Sec.V.B~\cite{SM}, and the angular-momentum origin of the phase winding is discussed in Sec.~\ref{sec:condensate-orbital}.

At fixed carrier density, the {SS($K$)} branch [purple diamonds in \figref{fig:texture}(a)] reaches its minimum energy per pair around $\nu\approx 0.79$, $0.389\mRy$ below the commensurate dWC [red square at $\nu=1$ in \figref{fig:texture}(a)] and $1.07\mRy$ below the best EC solution [blue circles, defining the zero-energy reference in \figref{fig:texture}(a)]. The energy advantage is robust under the numerical checks, as demonstrated in SM Sec.V.E\cite{SM}.

To determine whether this coherent crystal has superfluid phase rigidity, we impose an additional phase twist 
$\bs\Phi(\rr)\rightarrow\e{\ii\qq\cdot\rr}\bs\Phi(\rr)$
which shifts the condensate quasimomentum to
$\PP=\KK+\qq$.
For each twist, we solve the HFB equations self-consistently, relaxing the generalized density matrix while holding the lattice and carrier numbers fixed, and denote the resulting energy in Eq.~\eqref{eq:EHF} by $E_*(\PP)$. The counterflow phase stiffness is the curvature of this relaxed energy,
\begin{equation}
\rho_{s,ij}=\left.\frac{1}{S}\frac{\partial^2E_*(\PP)}{\partial P_i\,\partial P_j}\right|_{\PP=\KK},\qquad i,j=x,y.
\label{eq:emergence-relaxed-stiffness}
\end{equation}
The two eigenvalues of the stiffness tensor $\rho_{s,ij}$ are positive and nearly equal, $\rho_s\approx0.147\mRy$, and change by less than $0.0001\mRy$ when the basis is enlarged from 37 to 61 plane waves (SM Sec.II.E~\cite{SM}). Their positivity persists across the tested twist steps, $0.01\le aq\le0.10$, as demonstrated in \figref{fig:texture}(b).

\section{Vacancy-Condensation Mechanism and Structure of the Supersolid}
\label{sec:criterion}

\subsection{Thermodynamic criterion for self-doping of excitonic vacancies}
\label{sec:vacancy-self-doping}

The self-doping of an electron Wigner crystal occurs when the energy gained by adjusting the crystal's lattice spacing at fixed carrier density outweighs the charge-gap penalty for creating vacancies or interstitials, as discussed in Refs.~\cite{Prokofev2005,Dong2026,Feng2026}. This balance defines a thermodynamic criterion for self-doping in a single layer. A similar thermodynamic argument can be applied to our electron--hole bilayer system, where the interlayer attraction can bind one vacancy in each layer into a neutral excitonic vacancy. The parent state is the commensurate dWC, which has one electron and one hole per lattice site, and the criterion determines whether the dWC is robust against the condensation of excitonic vacancies. 

Since the SS phases occur at $\nu<1$, we consider removing one electron and one hole from a macroscopic dWC at fixed sample area. The crystal can respond in two ways. First, its lattice can expand to retain one carrier per site in each layer. The energy released, defined as the initial energy minus the final energy, is the thermodynamic chemical potential
\begin{equation}
\mucr=\pdv{[n\mathcal{E}_{\dWC}(n)]}{n},
\label{eq:removal-comparison-crystal-chemical-potential}
\end{equation}
where $\mathcal{E}_{\dWC}(n)$ is the energy per electron--hole pair of the commensurate dWC
at density $n$. 

Alternatively, the lattice sites can be retained, leaving one vacancy in each layer. Interlayer attraction can bind these vacancies into a neutral excitonic vacancy. Let $\xi_X(\PP)$ denote the energy released by removing one electron and one hole at fixed lattice to create an excitonic vacancy with total momentum $\PP$ in the commensurate dWC. The largest removal energy is
\begin{equation}
\xi_X=\max_{\PP}\xi_X(\PP).
\label{eq:removal-comparison-bound-energy}
\end{equation}

To connect the two removal processes to the onset of condensation, let $\mathcal{E}_{\mathrm{SS}}(x)$ be the energy per electron--hole pair of the coherent {SS} branch at vacancy fraction $x$, evaluated at fixed carrier density after self-consistent relaxation of the density and condensate fields. For a branch that approaches the dWC continuously, the instability criterion is (SM Sec.IV.A\cite{SM})
\begin{equation}
\Delta_X=\lim_{x\to0^+}\frac{\mathcal{E}_{\mathrm{SS}}(x)-\mathcal{E}_{\dWC}}{x}
=\mucr-\xi_X<0.
\label{eq:coherent-vacancy-energy-slope}
\end{equation}
Here $\Delta_X$ is the slope of $\mathcal{E}_{\mathrm{SS}}(x)$ with respect to the vacancy fraction $x$ at vanishing vacancy density, with the carrier density held fixed. The negative slope in Eq.~\eqref{eq:coherent-vacancy-energy-slope} means that the commensurate dWC can lower its energy by developing an infinitesimal density of condensed excitonic vacancies while retaining crystalline order.

\begin{figure}[!tbp]
\includegraphics[width=\columnwidth]{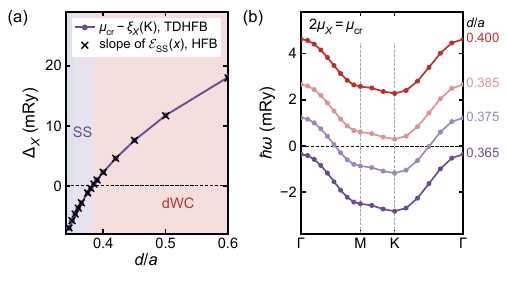}
\caption{Thermodynamic criterion for the {SS} at $\lambda=1.5$ and $m_h/m_e=0.5$. (a) $\Delta_X$ as a function of $d/a$: slope of the HFB energy of the {SS($K$)} at vanishing vacancy fraction, Eq.~\eqref{eq:coherent-vacancy-energy-slope} (crosses), and $\Delta_X(\KK)=\mucr-\xi_X(\KK)$ with $\xi_X(\KK)$ from the TDHFB spectrum of the dWC (line). Shading marks the SS and dWC. (b) Excitonic-vacancy energy $\Delta_X(\PP)=\mucr-\xi_X(\PP)$, obtained as the lowest pair-removal pole $\hbar\omega$ of the dWC TDHFB spectrum at $2\mu_X=\mucr$, along $\Gamma$--$M$--$K$--$\Gamma$ for several $d/a$.}
\label{fig:criterion}
\end{figure}

\begin{figure*}[!tp]
\includegraphics[width=\textwidth]{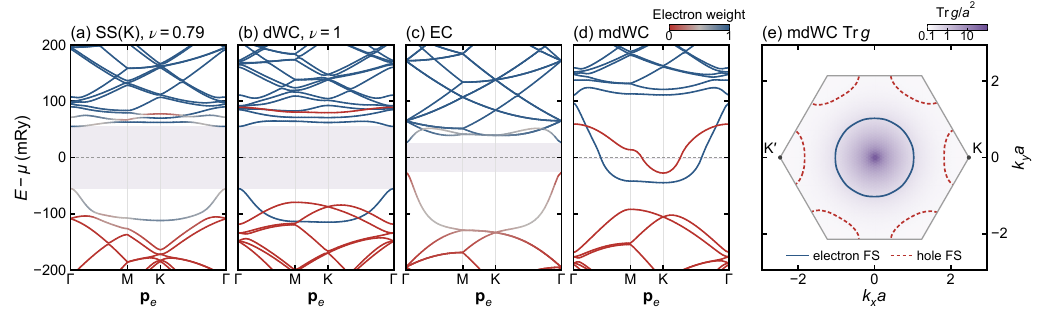}
\caption{ Normal and condensed states at $\lambda=1.5$, $m_h/m_e=0.5$, and $d/a=0.365$.
(a--c) Quasiparticle bands of (a) SS($K$) at $\nu=0.79$, (b) the commensurate dWC at $\nu=1$, and (c) the uniform EC, colored by electron weight and measured from the chemical potential $\mu$ (gaps shaded). Panels (a–d) show the bands along the $\Gamma$–$M$–$K$–$\Gamma$ path in electron crystal momentum $\mathbf{p}_e$. Here $\mathbf{p}_e=\bkbar+\KK/2$ in (a) and $\mathbf{p}_e=\bkbar$ in (b–e).
(d,e) Metallic dipolar Wigner crystal (mdWC) at $\nu=0.79$, computed with the interlayer interaction retained and excitonic coherence constrained to vanish ($\Phi=0$).
(d) Quasiparticle bands with unmixed electron (blue) and hole-creation (red) branches.
(e) Trace of the quantum metric, $\mathrm{Tr}\,g$, of the lowest electron band (logarithmic scale, averaged over mesh triangles). Solid blue and dashed red lines show the Fermi contours of the electron and hole layers, respectively, defined by $E=\mu$ for the corresponding bands in (d). }
\label{fig:states}
\end{figure*}

At the representative point, extrapolating the coherent HFB branch toward vanishing vacancy density gives $\mucr\approx-221\mRy$ and $\xi_X\approx-218\mRy$ (SM Sec.IV.B~\cite{SM}). Their difference in Eq.~\eqref{eq:coherent-vacancy-energy-slope} gives $\Delta_X\approx -2.82\mRy$. This negative dilute-limit slope is consistent with the lower-energy {SS} found by minimizing the full HFB energy at this point [Fig.~\ref{fig:texture}(a)]. 
Fig.~\ref{fig:criterion}(a) compares this slope with $\Delta_X(\PP)= \mucr-\xi_X(\PP)$, in which $\xi_X(\PP)$ is obtained independently as the pair-removal pole of the TDHFB spectrum of the dWC alone (SM Sec.IV.C~\cite{SM}). At $\PP=\KK$, the TDHFB value of $\Delta_X(\PP)$ agrees well with the HFB energy slope, and both cross zero at $d_X\approx0.383a$, where the SS emerges from the dWC [Fig.~\ref{fig:criterion}(a)]. Fig.~\ref{fig:criterion}(b) shows that the excitonic-vacancy energy $\Delta_X(\PP)$ is lowest at the zone corner, so that the excitonic vacancies condense at $\PP=\KK$, the condensate quasimomentum of the {SS}. Within TDHFB, the density-channel phonon modes of the underlying dWC remain stable (SM Sec.IV.E and Fig.~\SMfigPhonons~\cite{SM}), so this vacancy-condensation instability does not destroy crystalline order. This thermodynamic criterion further quantitatively reproduces the dWC--SS($K$) phase boundary in \figref{fig:setup}(b) (SM Sec.IV.D and Fig.~\SMfigCriterion~\cite{SM}).

Unlike in single-layer electron Wigner crystals~\cite{Dong2026,Feng2026}, vacancy self-doping in the electron--hole bilayer relies on the energy gained from excitonic condensation. In electron Wigner crystals, vacancy self-doping becomes favorable when the energy released by removing an electron from the top of the occupied Hartree--Fock band exceeds the thermodynamic chemical potential of the commensurate crystal. The resulting energy gain compensates the lattice-adjustment cost at fixed carrier density without requiring condensation. In our electron--hole bilayer, the removal energy $\xi_X(\PP)$ [Eq.~\eqref{eq:removal-comparison-bound-energy}] incorporates interlayer binding and vacancy motion, together with the energy gain from excitonic condensation in the dilute-limit coherent-branch description of Eq.~\eqref{eq:coherent-vacancy-energy-slope}. The essential role of condensation is demonstrated by the energy comparison in Fig.~\ref{fig:texture}(a). Introducing a vacancy fraction of $x \approx 21\%$ in each layer without excitonic condensation raises the energy by $19.6\mRy$ per electron--hole pair relative to the commensurate dWC. Allowing excitonic condensation at the same filling $\nu \approx 0.79$ lowers the energy by $20.0\mRy$ per electron--hole pair, bringing the {SS} $0.389\mRy$ below the dWC. Thus, within our HFB calculation, the condensation energy overcomes the energy cost of introducing vacancies and stabilizes the {SS}.

The SS branch energy varies slowly with filling $\nu$ [Fig.~\ref{fig:texture}(a)]. Its minimum lies at a vacancy fraction of approximately $21\%$, well above the approximately $6\%$ in the representative hole-doped electron Wigner crystal of Ref.~\cite{Dong2026}. %
Bosonic statistics and charge neutrality of excitonic vacancies explain the shallow energy minimum and substantial vacancy fraction. In an electron Wigner crystal, increasing the density of fermionic vacancies requires occupying successively higher-energy states. This produces Fermi pressure that opposes further self-doping. Excitonic vacancies are bosons and can accumulate in the same condensate momentum state without this additional Fermi-pressure cost. They are also electrically neutral because the electron-layer and hole-layer vacancies carry opposite charges. Their mutual electrostatic interaction is therefore dipolar at distances larger than the layer separation, rather than the stronger monopole interaction between charged vacancies. Together, these two differences reduce the additional energy cost of increasing the excitonic-vacancy density, so the vacancy fraction can be substantial and the total energy varies only weakly with filling.

\subsection{Nontrivial quantum geometry of excitonic vacancies}
\label{sec:quantum-geometry-HFB-spectrum}

\begingroup
Figures~\ref{fig:states}(a--c) compare the self-consistent HFB quasiparticle spectra of SS($K$), the commensurate dWC, and the uniform EC at the representative parameters. All three spectra are gapped, with gaps of approximately $110\mRy$, $110\mRy$, and $52.7\mRy$, respectively, but the character of the bands differs. In the dWC, excitonic coherence is absent, so the electron and hole-creation components of the Nambu spinor remain unmixed, as depicted by the well-separated blue and red bands in Fig.~\ref{fig:states}(b). In both SS($K$) and EC, excitonic coherence mixes the electron and hole-creation branches near the gap. SS($K$) retains the crystalline density modulation in Fig.~\ref{fig:states}(a), whereas the EC has uniform density and is displayed in a folded basis in Fig.~\ref{fig:states}(c) for comparison. The SS($K$) gap is comparable to that of the dWC and approximately twice that of the uniform EC. To understand the underlying band reconstruction and the development of excitonic coherence at condensate quasimomentum $K$, we next compare SS($K$) with a normal crystalline reference at the same filling.

Figure~\ref{fig:states}(d) shows the quasiparticle spectrum of a metallic dipolar Wigner crystal (mdWC) 
at the same filling as SS($K$), obtained by solving the Hartree--Fock equations self-consistently with excitonic coherence constrained to vanish. The interlayer Coulomb interaction remains present, so both layers retain crystalline order. At this filling, the unmixed electron band forms a hole pocket around $\Gamma$ (blue solid curves in Fig.~\ref{fig:states}(e)), whereas the hole-creation band forms electron pockets (red dashed curves in Fig.~\ref{fig:states}(e)) around the Brillouin-zone corners $\KK$ and $\KK'$. In terms of the physical carriers in each layer, these contours enclose unoccupied states and therefore represent electron-layer vacancies near $\Gamma$ and hole-layer vacancies around the zone corners $\KK$ and $\KK'$. Excitonic condensation gaps these vacancy pockets and produces the SS($K$) spectrum in Fig.~\ref{fig:states}(a). The condensate quasimomentum is the total quasimomentum of its constituent states: combining a zone-center state with a zone-corner state naturally favors condensation with quasimomentum $\KK$.

Band quantum geometry favors this vacancy instability in two ways. First, it lowers the energy cost of creating electron-layer vacancies by reshaping the crystal band dispersion. Through the interaction form factors in Eq.~\eqref{eq:spinor}, the momentum dependence of the electron Bloch spinor reduces the exchange-energy gain from occupying regions of concentrated Berry curvature~\cite{Soejima2025,Feng2026}. This raises the energy of electron states near $\Gamma$ relative to those away from the zone center and produces the maximum of the lowest electron band visible in Fig.~\ref{fig:states}(d). Removing electrons from these high-energy states creates low-energy vacancies around $\Gamma$, which form the electron-layer pocket, as depicted by blue lines in Fig.~\ref{fig:states}(e). This is the spectral tendency toward vacancy self-doping. Whether it lowers the total energy also depends on lattice relaxation and excitonic condensation, as established by the thermodynamic criterion in Sec.~\ref{sec:vacancy-self-doping}.

Second, the vacancy states themselves carry nontrivial quantum geometry. The quantum metric $g_{ij}$ measures how Bloch states vary with momentum. Its trace is bounded below by the Berry-curvature magnitude, $\mathrm{Tr}\,g\ge|\Omega|$, and its Brillouin-zone average gives the gauge-invariant part of the Wannier-orbital spread~\cite{MarzariVanderbilt1997,OzawaMera2021} (SM Sec.V.D~\cite{SM}). Figure~\ref{fig:states}(e) shows that $\mathrm{Tr}\,g$ of the lowest electron crystal band is sharply concentrated near $\Gamma$, inside its unoccupied vacancy pocket. %
Consequently, the quantum metric concentrated in the vacancy pocket supports a picture in which the vacancies are difficult to confine to individual crystal sites and remain available for coherent pairing.
\begin{table}[t]
\centering
\caption{$C_{3z}$ eigenvalues $\chi_a(\mathbf r_c)$ and allowed spatial phase windings $w_a\pmod 3$ of the local excitonic order parameter $\Phi_a(\rr,\mathbf0)$ at the three $C_{3z}$-invariant Wyckoff centers $\mathbf r_c$ of the SS($K$) crystal: the lattice site ($1a$) and the lower ($1b$) and upper ($1c$) triangle centers, with $\zeta=\e{\ii2\pi/3}$. An eigenvalue $\chi_a\neq1$ enforces a node, whereas $\chi_a=1$ allows a finite value.}
\label{tab:wyckoff}
\begin{ruledtabular}
\begin{tabular}{lccc}
Center $\mathbf r_c$ & $(I-C_3)\mathbf r_c$ & $\chi_0$ ($w_0$) & $\chi_1$ ($w_1$) \\
\colrule
$1a$: $(0,0)$ & $\mathbf0$ & $\zeta^{-1}$ ($-1$) & $1$ ($0$) \\
$1b$: $(0,-a_c/\sqrt{3})$ & $-\aa_2$ & $\zeta$ ($+1$) & $\zeta^{-1}$ ($-1$) \\
$1c$: $(0,+a_c/\sqrt{3})$ & $+\aa_2$ & $1$ ($0$) & $\zeta$ ($+1$) \\
\end{tabular}
\end{ruledtabular}
\end{table}

\subsection{Orbital structure and angular momentum of the condensate}
\label{sec:condensate-orbital}

In the uniform condensate ($\PP=0$), the interplay between Bloch orbital character and relative-motion pairing fixes a conserved total internal angular momentum $J_{\rm int}$. The electron Bloch spinor $u(\bk)$ [Eq.~\eqref{eq:spinor}] comprises $s_e$ ($a=0$, $\ell_{e,0}=0$) and $p_{-,e}$ ($a=1$, $\ell_{e,1}=-\hbar$) orbitals, and the hole occupies an $s$ orbital ($\ell_h=0$). The band-basis excitonic coherence (the uniform counterpart of $\Phi$) is written as
\begin{equation}
\phi(\bk)=\langle h_{-\bk}e_{\bk}\rangle=f_j(k)\e{\ii j\theta_{\mathbf k}},
\label{eq:uniform-excitonic-coherence}
\end{equation}
where $f_j(k)$ is the radial amplitude, $\theta_{\mathbf k}$ is the polar angle of $\bk$, and $j$ is an integer, the orbital-resolved components are $\phi_a(\bk)=u_a(\bk)\phi(\bk)$. Because $u_1(\bk)\propto k_x+\ii k_y\propto\e{\ii\theta_{\mathbf k}}$, the relative-motion envelope carries phase winding $m=j$ in the $s_e$ component and $m=j+1$ in the $p_{-,e}$ component, with relative orbital angular momentum $L_{\rm rel}=m\hbar$. Adding the orbital and relative contributions gives both components the same total internal angular momentum $J_{\rm int}=L_{\rm rel}+\ell_{e,a}+\ell_h=j\hbar$ (SM Sec.V.A~\cite{SM}).

Depending on $\lambda$, the uniform condensate realizes one of two distinct angular-momentum channels [\figref{fig:setup}(c) and SM Sec.V.A and V.B~\cite{SM}]. At small $\lambda$, the electron band is predominantly $s$-like, so interlayer attraction favors a nodeless $s$-wave envelope ($m=0$) in the dominant $s_e$ orbital. This selects the $j=0$ channel [EC($n$), $J_{\rm int}=0$], and the Bloch spinor induces a subdominant $m=+1$ ($k_+ = k_x+\ii k_y$) winding in $p_{-,e}$ for $\lambda\neq0$. On the sampled grid of \figref{fig:setup}(c), EC($n$) is the ground state around $\lambda=0$, where the $p_{-,e}$ component vanishes. At sufficiently large $\lambda$, the electron band becomes predominantly $p_{-,e}$-like. Favoring a nodeless $m=0$ envelope in the dominant $p_{-,e}$ orbital locks the condensate into the chiral $j=-1$ channel [EC($c$), $J_{\rm int}=-\hbar$], with a subdominant $m=-1$ ($k_-= k_x-\ii k_y$) winding in $s_e$.

In the SS, broken translational symmetry allows the internal pairing structure to vary in space (SM Sec.V.A, B and C~\cite{SM}). To characterize its local orbital structure, we decompose the two-coordinate coherence [Eq.~\eqref{eq:exciton-coherence-two-coordinates}] at fixed electron--hole midpoint $\rr$ into relative-motion angular harmonics,
\begin{equation}
\Phi_{a}^m(\rr,\rho)
=\frac{1}{2\pi}\int_0^{2\pi}d\theta_{\boldsymbol\rho}\,
\e{-\ii m\theta_{\boldsymbol\rho}}
\Phi_a\!\left(\rr,\rho(\cos\theta_{\boldsymbol\rho},\sin\theta_{\boldsymbol\rho})\right),
\label{eq:exciton-relative-angular-harmonics}
\end{equation}
where $\rho=|\boldsymbol\rho|$, $\theta_{\boldsymbol\rho}$ is the polar angle of the relative displacement, and $m$ labels the relative orbital angular momentum $m\hbar$. Evaluated at a crystal site over $0\leq\rho\leq a_c$ (SM Sec.V.A~\cite{SM}), the representative SS($K$) state is overwhelmingly dominated by the $(p_{-,e}, m=0)$ and $(s_e, m=-1)$ channels, both carrying $J_{\rm int}=-\hbar$. Intuitively, the SS($K$) inherits the chiral form of the large-$\lambda$ EC($c$) phase (SM Fig.S4~\cite{SM}).

This internal chirality, combined with the finite condensate quasimomentum $\KK$, dictates the spatial vortex structure of the local order parameter $\Phi_a(\rr,\mathbf0)$ in Eq.~\eqref{eq:Phi} [Figs.~\ref{fig:texture}(e--h)]. Specifically, a state with $J_{\rm int}=-\hbar$ (mod $3\hbar$) transforms under a counterclockwise $C_{3z}$ rotation about a crystal site (taken as the origin, Wyckoff position $1a$) as $\Phi_a(C_3\rr,\mathbf0)=\zeta^{m_a}\Phi_a(\rr,\mathbf0)$, where $\zeta=\e{\ii2\pi/3}$, $m_0=-1$ and $m_1=0$ are the relative windings of the two channels above, and $C_3$ is the $2\times2$ matrix of this rotation. Rotating about the other two $C_{3z}$-invariant Wyckoff centers, the upper ($1c$) and lower ($1b$) triangle centers at $\mathbf r_c=(0,\pm a_c/\sqrt{3})$, introduces an additional lattice translation $(I-C_3)\mathbf r_c=\pm\aa_2$, where $I$ is the $2\times2$ identity matrix. Combining this shift with the Bloch translation law [Eq.~\eqref{eq:local-exciton-translation}] yields the unified transformation law (SM Sec.V.A~\cite{SM})
\begin{equation}
\begin{aligned}
\Phi_a\!\left(\mathbf r_c+C_3(\rr-\mathbf r_c),\mathbf0\right)
&=\chi_a(\mathbf r_c)\,\Phi_a(\rr,\mathbf0),\\
\chi_a(\mathbf r_c)&=\e{\ii\KK\cdot(I-C_3)\mathbf r_c}\,\zeta^{m_a}.
\end{aligned}
\label{eq:unified-C3-rotation}
\end{equation}
Because $\KK\cdot(\pm\aa_2)=\pm2\pi/3$ in our convention, the translation phase interferes with the internal rotation phase $\zeta^{m_a}$ to produce distinct $C_{3z}$ eigenvalues $\chi_a(\mathbf r_c)$ at the three Wyckoff centers, as illustrated in Table~\ref{tab:wyckoff}. Whenever $\chi_a(\mathbf r_c)\neq1$, symmetry enforces a node at $\mathbf r_c$ accompanied by a phase winding $w_a=\arg[\chi_a(\mathbf r_c)]/(2\pi/3)\pmod3$.

This accounts for all qualitative features of Figs.~\ref{fig:texture}(e--h) described in Sec.~\ref{sec:emergence}. The $s_e$ component $\Phi_0$ forms a $-2\pi$ vortex at each lattice site ($1a$, $\chi_0=\zeta^{-1}$) and a $+2\pi$ vortex at the lower triangle center ($1b$, $\chi_0=\zeta$), consistent with the nodes and allowed windings in Table~\ref{tab:wyckoff}. It remains finite at the upper center ($1c$), where the unit rotation eigenvalue $\chi_0=1$ permits a nonzero amplitude. The $p_{-,e}$ component $\Phi_1$ peaks at lattice sites ($1a$, $\chi_1=1$) and hosts $+2\pi$ and $-2\pi$ vortices at the upper ($1c$, $\chi_1=\zeta$) and lower ($1b$, $\chi_1=\zeta^{-1}$) triangle centers, respectively.

\subsection{Gapless Collective Modes}
\label{sec:modes}
\begin{figure*}[!t]
\includegraphics[width=\textwidth]{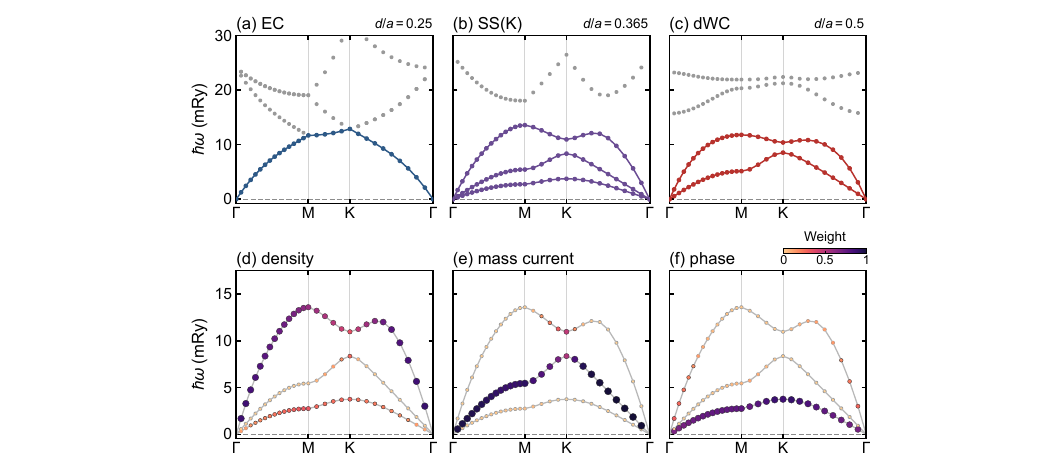}
\caption{Collective modes at $\lambda=1.5$ and $m_h/m_e=0.5$ on a $30\times30$ $k$-mesh. (a--c) Spectra of the EC at $d/a=0.25$, SS($K$) at $d/a=0.365$ and $\nu=0.79$, and the dWC at $d/a=0.50$. Gray dots indicate other low-lying modes. The 1, 3, and 2 gapless branches (lines) match the number of Goldstone zero modes at $\Gamma$. (d--f) Low-energy modes of SS($K$) resolved by probe. The probes are (d) the density $\rho_e+\rho_h$, (e) the transverse mass current $m_e j_{\perp,e}+m_h j_{\perp,h}$, and (f) the order-parameter phase. Marker color and area encode the normalized spectral weight $\mathcal W^\ell_O$ of Eq.~\eqref{eq:spectral-weight}. At each finite momentum, the normalization includes the three gapless modes and a fourth mode above the displayed energy window.}
\label{fig:modes}
\end{figure*}

The collective modes of the representative phases follow from Eq.\eqref{eq:gRPA} in TDHFB theory [Fig.~\ref{fig:modes}]. The Hamiltonian is invariant under continuous translations $\mathbb{R}^2$ and $\U(1)_e\times\U(1)_h$, the separate conservation of electron and hole number. The EC breaks $\U(1)_e\times\U(1)_h$ to the $\U(1)$ of the conserved $N_e-N_h$ and hosts one Goldstone mode in Fig.~\ref{fig:modes}(a). The dWC breaks $\mathbb{R}^2$ to its lattice translations and supports two gapless phonons in Fig.~\ref{fig:modes}(c). Their spectra are qualitatively the same as in the trivial-band bilayer of Ref.~\cite{Jain2026_Roton}. SS($K$) breaks all three symmetries, generated by the two translations and by $N_e+N_h$ [the excitonic $\U(1)$], and therefore has three Goldstone modes~\cite{Poli2024_2DSS,Blakie2025_Honeycomb}, as shown in Fig.~\ref{fig:modes}(b). Without a magnetic field these generators commute, so each yields an independent gapless mode~\cite{Watanabe2014}. The Berry curvature of the electron band does not change this counting~\cite{Dong2025_PhononBerry,Miao2026_Retarded}, but it lifts the degeneracies at the $K$ points in both the dWC and SS($K$)~\cite{Hirsbrunner2026_TopoPhonon}. Thus, the three gapless collective modes of SS($K$) in Fig.~\ref{fig:modes}(b) reflect the coexistence of crystalline order and excitonic phase coherence.

Figures~\ref{fig:modes}(d--f) show the spectral weights of the low-energy collective modes of SS($K$) in the density, transverse mass-current, and order-parameter phase channels, respectively. These channels probe fluctuations of the total density $\rho_e+\rho_h$, the mass current $m_ej_{\perp,e}+m_hj_{\perp,h}$ perpendicular to the wavevector, and the condensate phase about its local equilibrium value, respectively (SM Sec.III.D~\cite{SM}). Among the three gapless branches, the highest-energy branch carries the largest density-channel spectral weight [Fig.~\ref{fig:modes}(d)], the middle branch carries the largest transverse mass-current weight [Fig.~\ref{fig:modes}(e)], and the lowest-energy branch carries most of the phase weight [Fig.~\ref{fig:modes}(f)]. The middle branch corresponds primarily to transverse lattice vibrations, while the upper and lower branches involve coupled longitudinal lattice and condensate-phase oscillations, as in dipolar supersolids~\cite{Blakie2026_Acoustic}. Within the displayed energy window, the charge-density response, $\rho_e-\rho_h$, is weak compared with the total-density response, $\rho_e+\rho_h$. Finally, the TDHFB energy Hessian of SS($K$) is positive definite at all sampled momenta after excluding the three symmetry-enforced Goldstone zero modes, establishing its local dynamical stability.

\section{Conclusion and Discussion}
\label{sec:discussion}

Using self-consistent HFB and TDHFB theory, we have shown that an excitonic SS emerges between uniform EC and dWC in electron--hole bilayers with nontrivial electron-band quantum geometry. Our calculations identify a microscopic vacancy-condensation mechanism in an incommensurate crystal via excitonic self-doping. Electron-band quantum geometry lowers the formation cost of excitonic vacancies and promotes their delocalization and condensation, and the momentum mismatch between the electron- and hole-layer vacancy pockets selects a nonzero condensate quasimomentum. The resulting SS has a positive counterflow stiffness and is locally stable, with three Goldstone modes.

Recent reports of metallic Wigner crystals in rhombohedral multilayer graphene~\cite{Han2026_MetallicWC,Zhou2026_CompetingOrders} and the direct imaging of hole Wigner-solid melting in bilayer MoSe$_2$~\cite{Xiang2025} suggest a natural experimental platform: an electrostatically gated heterostructure that combines electron-doped rhombohedral graphene with a hole-doped transition-metal dichalcogenide across a thin hexagonal boron nitride barrier. The barrier suppresses interlayer tunneling but preserves strong Coulomb attraction. Dual gates allow independent tuning of the carrier-density balance and the graphene displacement field, which controls the graphene band dispersion and quantum geometry. Such dual-gated devices offer a direct route to tune across the melting boundaries of the constituent crystals in search of excitonic-vacancy condensation, although quantitative phase boundaries in realistic devices will also depend on multivalley and spin degeneracies as well as trigonal warping.

An alternative realization is a charge-transfer heterostructure, where a work-function mismatch transfers carriers across the interface to form electron--hole dipoles without requiring separate layer contacts. Interfacial charge transfer has been proposed for graphene coupled to correlated insulators~\cite{lu_synergistic_2023,Miao2026Newton,shi2026correlated} and modulation-doped two-dimensional heterostructures~\cite{arora2025engineering}. Recent experiments have realized such heterostructures in graphene interfaced with CrOCl~\cite{yang_unconventional_2023}, Nb$_3$Cl$_8$~\cite{Gao2025Nb3Cl8,Yang2025_Nb3Cl8_NSR}, and 1T-TaS$_2$~\cite{tilak2024proximity}, as well as transferred $4f$ electron systems~\cite{heavyf_wigner_prl_2025}. Combining rhombohedral graphene with a suitable charge-transfer donor could thus offer a complementary route to the strongly coupled regime explored here.

In two dimensions, thermal phase fluctuations beyond mean-field theory can destroy excitonic superfluidity through a Berezinskii--Kosterlitz--Thouless (BKT) transition~\cite{KosterlitzThouless1973,NelsonKosterlitz1977}. Using the zero-temperature counterflow stiffness $\rho_s(0)$ at the representative SS($K$) point, we estimate an upper BKT temperature scale of approximately $T_{\mathrm{BKT}}^{(0)}\approx 1.14\,\mathrm{K}$ from $k_{\rm{B}}T_{\mathrm{BKT}}^{(0)}=\pi\rho_s(0)/2$~\cite{NelsonKosterlitz1977}. Here we take an electron effective mass of $0.5$ times the free-electron mass and a relative dielectric constant of $4$, corresponding to an effective electron Rydberg energy of $425\,\mathrm{meV}$ and a counterflow stiffness $\rho_s(0)$ of $0.147\,\mathrm{mRy}\approx0.0623\,\mathrm{meV}$. Determining the actual transition temperature requires accounting for thermal and vortex fluctuations, together with the survival of crystalline order.

Experimental identification of the SS would require evidence that crystalline order and excitonic superfluid transport coexist in the same region of the device. Spatially resolved charge imaging could establish crystalline order, as in scanning tunneling microscopy measurements of Wigner solids and crystals in semiconductor heterostructures~\cite{Xiang2025,Li2021_ImagingWC} and charged vortex lattices in double-layer graphene~\cite{Lee2026_ChargedVortexLattice}. Exciton umklapp resonances provide a complementary optical probe~\cite{Smolenski2021,Qi2026}. Counterflow transport measurements, established in graphene and semiconductor bilayers~\cite{Li2017_ExcitonicSuperfluid,Qi2025_ExcitonTransport}, could then search for vanishing counterflow resistance while crystalline order persists. Momentum-resolved interlayer tunneling spectroscopy, which has resolved a Goldstone mode in quantum Hall bilayers~\cite{Spielman2001}, offers a possible further probe of the predicted three gapless Goldstone modes, although its implementation in the proposed heterostructure requires further development. 

The proposed electronic platforms could also provide a setting for exploring how quantum geometry and coherent vacancies influence the dynamics and melting of quantum crystals, including the coupling between superfluid coherence and elasticity~\cite{Dorsey2006} and the role of vacancy condensation in dislocation mobility~\cite{Pretko2018_SupersolidDuality}. Exploring the creation, coupling, and manipulation of these coherent defects could further establish their potential as resources for quantum technologies~\cite{Landa2014_Entanglement}.

\section*{Acknowledgments}
We thank Jainendra Jain for the helpful discussion, together with Xi Dai and Chunli Huang for previous collaborations that initiated this project. Computations were performed on the Roar Collab cluster (RRID:SCR\_026424) of Penn State's Institute for Computational and Data Sciences (RRID:SCR\_025154), with computing credits provided by the Center for Theory of Emergent Quantum Matter (C-TEQ) at Penn State. C.-X.L. also acknowledges support from the Faculty Upskilling Award ICDS\_UP25\_028016 from Penn State's Institute for Computational and Data Sciences. W.M. acknowledges fellowship support from the Center for Theory of Emergent Quantum Matter (C-TEQ) at Penn State and the hospitality of the Aspen Center for Physics, which is supported by a grant from the Simons Foundation (1161654, Troyer).
B.Y. and W.M. acknowledge the financial support by the National Science Foundation (NSF) DMREF Award 2522898.

\section*{Declaration of AI usage}
During the preparation of this work, the authors used Claude Opus 5.5 (Anthropic) and ChatGPT 6 Astra (OpenAI) to assist with code development, plotting scripts, and language polishing. The HFB formalism builds on our companion paper \cite{Jain2026_Roton}. The authors independently reviewed and verified all theoretical derivations, numerical implementations, and computed results, and take full responsibility for the scientific accuracy and content of the manuscript.

\bibliography{references}

\clearpage
\onecolumngrid
\setcounter{section}{0}
\setcounter{equation}{0}
\setcounter{figure}{0}
\setcounter{table}{0}
\renewcommand{\theequation}{S\arabic{equation}}
\renewcommand{\thefigure}{S\arabic{figure}}
\renewcommand{\thetable}{S\arabic{table}}
\renewcommand{\theHequation}{S\arabic{equation}}
\renewcommand{\theHfigure}{S\arabic{figure}}
\renewcommand{\theHtable}{S\arabic{table}}
\renewcommand{\theHsection}{S\Roman{section}}
\addtocontents{toc}{\protect\SMtocon}
\begin{center}
\textbf{\large Supplemental Material for: Excitonic Supersolidity Driven by Quantum Geometry}
\end{center}
\vspace{0.5em}

This Supplemental Material defines the electron--hole bilayer model in Sec.~\ref{sec:sm_model}, formulates crystalline Hartree--Fock--Bogoliubov (HFB) theory in the electron--hole Nambu basis in Sec.~\ref{sec:sm_hfb}, develops the time-dependent Hartree--Fock--Bogoliubov (TDHFB) theory of its collective modes in Sec.~\ref{sec:sm_tdhf}, derives the criterion for the supersolid from the excitonic-vacancy energies of the dipolar Wigner crystal in Sec.~\ref{sec:sm_criterion}, and analyzes the orbital and spatial symmetries of the excitonic pair amplitude in Sec.~\ref{sec:sm_pair_symmetry}.

\tableofcontents
\newpage

\begingroup
\hypersetup{allcolors=navyblue}
\addtocontents{toc}{\protect\begingroup\protect\hypersetup{linkcolor=navyblue}}
\section{Electron--hole bilayer Hamiltonian}
\label{sec:sm_model}
\subsection{Hamiltonian}
\label{sec:sm_interactions}
We consider an electron--hole bilayer with a quantum-geometric electron band and a parabolic hole band. We label the layers by $\alpha\in\{e,h\}$. The system is described by the Hamiltonian
\begin{align}
H={}&H_e+H_h+H_{eh}, \label{eq:sm_H}\\
H_e={}&\sum_{\bk}\frac{\hbar^2k^2}{2m_e}e^\dagger_{\bk}e_{\bk}
+\frac{1}{2S}\sum_{\bk\bk'\bq}v_0(q)\,\FF(\bk+\bq,\bk)\FF(\bk'-\bq,\bk')\,
e^\dagger_{\bk+\bq}e^\dagger_{\bk'-\bq}e_{\bk'}e_{\bk}, \label{eq:sm_He}\\
H_h={}&\sum_{\bk}\frac{\hbar^2k^2}{2m_h}h^\dagger_{\bk}h_{\bk}
+\frac{1}{2S}\sum_{\bk\bk'\bq}v_0(q)\,
h^\dagger_{\bk+\bq}h^\dagger_{\bk'-\bq}h_{\bk'}h_{\bk}, \label{eq:sm_Hh}\\
H_{eh}={}&-\frac{1}{S}\sum_{\bk\bk'\bq}v_1(q)\,\FF(\bk+\bq,\bk)\,
e^\dagger_{\bk+\bq}h^\dagger_{\bk'-\bq}h_{\bk'}e_{\bk}. \label{eq:sm_Heh}
\end{align}
Here $e_{\bk}$ annihilates an electron with momentum $\bk$ and $h_{\bk}$ annihilates a positively charged hole with momentum $\bk$. We consider a finite system of area $S$ with periodic boundary conditions. The second term in $H_{\alpha}$ is the intralayer repulsion with kernel $v_0(q)$, and $H_{eh}$ is the interlayer attraction with kernel $v_1(q)>0$. Since we now work in the band basis, the interaction potential will be dressed by the form factor $\FF(\bk+\bq,\bk)=u^\dagger(\bk+\bq)u(\bk)$ of the electron layer, as discussed below in Sec.~\ref{Sec:lambda-jellium}. The hole layer is assumed to have a trivial band geometry, so its form factor is unity.

In terms of the density operators
\begin{equation}
\rho_e(\bq)=\sum_{\bk}\FF(\bk+\bq,\bk)\,e^\dagger_{\bk+\bq}e_{\bk},\qquad
\rho_h(\bq)=\sum_{\bk}h^\dagger_{\bk+\bq}h_{\bk},
\label{eq:sm_densities}
\end{equation}
the interactions read
\begin{equation}
H_{e,\mathrm{int}}=\frac{1}{2S}\sum_{\bq}v_0(q):\!\rho_e(\bq)\rho_e(-\bq)\!:,\quad
H_{h,\mathrm{int}}=\frac{1}{2S}\sum_{\bq}v_0(q):\!\rho_h(\bq)\rho_h(-\bq)\!:,\quad
H_{eh}=-\frac{1}{S}\sum_{\bq}v_1(q)\,\rho_e(\bq)\rho_h(-\bq),
\label{eq:sm_Hint_density}
\end{equation}
where colons denote normal ordering with respect to the electron--hole vacuum. Each layer has density $n=N/S$, with $N_e=N_h=N$. We define
\begin{equation}
a=\frac{1}{\sqrt{\pi n}},\qquad
a_B^*=\frac{\epsilon_r\hbar^2}{m_ee_C^2},\qquad
r_s=r_s^e=\frac{a}{a_B^*},\qquad
\Ry=\frac{\hbar^2}{2m_ea_B^{*2}}=\frac{e_C^2}{2\epsilon_ra_B^*},
\qquad e_C^2=\frac{e^2}{4\pi\epsilon_0},
\label{eq:sm_units}
\end{equation}
where $\epsilon_r$ is the dielectric constant. $r_s$ is the radius of the disk that contains one electron on average, in units of the effective Bohr radius $a_B^*$ of the electron band. Lengths are measured in units of $a$ and energies in units of effective Rydberg energy $\Ry$. In these units, the kinetic energies are
\begin{equation}
\frac{\hbar^2k^2}{2m_e}=\frac{(ak)^2}{r_s^2}\,\Ry,\qquad
\frac{\hbar^2k^2}{2m_h}=\frac{m_e}{m_h}\,\frac{(ak)^2}{r_s^2}\,\Ry,
\label{eq:sm_kinetic}
\end{equation}
and the Coulomb energy scale is $e_C^2/(\epsilon_ra)=2\Ry/r_s$. The hole layer has the same density as the electron layer. Measured in its own Bohr radius, its interaction parameter is
\begin{equation}
r_s^h=\frac{m_h}{m_e}\,r_s .
\label{eq:sm_rsh}
\end{equation}

The layers are separated by $d$ and screened by two metallic gates, each a distance $D=20a$ from the bilayer midplane. For $q=|\bq|>0$, we use
\begin{equation}
v_0(q)=\frac{2\pi e_C^2}{\epsilon_r q}\tanh(qD),\qquad
v_1(q)=v_0(q)\,\e{-qd}.
\label{eq:sm_coulomb}
\end{equation}
In our calculation, we evaluate the self-energy using the average of $v(q)$ over the hexagonal mesh cell centered at $\bq$. 

\subsection{The \texorpdfstring{$\lambda$}{lambda}-jellium electron band}
\label{Sec:lambda-jellium}

The hole layer provides an ordinary parabolic band. For the electron layer, we start from the two-orbital single-particle Hamiltonian of the $\lambda$-jellium model~\cite{Soejima2025}. Using the length scale $a$ defined in \eqnref{eq:sm_units} and the physical wave vector $\bk$, this Hamiltonian reads
\begin{equation}
h_\lambda(\bk)=\frac{\hbar^2k^2}{2m_e}I_2
+\Delta_{\mathrm b}
\begin{pmatrix}
\lambda^2a^2k^2 & -\lambda a(k_x-\ii k_y)\\
-\lambda a(k_x+\ii k_y) & 1
\end{pmatrix}.
\label{eq:sm_lambda_hamiltonian}
\end{equation}
Here, the Hamiltonian is written in the ordered orbital basis $(s_e,p_{-,e})$, where $s_e$ and $p_{-,e}$ denote the electron $s$ and $p_x-\ii p_y$ orbitals, respectively. $I_2$ is the $2\times2$ identity matrix in this orbital space, $\Delta_{\mathrm b}>0$ is an energy scale setting the minimum band separation, and $\lambda$ is the dimensionless quantum-geometry parameter of Ref.~\cite{Soejima2025}. Diagonalizing \eqnref{eq:sm_lambda_hamiltonian} gives the lower and upper branches,
\begin{align}
\varepsilon_-(\bk)&=\frac{\hbar^2k^2}{2m_e},
\label{eq:sm_lambda_lower_band}\\
\varepsilon_+(\bk)&=\frac{\hbar^2k^2}{2m_e}+\Delta_{\mathrm b}(1+\lambda^2a^2k^2).
\label{eq:sm_lambda_upper_band}
\end{align}
We take $\Delta_{\mathrm b}\to\infty$, which sends the upper branch in \eqnref{eq:sm_lambda_upper_band} to infinite energy, and retain only the lower band.
Its dispersion in \eqnref{eq:sm_lambda_lower_band} is parabolic and independent of $\lambda$, while its normalized orbital spinor is
\begin{equation}
u(\bk)=\frac{1}{\sqrt{1+\lambda^2a^2k^2}}
\begin{pmatrix}1\\ \lambda a\,(k_x+\ii k_y)\end{pmatrix}.
\label{eq:sm_spinor}
\end{equation}
Projecting the interaction onto the lower band using \eqnref{eq:sm_spinor} replaces the plane-wave density operator by \eqnref{eq:sm_densities} with the form factor
\begin{equation}
\FF(\bk',\bk)=u^\dagger(\bk')u(\bk)
=\frac{1+\lambda^2a^2\,(k'_x-\ii k'_y)(k_x+\ii k_y)}
{\sqrt{(1+\lambda^2a^2k'^2)(1+\lambda^2a^2k^2)}},
\qquad \FF(\bk,\bk')=\FF^*(\bk',\bk).
\label{eq:sm_formfactor}
\end{equation}
For $\lambda=0$ the form factor is unity and the electron layer reduces to the conventional jellium model. For $\lambda\neq0$, the band carries the Berry curvature
\begin{equation}
\Omega(\bk)=\frac{2\lambda^2a^2}{(1+\lambda^2a^2k^2)^2}.
\label{eq:sm_berry}
\end{equation}
 The curvature is concentrated at $k\lesssim1/(\lambda a)$. Since the kinetic energy is parabolic and independent of $\lambda$, the spinor affects the system only through the form factors of the density operator in \eqnref{eq:sm_Hint_density}.

\section{Hartree--Fock--Bogoliubov theory}
\label{sec:sm_hfb}

\subsection{Lattice setup}
\label{sec:sm_lattice_setup}

To accommodate crystalline order, we take the density profiles of both layers to have the same periodicity, with the equal particle number $N_e=N_h$. Its primitive vectors $\aa_1$ and $\aa_2$ have length $a_c$, its lattice vectors are denoted by $\RR_L$, and its reciprocal lattice vectors are $\bG$. The unit cell area is $\Auc=\sqrt3a_c^2/2$, and the sample contains $\Nuc=S/\Auc$ cells. At equal carrier densities, the two layers have the same filling and number of carriers $\nu=n\Auc=N/\Nuc$ per unit cell, so that $\Auc=\pi\nu a^2$.
We treat $\nu$ as a variational parameter at fixed density $n$. The commensurate crystal has $\nu=1$ and for $\nu<1$, the vacancy fraction in each layer is $x=1-\nu$. States at different fillings are compared by their energy per electron--hole pair, $\mathcal{E}=E/N$.

Momenta are decomposed as $\bk=\bkbar+\bG$ and transfers as $\bq=\bqbar+\bQ$, with $\bkbar$ and $\bqbar$ in the first Brillouin zone. The reciprocal vectors $\bG$ and $\bQ$ both label plane-wave components.

\subsection{Nambu spinor}
\label{sec:sm_nambu}

We use the electron and hole operators $e$ and $h$ defined in Sec.~\ref{sec:sm_model}. The variational space allows interlayer excitonic order parameter, $\langle he\rangle\neq0$, while imposing $\langle ee\rangle=\langle hh\rangle=\langle e^\dagger h\rangle=0$.

To allow the excitonic condensate to carry a finite quasimomentum $\PP$, we write
\begin{equation}
\pp_{\bG}(\bkbar)=\bkbar+\bG+\PP/2,\qquad
\alpha_{\bG}(\bkbar)=\alpha_{\pp_{\bG}(\bkbar)},\quad \alpha\in\{e,h\}.
\label{eq:sm_basis} 
\end{equation}
 The Nambu spinor instead combines $e_{\bG}(\bkbar)$ with $h^\dagger_{\bG}(-\bkbar)$,
\begin{equation}
\Psi_{\bkbar}=
\begin{pmatrix}
e_{\bkbar+\bG_1+\PP/2}\\ \vdots\\ e_{\bkbar+\bG_{N_G}+\PP/2}\\
h^\dagger_{-\bkbar+\bG_1+\PP/2}\\ \vdots\\ h^\dagger_{-\bkbar+\bG_{N_G}+\PP/2}
\end{pmatrix}
=\begin{pmatrix}\{e_{\bG}(\bkbar)\}_{\bG}\\ \{{h^\dagger_{\bG}(-\bkbar)}\}_{\bG}\end{pmatrix},
\label{eq:sm_nambu}
\end{equation}
where $N_G$ is the number of retained reciprocal lattice vectors. The electron and hole-creation components carry momenta $\bkbar+\bG+\PP/2$ and $-\bkbar+\bG+\PP/2$, respectively. 

The normal density matrices are defined as
\begin{equation}
\rho^\alpha_{\bG\bG'}(\bkbar)
=\langle\alpha^\dagger_{\pp_{\bG'}(\bkbar)}\alpha_{\pp_{\bG}(\bkbar)}\rangle.
\label{eq:density_matrix_def}
\end{equation}
The state is specified by the $2N_G\times2N_G$ Hermitian generalized density matrix with indices $a=(\alpha,\bG)$ and $b=(\alpha',\bG')$, where $\alpha,\alpha'\in\{e,h\}$
\begin{equation}
\Gamma_{ab}(\bkbar)=\langle\Psi^\dagger_{\bkbar,b}\Psi_{\bkbar,a}\rangle,
\qquad
\Gamma(\bkbar)=\begin{pmatrix}\rho^e(\bkbar)&\Phi(\bkbar)\\
\Phi^\dagger(\bkbar)&I-[\rho^h(-\bkbar)]^{\mathrm{T}}\end{pmatrix},
\label{eq:sm_blocks}
\end{equation}

\begin{equation}
\Phi_{\bG\bG'}(\bkbar)=\langle h_{\bG'}(-\bkbar)e_{\bG}(\bkbar)\rangle .
\label{eq:sm_carrier_blocks}
\end{equation}
The off-diagonal block $\Phi$ describes the excitonic coherence. 
The excitonic coherence matrix $\Phi_{\bG\bG'}(\bkbar)$ contains the interlayer excitonic coherence with momenta $\PP+\bG+\bG'$, allowing spatial modulation of the condensate in the supersolid. For $\PP=0$ and $\bG'=-\bG$, the excitonic coherence connects opposite carrier momenta, recovering the zero-momentum condensate considered in our previous work~\cite{Jain2026_Roton}. The normal blocks $\rho^e$ and $\rho^h$ determine the carrier-density Fourier components at reciprocal-lattice vectors $\bQ$:
\begin{equation}
\begin{aligned}
n_e(\bQ)&
=\frac1S\sum_{\bkbar,\bG}\FF\big(\pp_{\bG}(\bkbar),\pp_{\bG+\bQ}(\bkbar)\big)
\rho^e_{\bG+\bQ,\bG}(\bkbar),\\
n_h(\bQ)&
=\frac1S\sum_{\bkbar,\bG}\rho^h_{\bG+\bQ,\bG}(\bkbar).
\end{aligned}
\label{eq:sm_nQ}
\end{equation}
The real-space density is $n_\alpha(\rr)=\sum_{\bQ}n_\alpha(\bQ)\e{\ii\bQ\cdot\rr}$, with $n_\alpha(-\bQ)=n_\alpha(\bQ)^*$ and $n_\alpha(0)=N_\alpha/S$.

\subsection{HFB Hamiltonian and interaction channels}
\label{sec:sm_hfb_fields}
We formulate the zero-temperature HFB theory in the grand-canonical ensemble, with electron and hole chemical potentials $\mu_e$ and $\mu_h$. The grand-canonical Hamiltonian $\mathcal K$ and carrier-number operators $\hat N_\alpha$, are
\begin{align}
\mathcal K&=H-\mu_e\hat N_e-\mu_h\hat N_h,\label{eq:sm_grand_canonical}\\
\hat N_\alpha&=\sum_{\pp}\alpha^\dagger_{\pp}\alpha_{\pp}.\label{eq:sm_number_operator}
\end{align}
For an HFB state, the grand potential is $\Omega=\langle\mathcal K\rangle=E-\mu_e N_e-\mu_h N_h$, with $E=\langle H\rangle$ and $N_\alpha=\langle\hat N_\alpha\rangle$.

We decouple the interactions in the normal-density and interlayer excitonic coherence channels defined in \eqnref{eq:density_matrix_def} and \eqnref{eq:sm_carrier_blocks}. The normal terms contain the kinetic Hamiltonian and the Hartree and Fock self-energies, denoted by $\Sigma^{\mathrm{H}}_\alpha$ and $\Sigma^{\mathrm{F}}_\alpha$, while the off-diagonal self-energy $\Sigma^{\mathrm{X}}$ describes excitonic coherence. These self-energies are $N_G\times N_G$ matrices in reciprocal-lattice indices. In the folded plane-wave basis, the kinetic Hamiltonians defined in Eqs.~\eqref{eq:sm_He} and~\eqref{eq:sm_Hh} have matrix elements
\begin{equation}
[T_\alpha(\bkbar)]_{\bG\bG'}=\delta_{\bG\bG'}\frac{\hbar^2|\pp_{\bG}(\bkbar)|^2}{2m_\alpha},\qquad \alpha=e,h.
\label{eq:sm_T}
\end{equation}
For the nonzero reciprocal-lattice transfer, $\bQ=\bG-\bG'\ne0$,
the electron and hole Hartree self-energies are
\begin{align}
{}[\Sigma^{\mathrm{H}}_e(\bkbar)]_{\bG\bG'}&=
\FF\big(\pp_{\bG}(\bkbar),\pp_{\bG'}(\bkbar)\big)
\left[v_0(Q)n_e(\bQ)-v_1(Q)n_h(\bQ)\right],\label{eq:sm_SigmaH}\\
[\Sigma^{\mathrm{H}}_h(\bkbar)]_{\bG\bG'}&=
 v_0(Q)n_h(\bQ)-v_1(Q)n_e(\bQ).
\label{eq:sm_SigmaH_h}
\end{align}

To write the intralayer Fock self-energy for both layers, we define the layer-dependent form factors
\begin{align}
\FF_e(\pp,\pp')&=\FF(\pp,\pp'),\quad \FF_h(\pp,\pp')=1.
\label{eq:sm_layer_form_factors}
\end{align}
The Fock self-energy for layer $\alpha=e,h$ is
\begin{equation}
\begin{aligned}
{}[\Sigma^{\mathrm{F}}_\alpha(\bkbar)]_{\bG\bG'}={}&-\frac1S\sum_{\bkbar',\bG''}
 v_0\big(|\bkbar-\bkbar'-\bG''|\big)
 \FF_\alpha\big(\pp_{\bG}(\bkbar),\pp_{\bG+\bG''}(\bkbar')\big)\\
&\times\FF_\alpha\big(\pp_{\bG'+\bG''}(\bkbar'),\pp_{\bG'}(\bkbar)\big)
 \rho^\alpha_{\bG+\bG'',\bG'+\bG''}(\bkbar'),
\end{aligned}
\label{eq:sm_SigmaF}
\end{equation}
Here $\bG''$ is a reciprocal-lattice vector, and the exchanged physical momentum in \eqnref{eq:sm_SigmaF} is
\begin{equation}
\pp_{\bG}(\bkbar)-\pp_{\bG+\bG''}(\bkbar')=\bkbar-\bkbar'-\bG''.\label{eq:sm_exchange_transfer}
\end{equation}
The interlayer excitonic coherence self-energy is
\begin{equation}
[\Sigma^{\mathrm{X}}(\bkbar)]_{\bG\bG'}=-\frac1S\sum_{\bkbar',\mathbf{G''}}
v_1\big(|\bkbar-\bkbar'-\mathbf{G''}|\big)\,
\FF\big(\pp_{\bG}(\bkbar),\pp_{\bG+\mathbf{G''}}(\bkbar')\big)
\Phi_{\bG+\mathbf{G''},\bG'-\mathbf{G''}}(\bkbar').
\label{eq:sm_SigmaX}
\end{equation}

The normal Hamiltonian in layer $\alpha$ is

\begin{equation}
h_\alpha(\bkbar)=T_\alpha(\bkbar)+\Sigma^{\mathrm{H}}_\alpha(\bkbar)+\Sigma^{\mathrm{F}}_\alpha(\bkbar).
\label{eq:sm_normal_hamiltonian}
\end{equation}

In the Nambu basis of \eqnref{eq:sm_nambu}, the resulting $2N_G\times2N_G$ Bogoliubov--de Gennes (BdG) matrix is

\begin{equation}
\mathcal H(\bkbar)=
\begin{pmatrix}
h_e(\bkbar)-\mu_e I & \Sigma^{\mathrm{X}}(\bkbar)\\
\Sigma^{\mathrm{X}\dagger}(\bkbar) & \mu_h I-h_h^{\mathrm{T}}(-\bkbar)
\end{pmatrix}.
\label{eq:sm_HFB}
\end{equation}
Using the normal Hamiltonian $h_\alpha$ of Eq.~\eqref{eq:sm_normal_hamiltonian}, the total HFB energy is
\begin{equation}
E=\frac12\sum_{\bkbar,\alpha=e,h}\Tr\!\left[
\bigl(T_\alpha(\bkbar)+h_\alpha(\bkbar)\bigr)\rho^\alpha(\bkbar)\right]
+\Re\sum_{\bkbar}\Tr\!\left[\Sigma^{\mathrm{X}}(\bkbar)\Phi^\dagger(\bkbar)\right].
\label{eq:sm_energy_channels}
\end{equation}
The traces run over reciprocal-lattice indices. The factor of $1/2$ prevents double counting of the Hartree and Fock energies.

\subsection{Self-consistency calculation}
\label{sec:sm_selfconsistency}
We determine the generalized density matrix $\Gamma(\bkbar)$ self-consistently by diagonalizing the HFB Hamiltonian and occupying its negative-energy eigenstates. Since excitonic coherence allows fluctuations in the carrier numbers, we adjust the chemical potentials to fix their average values.
The electron and hole density constraints are ($N=\nu\Nuc$)
\begin{align}
N_e&=\sum_{\bkbar}\Tr\rho^e(\bkbar)=N,\label{eq:sm_constraints}\\
N_h&=\sum_{\bkbar}\Tr\rho^h(\bkbar)=N.\label{eq:sm_hole_constraint}
\end{align}
The block structure of $\Gamma$ in \eqnref{eq:sm_blocks} also gives the trace identity
\begin{equation}
\sum_{\bkbar}\Tr\Gamma(\bkbar)=\Nuc N_G+N_e-N_h=\Nuc N_G,
\label{eq:sm_nambu_trace_identity}
\end{equation}
under the equal-density constraints in Eqs.~\eqref{eq:sm_constraints} and~\eqref{eq:sm_hole_constraint}. Thus, equal electron and hole numbers require $\Nuc N_G$ occupied states among the $2\Nuc N_G$ Nambu eigenstates, summed over all crystal momenta.

We decompose the chemical potentials into their symmetric and antisymmetric combinations, $\mu_X=(\mu_e+\mu_h)/2$ and $\mu_c=(\mu_e-\mu_h)/2$, where $2\mu_X$ acts as the exciton chemical potential. We then write
\begin{align}
&\mathcal H(\bkbar)=\mathcal H_{\mathrm{MF}}(\bkbar)-\mu_X\tau^z-\mu_c I,\label{eq:sm_chemical_potentials}\\
&\mathcal H(\bkbar)z_n(\bkbar)=\xi_{n\bkbar}z_n(\bkbar).\label{eq:sm_full_hfb_eigenproblem}
\end{align}
Here $\mathcal H_{\mathrm{MF}}(\bkbar)$ is obtained from the BdG matrix in \eqnref{eq:sm_HFB} by removing the explicit chemical-potential terms ($\mu_e=\mu_h=0$) while retaining the self-energies of the current iteration, and $\tau^z=\diag(I,-I)$ acts in Nambu space.

For each trial $\mu_X$, we fill the spectrum of $\mathcal H_{\mathrm{MF}}(\bkbar)-\mu_X\tau^z$ up to $\mu_c$ so that the total occupation over all momenta is $\Nuc N_G$, enforcing $N_e=N_h$.
We then adjust $\mu_X$ to obtain $N_e=N$, update the self-energies from $\Gamma$, and repeat until convergence. 

\addtocontents{toc}{\protect\endgroup}
\endgroup
\ifcsdef{r@eq:sm_HFB}{\csletcs{r@eq:sm_nambu_grand_operator}{r@eq:sm_HFB}}{}

\subsection{Order parameters and superfluid stiffness}
\label{sec:sm_order_parameters}

Crystalline order is measured by the following quantity:
\begin{equation}
\bar\eta_\alpha=\frac{1}{6n}\sum_{j=1}^{6}|n_\alpha(\bQ_j)|,
\label{eq:sm_eta}
\end{equation}
where $\bQ_j$ are the six shortest nonzero reciprocal lattice vectors and $n=N/S$.

To probe the excitonic coherence, we define the excitonic pair amplitude as
\begin{equation}
\begin{aligned}
\Phi_a(\rr,\boldsymbol\rho)&=\langle\hat h(\rr-\frac{\mathbf{\rho}}{2})\hat e_a(\rr+\frac{\mathbf{\rho}}{2})\rangle\\
&=\frac{1}{S}\sum_{\bkbar,\bG\bG'}
u_a\big(\pp^e_{\bG}(\bkbar)\big)\Phi_{\bG\bG'}(\bkbar)
\e{\ii(\PP+\bG+\bG')\cdot\rr}
\e{\ii[\bkbar+(\bG-\bG')/2]\cdot\boldsymbol\rho},
\end{aligned}
\label{eq:sm_bilocal}
\end{equation}
with $\hat{\bs e}(\rr)=S^{-1/2}\sum_{\bk}u(\bk)\e{\ii\bk\cdot\rr}e_{\bk}$, $\hat h(\rr)=S^{-1/2}\sum_{\bk}\e{\ii\bk\cdot\rr}h_{\bk}$, and $a=0,1$ for the $s_e$ and $p_{-,e}$ orbitals. The local order parameter is
\begin{equation}
\bs\Phi(\rr)=\begin{pmatrix}\Phi_0(\rr,\mathbf 0)\\ \Phi_1(\rr,\mathbf 0)\end{pmatrix}=\langle\hat h(\rr)\hat{\bs e}(\rr)\rangle,
\label{eq:sm_Phi}
\end{equation}
and under a lattice translation
\begin{equation}
\Phi_a(\rr+\RR_L,\boldsymbol\rho)=\e{\ii\PP\cdot\RR_L}\Phi_a(\rr,\boldsymbol\rho).
\label{eq:sm_bilocal_bloch}
\end{equation}
For a pure zero-temperature HFB state, the generalized density matrix satisfies the projector identity
\begin{equation}
\Gamma^2(\bkbar)=\Gamma(\bkbar)
\label{eq:sm_projector_identity}
\end{equation}
at each $\bkbar$. Its electron--electron block gives
\begin{equation}
(\Gamma^2)_{ee} = (\rho^e)^2 + \Phi\Phi^\dagger = \Gamma_{ee} = \rho^e.
\end{equation}
Then we can define the global coherence as:
\begin{equation}
\mathcal C^2=\frac1N\sum_{\bkbar}\Tr[\Phi(\bkbar)\Phi^\dagger(\bkbar)]
=\frac1N\sum_{\bkbar}\Tr\big[\rho^e(\bkbar)-\rho^e(\bkbar)^2\big],
\label{eq:sm_C}
\end{equation}
where the $0\le\mathcal C^2\le1$.

We solve the self-consistent equations in three variational families: crystallization with $\Phi=0$ (dWC), diagonal $\rho^\alpha$ with $\Phi_{\bG\bG'}(\bkbar)=\phi_{\bG}(\bkbar)\delta_{\bG',-\bG}$ (EC), and unconstrained $\rho^\alpha$ and $\Phi$ (supersolid). The phases are defined by
\begin{equation}
\begin{aligned}
\mathrm{dWC}:&\ \bar\eta_\alpha>0,\ \mathcal C^2=0,\ \nu=1,\\
\mathrm{EC}:&\ \bar\eta_\alpha=0,\ \mathcal C^2>0,\\
\mathrm{SS}:&\ \bar\eta_\alpha>0,\ \mathcal C^2>0.
\end{aligned}
\label{eq:sm_phases}
\end{equation}
We focus on two supersolid phases, SS($\Gamma$) and SS($K$), with condensate quasimomenta $\PP=0$ and $\PP=\KK$, respectively, and two uniform excitonic condensates, EC($n$) and EC($c$), whose pairs carry total internal angular momenta $0$ and $-\hbar$, respectively. At fixed carrier density, we compare self-consistent solutions within each variational family over the sampled fillings $\nu$ and, for $\mathcal C^2>0$, condensate quasimomenta $\PP$. We then compare the lowest energies per electron--hole pair among the families.

To further justify the stability of the supersolid phases, we consider a phase twist $\bs\Phi(\rr)\to\e{\ii\qq\cdot\rr}\bs\Phi(\rr)$ which shifts the equilibrium condensate quasimomentum $\PP_0$ by $\qq$ and drives opposite electrical currents (counterflow) in the two layers.
We obtain the counterflow stiffness from the quadratic energy cost per unit area by taking symmetric differences of the relaxed HFB energy per pair $\mathcal E_*(\PP)=E_*(\PP)/N$ at fixed lattice and carrier numbers,
\begin{equation}
\rho_{s,ij}
=\left.\frac{1}{S}\frac{\partial^2 E_*(\PP)}{\partial P_i\,\partial P_j}\right|_{\PP=\PP_0}
=\left.\frac{1}{\pi}\frac{\partial^2\mathcal E_*(\PP_0+\qq)}{\partial(aq_i)\,\partial(aq_j)}\right|_{\qq=\mathbf 0},
\qquad i,j=x,y.
\label{eq:sm_relaxed_stiffness_tensor}
\end{equation}

Figure~\ref{fig:sm_phase_atlas} summarizes the phase comparisons and superfluid properties along the two parameter cuts shown in main-text Fig.~1(b,c). Panels (a,e) show the phase diagrams and the computed parameter points, while panels (b,f) show the coherence $\mathcal C^2$, defined in \eqnref{eq:sm_C}, of the lowest-energy state at each point. Panels (c,g) show the mean of the two eigenvalues of the counterflow stiffness tensor $\rho_{s,ij}$ in \eqnref{eq:sm_relaxed_stiffness_tensor}. Both eigenvalues are positive at all 60 supersolid points, demonstrating finite counterflow stiffness in both spatial directions. We also find the tensor $\rho_{s,ij}$ is approximately isotropic. For the representative SS($K$) state at $\lambda=1.5$, $m_h/m_e=0.5$, $d/a=0.365$, and $\nu=0.79$, the two eigenvalues are $0.14662\mRy$ with $N_G=37$ and $0.14655\mRy$ with $N_G=61$ plane waves per layer. Panels (d,h) show the energy difference between each supersolid state and its closest competing phase.

\begin{figure}[!t]
\centering
\includegraphics[width=\textwidth]{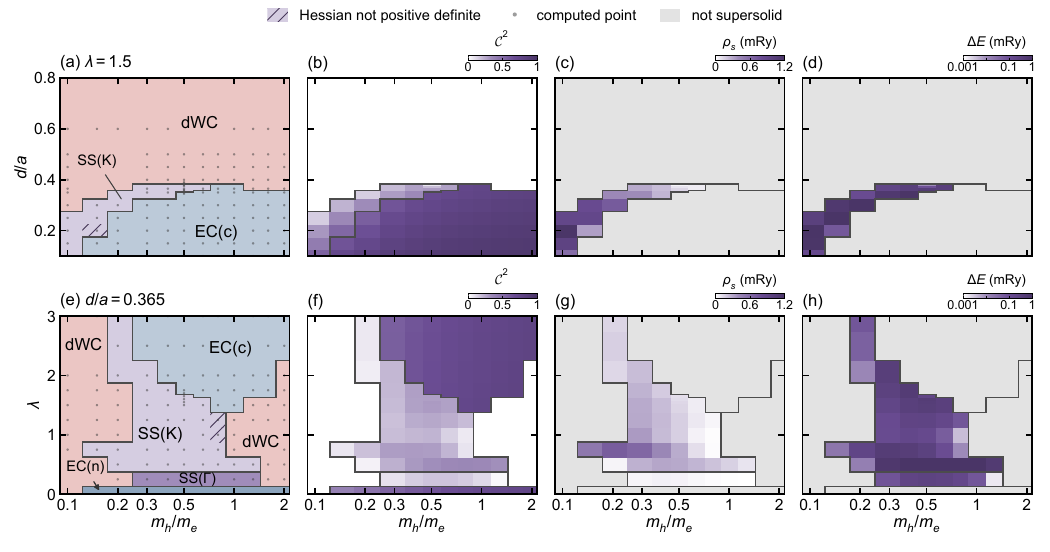}
\caption{{Phase diagrams and supersolid properties along the $\lambda=1.5$ [(a)--(d)] and $d/a=0.365$ [(e)--(h)] cuts of main-text Fig.~1(b,c).
(a,e) Ground-state phases at all computed points (dots), with hatching marking supersolid cells where the TDHFB energy Hessian along $\Gamma$--$M$--$K$--$\Gamma$ is not positive definite.
(b,f) Global coherence $\mathcal C^2$ [Eq.~\eqref{eq:sm_C}] of the lowest-energy state.
(c,g) Relaxed counterflow stiffness $\rho_s$ (mean eigenvalue of $\rho_{s,ij}$) in the supersolid region.
(d,h) Energy gain $\Delta E$ per electron--hole pair of the supersolid over the lowest competing normal or EC state (logarithmic scale, saturated above $1\mRy$).
Solid lines mark the phase boundaries of main-text Fig.~1, and gray cells in (c,d,g,h) denote non-supersolid states.}}
\label{fig:sm_phase_atlas}
\end{figure}

\section{Time-dependent Hartree--Fock--Bogoliubov theory of the collective modes}
\label{sec:sm_tdhf}

\subsection{Linearized equation of motion for  generalized density matrix}

In the time-dependent Hartree--Fock--Bogoliubov (TDHFB) theory, the normal densities and excitonic coherence evolve together~\cite{rin80,co2023introducingrandomphaseapproximation,THOULESS1960225,Thouless1961}. The time evolution of the generalized density matrix is governed by the Liouville equation:
\begin{equation}
\qquad \ii\hbar\,\partial_t\Gamma=[\mathcal H[\Gamma],\Gamma].
\label{eq:sm_liouville}
\end{equation}

Let $\Gamma_0$ be a stationary HFB solution and $\delta\Gamma=\Gamma-\Gamma_0$. In the HFB eigenbasis, we use $a,b$ to label arbitrary bands, $i,j$ for occupied bands, and $m,n$ for unoccupied bands. When crystal momentum is not shown explicitly, each index labels both a band and its crystal momentum. At zero temperature, each HFB eigenstate in \eqnref{eq:sm_full_hfb_eigenproblem} is either occupied or empty, with occupation$
\eta_a=\Theta(-\xi_a).
\label{eq:sm_hfb_zero_temperature_occupation}$
The stationary generalized density matrix is therefore diagonal in the HFB eigenbasis, with diagonal entries $\eta_a$. Substituting $\Gamma=\Gamma_0+\delta\Gamma$ into the projector identity in Eq.~\eqref{eq:sm_projector_identity} and retaining terms linear in $\delta\Gamma$ gives
$
\Gamma_0\delta\Gamma+\delta\Gamma\Gamma_0=\delta\Gamma.
\label{eq:sm_linearized_projector_identity}
$
Taking its matrix elements in the HFB eigenbasis yields
\begin{equation}
(\eta_a+\eta_b-1)\delta\Gamma_{ab}=0.
\label{eq:sm_linearized_projector_elements}
\end{equation}
If both states are occupied or both are empty, this condition requires $\delta\Gamma_{ab}=0$. Thus, to first order, a nonzero matrix element $\delta\Gamma_{ab}$ can only connect an occupied state to an empty state, or vice versa.

Linearizing Eq.~\eqref{eq:sm_liouville} in the eigenbasis of Eq.~\eqref{eq:sm_full_hfb_eigenproblem}, with occupations given by Eq.~\eqref{eq:sm_hfb_zero_temperature_occupation}, gives
\begin{equation}
\ii\hbar\,\partial_t\delta\Gamma_{ab}
=(\xi_a-\xi_b)\delta\Gamma_{ab}+(\eta_b-\eta_a)\,\delta\mathcal H_{ab}.
\label{eq:sm_eom}
\end{equation}
In the electron--hole Nambu basis, the variation of the HFB matrix in Eq.~\eqref{eq:sm_HFB} is
\begin{equation}
\delta\mathcal H=
\begin{pmatrix}
\delta\Sigma^H_e+\delta\Sigma^F_e&\delta\Sigma^X\\
(\delta\Sigma^X)^\dagger&-(\delta\Sigma^H_h+\delta\Sigma^F_h)^T
\end{pmatrix}.
\label{eq:sm_dSigma}
\end{equation}
The transpose in the hole block exchanges both momentum and reciprocal-lattice indices.

The Hartree, Fock, and excitonic coherence variations are expressed below using the density matrices defined in Eqs.~\eqref{eq:density_matrix_def} and~\eqref{eq:sm_carrier_blocks}:
\begin{align}
[\delta\Sigma^H_\alpha]_{\pp\pp'}
&=\FF_\alpha(\pp,\pp')\sum_{\alpha'}v_{\alpha\alpha'}(q)\,\delta n_{\alpha'}(\bq),\qquad \bq\ne0,
\label{eq:sm_kernel_H}\\
[\delta\Sigma^F_\alpha]_{\pp\pp'}
&=-\frac1S\sum_{\bk\bk'}\delta_{\pp+\bk',\bk+\pp'}
v_0(|\pp-\bk|)\FF_\alpha(\pp,\bk)\FF_\alpha(\bk',\pp')\,
\delta\rho^\alpha_{\bk\bk'},
\label{eq:sm_kernel_F}\\
[\delta\Sigma^X]_{\pp\pp'}
&=-\frac1S\sum_{\bk\bk'}\delta_{\pp+\pp',\bk+\bk'}
v_1(|\pp-\bk|)\FF(\pp,\bk)\,\delta\Phi_{\bk\bk'},
\label{eq:sm_kernel_X}
\end{align}
with the form factors $\FF$ and $\FF_\alpha$ defined in Eqs.~\eqref{eq:sm_formfactor} and~\eqref{eq:sm_layer_form_factors}, respectively, and the interaction kernels $v_{ee}=v_{hh}=v_0$ and $v_{eh}=v_{he}=-v_1$. The Hartree term uses the density fluctuation at $\bq=\pp-\pp'$,
\begin{equation}
\delta n_\alpha(\bq)=\frac1S\sum_{\bk}
\FF_\alpha(\bk-\bq,\bk)\,\delta\rho^\alpha_{\bk,\bk-\bq}.
\label{eq:sm_delta_n}
\end{equation}
At fixed carrier numbers, $\delta n_\alpha(\mathbf 0)=\delta N_\alpha/S=0$.

\subsection{gRPA equation}
\label{sec:sm_grpa_construction}

We project Eq.~\eqref{eq:sm_eom} onto transitions from an occupied HFB band $i$ to an unoccupied HFB band $m$. To make the momentum transfer explicit, we write $\delta\Gamma_{ab}(\bkbar,\bqbar,t)=\delta\Gamma_{a,\bkbar+\bqbar;\,b,\bkbar}(t)$, where $\bkbar+\bqbar$ is folded back into the first Brillouin zone when necessary. We then set $a=m$ and $b=i$, so that the unoccupied state has momentum $\bkbar+\bqbar$ and the occupied state has momentum $\bkbar$. Their occupation difference is $\eta_{i,\bkbar}-\eta_{m,\bkbar+\bqbar}=1$, and Eq.~\eqref{eq:sm_eom} becomes
\begin{equation}
\ii\hbar\,\partial_t\delta\Gamma_{mi}(\bkbar,\bqbar)
 =(\xi_{m,\bkbar+\bqbar}-\xi_{i,\bkbar})\,\delta\Gamma_{mi}(\bkbar,\bqbar)
  +\delta\mathcal H_{mi}(\bkbar,\bqbar).
\label{eq:sm_forward_eom}
\end{equation}

To obtain $\delta\mathcal H_{mi}$ in Eq.~\eqref{eq:sm_forward_eom}, we first express the density operators of Eq.~\eqref{eq:sm_densities} in the HFB eigenbasis of Eq.~\eqref{eq:sm_full_hfb_eigenproblem}. Let $z_{\alpha\bG,a}(\bkbar)$ denote the $(\alpha,\bG)$ component of the HFB eigenvector $z_a(\bkbar)$ defined by Eq.~\eqref{eq:sm_full_hfb_eigenproblem}, where $a=1,\ldots,2N_G$. For momentum transfer $\bq=\bqbar+\bQ$, the layer-density matrix elements between HFB bands $b$ and $a$ are
\begin{equation}
\begin{aligned}
\FF^{\mathrm{HFB}}_{e,ab}(\bkbar+\bq,\bkbar)
={}&\sum_{\bG}z^*_{e,\bG+\bQ,a}(\bkbar+\bqbar)\FF_e\!\left(\pp_{\bG+\bQ}(\bkbar+\bqbar),\pp_{\bG}(\bkbar)\right)
z_{e,\bG,b}(\bkbar),
\end{aligned}
\label{eq:sm_hfb_density_formfactor_e}
\end{equation}
\begin{equation}
\FF^{\mathrm{HFB}}_{h,ab}(\bkbar+\bq,\bkbar)
=-\sum_{\bG}z^*_{h,\bG-\bQ,a}(\bkbar+\bqbar)z_{h,\bG,b}(\bkbar).
\label{eq:sm_hfb_density_formfactor_h}
\end{equation}
Here $\pp_{\bG}$ is defined in Eq.~\eqref{eq:sm_basis}, and the original layer form factors are defined in Eqs.~\eqref{eq:sm_formfactor} and~\eqref{eq:sm_layer_form_factors}. The hole expression uses $\FF_h=1$, with the minus sign arising from fermionic reordering in the Nambu basis. 

Substituting these matrix elements into the density--density interaction of Eq.~\eqref{eq:sm_Hint_density} gives
\begin{equation}
\begin{aligned}
&V_{a,\bkbar+\bqbar;\,a',\bkbar';\,b',\bkbar'+\bqbar;\,b,\bkbar}=\frac{1}{S}\sum_{\bQ,\alpha,\alpha'}v_{\alpha\alpha'}(|\bq|)\,
\FF^{\mathrm{HFB}}_{\alpha,ab}(\bkbar+\bq,\bkbar)
\left[\FF^{\mathrm{HFB}}_{\alpha',b'a'}(\bkbar'+\bq,\bkbar')\right]^*.
\end{aligned}
\label{eq:sm_grpa_interaction}
\end{equation}

We use $1,\ldots,4$ to label single-particle states, including their crystal momenta, and define the antisymmetrized interaction as $\overline V_{1,2,3,4}=V_{1,2,3,4}-V_{1,2,4,3}$, where $V$ is given in Eq.~\eqref{eq:sm_grpa_interaction}. The direct and exchange contributions to the induced field are then combined as $\delta\mathcal H_{1,2}=\sum_{3,4}\overline V_{1,4,3,2}\,\delta\Gamma_{3,4}$. By Eq.~\eqref{eq:sm_linearized_projector_elements}, only matrix elements connecting occupied and unoccupied states contribute. Writing their momentum labels explicitly gives
\begin{equation}
\begin{aligned}
\delta\mathcal H_{mi}(\bkbar,\bqbar)
={}&\sum_{\bkbar',n,j}
 \overline V_{m\bkbar+\bqbar,j\bkbar',n\bkbar'+\bqbar,i\bkbar}\,
 \delta\Gamma_{nj}(\bkbar',\bqbar)\\
 &+\sum_{\bkbar',n,j}
 \overline V_{m\bkbar+\bqbar,n\bkbar'-\bqbar,j\bkbar',i\bkbar}\,
 \delta\Gamma_{jn}(\bkbar'-\bqbar,\bqbar).
\end{aligned}
\label{eq:sm_forward_induced_field}
\end{equation}
Both density blocks carry momentum $\bqbar$. 
After substituting Eq.~\eqref{eq:sm_forward_induced_field} into Eq.~\eqref{eq:sm_forward_eom}, we collect the band-energy difference and the first interaction sum of Eq.~\eqref{eq:sm_forward_induced_field} into the matrix $A$, and the second interaction sum of Eq.~\eqref{eq:sm_forward_induced_field} into the matrix $B$. Their matrix elements are
\begin{equation}
\begin{aligned}
A_{mi,nj}(\bkbar,\bkbar',\bqbar)
={}&\bigl(\xi_{m,\bkbar+\bqbar}-\xi_{i,\bkbar}\bigr)
     \delta_{\bkbar\bkbar'}\delta_{mn}\delta_{ij}\\
&+V_{m\bkbar+\bqbar,j\bkbar',n\bkbar'+\bqbar,i\bkbar}
 -V_{m\bkbar+\bqbar,j\bkbar',i\bkbar,n\bkbar'+\bqbar},\\
B_{mi,nj}(\bkbar,\bkbar',\bqbar)
={}&V_{m\bkbar+\bqbar,n\bkbar'-\bqbar,j\bkbar',i\bkbar}
   -V_{m\bkbar+\bqbar,n\bkbar'-\bqbar,i\bkbar,j\bkbar'}.
\end{aligned}
\label{eq:sm_AB}
\end{equation}
In each line the first interaction term is direct(Hartree) and the second is exchange(Fock). 

For a collective mode $(\ell,\bqbar)$, the contributions with time dependence $\e{-\ii\omega_{\ell\bqbar}t}$ are
\begin{subequations}\label{eq:sm_mode_blocks}
\begin{align}
\delta\Gamma_{mi}(\bkbar,\bqbar,t)
 &=X^\ell_{mi}(\bkbar,\bqbar)\e{-\ii\omega_{\ell\bqbar}t},\label{eq:sm_mode_mi}\\
\delta\Gamma_{im}(\bkbar-\bqbar,\bqbar,t)
 &=Y^\ell_{mi}(\bkbar,-\bqbar)\e{-\ii\omega_{\ell\bqbar}t}.\label{eq:sm_mode_im}
\end{align}
\end{subequations}
Here $X^\ell$ and $Y^\ell$ are the forward and backward mode amplitudes. The Hermitian conjugates of Eqs.~\eqref{eq:sm_mode_mi} and~\eqref{eq:sm_mode_im} give the corresponding contributions at momentum $-\bqbar$.

Substituting Eqs.~\eqref{eq:sm_mode_mi} and~\eqref{eq:sm_mode_im} into Eq.~\eqref{eq:sm_forward_eom}, using Eqs.~\eqref{eq:sm_grpa_interaction}--\eqref{eq:sm_AB}, and including the occupied--unoccupied block gives the generalized random-phase approximation (gRPA) eigenvalue problem~\cite{THOULESS1960225,Thouless1961},
\begin{equation}
\hbar\omega_{\ell\bqbar}
\begin{pmatrix}X^\ell_{mi}(\bkbar,\bqbar)\\Y^\ell_{mi}(\bkbar,-\bqbar)\end{pmatrix}
=\sum_{\bkbar',n,j}
\begin{pmatrix}
A_{mi,nj}(\bkbar,\bkbar',\bqbar)&B_{mi,nj}(\bkbar,\bkbar',\bqbar)\\
-B^*_{mi,nj}(\bkbar,\bkbar',-\bqbar)&-A^*_{mi,nj}(\bkbar,\bkbar',-\bqbar)
\end{pmatrix}
\begin{pmatrix}X^\ell_{nj}(\bkbar',\bqbar)\\Y^\ell_{nj}(\bkbar',-\bqbar)\end{pmatrix}.
\label{eq:sm_grpa}
\end{equation}

For modes with real frequencies and positive norm, we normalize the amplitudes according to
\begin{equation}
\sum_{\bkbar,m,i}\left[X^{\ell*}_{mi}(\bkbar,\bqbar)X^{\ell'}_{mi}(\bkbar,\bqbar)
-Y^{\ell*}_{mi}(\bkbar,-\bqbar)Y^{\ell'}_{mi}(\bkbar,-\bqbar)\right]=\delta_{\ell\ell'}.
\label{eq:sm_norm}
\end{equation}
This normalization does not apply to Goldstone modes with vanishing norm. 

\subsection{Energy Hessian and stability}

At fixed $\mu_e,\mu_h$, the variation of the HFB grand potential is
\begin{equation}
\mathrm d\Omega=\Tr\!\left(\mathcal H[\Gamma]\,\mathrm d\Gamma\right).
\label{eq:sm_grand_potential_variation}
\end{equation}
where the trace includes bands and momenta. Let $\delta\Gamma^{(r)}$ denote the order-$r$ variation about the stationary generalized density matrix $\Gamma_0$. To facilitate our later discussion of the energy Hessian, we define 
\begin{equation}
Z_{mi}(\bkbar,\bqbar)\equiv\delta\Gamma^{(1)}_{mi}(\bkbar,\bqbar),\qquad
\delta\Gamma^{(1)}_{im}(\bkbar-\bqbar,\bqbar)=Z_{mi}^*(\bkbar,-\bqbar).
\label{eq:sm_orbital_density_change}
\end{equation}

The stationary mean-field Hamiltonian $\mathcal H_0\equiv\mathcal H[\Gamma_0]$ is diagonal in the HFB eigenbasis, whereas $\delta\Gamma^{(1)}$ has only off-diagonal blocks. The leading contribution from $\mathcal H_0$ therefore comes from the diagonal occupations in $\delta\Gamma^{(2)}$. For a band and momentum index $a$ with occupation $\eta_a$, the diagonal part of the idempotency condition gives
\begin{equation}
\Gamma_{aa}=\sum_b|\Gamma_{ab}|^2
\quad\Longrightarrow\quad
(1-2\eta_a)\,\delta\Gamma^{(2)}_{aa}=\sum_b|\delta\Gamma^{(1)}_{ab}|^2 .
\label{eq:sm_second_order_occupation}
\end{equation}
In this way, one can derive \cite{ShaoDai2024_Breakdown}: 
\begin{equation}
\begin{aligned}
\Tr(\mathcal H_0\,\delta\Gamma^{(2)})
 &=\sum_{m,\bkbar'}\xi_{m,\bkbar'}\sum_{i,\bqbar}|Z_{mi}(\bkbar'-\bqbar,\bqbar)|^2
   -\sum_{i,\bkbar}\xi_{i,\bkbar}\sum_{m,\bqbar}|Z_{mi}(\bkbar,\bqbar)|^2\\
 &=\sum_{\bkbar,\bqbar,m,i}(\xi_{m,\bkbar+\bqbar}-\xi_{i,\bkbar})\,|Z_{mi}(\bkbar,\bqbar)|^2 .
\end{aligned}
\label{eq:sm_stationary_field_energy}
\end{equation}
The \eqnref{eq:sm_stationary_field_energy} is not the only part of the second-order energy variation. The full expression is:
\begin{equation}
\Omega^{(2)}=\Tr(\mathcal H_0\,\delta\Gamma^{(2)})
 +\tfrac12\Tr(\delta\mathcal H\,\delta\Gamma^{(1)}).
\label{eq:sm_hessian_expansion}
\end{equation}
The interacting Hamiltonian is symmetric under interchange of the two density variations, so differentiating the second term cancels its factor of $1/2$. Using Eq.~\eqref{eq:sm_stationary_field_energy}, we obtain
\begin{equation}
\frac{\partial\Omega^{(2)}}{\partial Z_{mi}^*(\bkbar,\bqbar)}
=(\xi_{m,\bkbar+\bqbar}-\xi_{i,\bkbar})\,Z_{mi}(\bkbar,\bqbar)
 +\delta\mathcal H_{mi}(\bkbar,\bqbar).
\label{eq:sm_energy_gradient}
\end{equation}
Note that we also only keep the $\delta\mathcal{H}$ to the first order, thus this gradient is the right-hand side of the equation of motion, Eq.~\eqref{eq:sm_forward_eom}. By \eqnref{eq:sm_forward_induced_field} and Eq.~\eqref{eq:sm_AB}, its coefficients of $Z_{nj}(\bkbar',\bqbar)$ and $Z_{nj}^*(\bkbar',-\bqbar)$ are $A$ and $B$, respectively. They are therefore the second derivatives
\begin{align}
A_{mi,nj}(\bkbar,\bkbar',\bqbar)
 &=\left.\frac{\partial^2\Omega}
 {\partial Z_{mi}^*(\bkbar,\bqbar)\,\partial Z_{nj}(\bkbar',\bqbar)}\right|_{Z=0},
 \label{eq:sm_hessian_derivative_A}\\[3pt]
B_{mi,nj}(\bkbar,\bkbar',\bqbar)
 &=\left.\frac{\partial^2\Omega}
 {\partial Z_{mi}^*(\bkbar,\bqbar)\,\partial Z_{nj}^*(\bkbar',-\bqbar)}\right|_{Z=0}.
 \label{eq:sm_hessian_derivative_B}
\end{align}
In the basis $(Z(\bqbar),Z^*(-\bqbar))^{\mathrm T}$, the energy Hessian is
\begin{equation}
\mathcal S(\bqbar)=\begin{pmatrix}
A(\bqbar)&B(\bqbar)\\ B(-\bqbar)^*&A(-\bqbar)^*
\end{pmatrix}.
\label{eq:sm_hessian}
\end{equation}
Multiplying Eq.~\eqref{eq:sm_hessian} on the left by $\diag(I,-I)$ gives the gRPA dynamical matrix in Eq.~\eqref{eq:sm_grpa}. At fixed carrier numbers, a negative curvature along an allowed variation signals an energetic instability. Positive curvature in every allowed direction apart from Goldstone zero modes gives local quadratic stability. A positive-definite Hessian also guarantees real gRPA frequencies.

\subsection{Probe operators and spectral weights}

A probe that transfers momentum $\bqbar$ couples to a one-body operator
\begin{equation}
\hat O_{\bqbar}=\sum_{\bkbar}\Psi^\dagger_{\bkbar+\bqbar}\,O(\bkbar)\,\Psi_{\bkbar},
\label{eq:sm_probe}
\end{equation}
where $O(\bkbar)$ is a $2N_G\times2N_G$ matrix and momenta are folded back into the Brillouin zone. At fixed $\bqbar$, its HFB matrix elements are $O_{a,\bkbar+\bqbar;\,b,\bkbar}=z_a^\dagger(\bkbar+\bqbar)O(\bkbar)z_b(\bkbar)$. Applying the quasi-boson approximation(QBA)~\cite{jain_huang2025}, the transition amplitude to mode $(\ell,\bqbar)$ is
\begin{equation}
\langle\ell,\bqbar|\hat O_{\bqbar}|{\rm HFB}\rangle
=\sum_{\bkbar,m,i}\!\left[
 O_{m,\bkbar+\bqbar;\,i,\bkbar}\,X^{\ell*}_{mi}(\bkbar,\bqbar)
+O_{i,\bkbar;\,m,\bkbar-\bqbar}\,Y^{\ell*}_{mi}(\bkbar,-\bqbar)
\right],
\label{eq:sm_trans_amp}
\end{equation}
where $\lvert\mathrm{HFB}\rangle$ denotes the self-consistent HFB reference state, and $\lvert\ell,\bqbar\rangle$ denotes the collective excited state of branch $\ell$ and momentum $\bqbar$.
The squared transition amplitude $R^\ell_O(\bqbar)=|\langle\ell,\bqbar|\hat O_{\bqbar}|{\rm HFB}\rangle|^2$ gives the spectral weight in channel $O$. For a stable $\Gamma_0$, the retarded response is
\begin{equation}
\chi_{O^\dagger O}(\bqbar,\omega)=\sum_\ell\left[
 \frac{R^\ell_O(\bqbar)}{\hbar\omega-\hbar\omega_{\ell,\bqbar}+\ii0^+}
-\frac{R^\ell_{O^\dagger}(-\bqbar)}{\hbar\omega+\hbar\omega_{\ell,-\bqbar}+\ii0^+}
\right],
\label{eq:sm_chi}
\end{equation}
where $\ell$ runs over positive-frequency modes in each momentum sector and $R^\ell_{O^\dagger}(-\bqbar)$ is the weight of $(\hat O_{\bqbar})^\dagger$. We characterize each mode by its normalized spectral weight
\begin{equation}
\mathcal W^\ell_O(\bqbar)=\frac{R^\ell_O(\bqbar)}{\sum_{\ell'}R^{\ell'}_O(\bqbar)},
\label{eq:sm_spectral_weight}
\end{equation}
the fraction of the weight in channel $O$ at momentum $\bqbar$ carried by mode $\ell$.

For the two-dimensional system considered in this paper, the supersolid phase supports up to three Goldstone modes. We compare their spectral weights [Eq.~\eqref{eq:sm_spectral_weight}] across the channels in \tabref{tab:sm_probes}. Longitudinal compression changes the sum of the layer densities [Eq.~\eqref{eq:sm_densities}], while their difference measures charge imbalance. The mass-current channel uses the band-projected particle-number current in each layer $\alpha=e,h$,
\begin{equation}
\mathbf j_\alpha(\bqbar)=
\sum_{\bk}\frac{\hbar(\bk+\bqbar/2)}{m_\alpha}\,
\FF_\alpha(\bk+\bqbar,\bk)\,\alpha^\dagger_{\bk+\bqbar}\alpha_{\bk},
\label{eq:sm_layer_current}
\end{equation}
where the velocity factor is the average of the incoming and outgoing carrier velocities and $\FF_\alpha$ is given in Eq.~\eqref{eq:sm_layer_form_factors}. For $\bqbar\ne0$, the transverse mass current is the mass-weighted sum of the components $j_{\perp,\alpha}(\bqbar)=(\hat{\mathbf z}\times\hat{\bqbar})\cdot\mathbf j_\alpha(\bqbar)$.

The Goldstone mode of the spontaneously broken excitonic $U(1)$ symmetry couples to the phase of the local pair field $\hat{\bs\Delta}(\rr)=\hat h(\rr)\hat{\bs e}(\rr)$. Taking the equilibrium order parameter $\bs\Phi(\rr)$ of Eq.~\eqref{eq:sm_Phi} as the phase reference gives
\begin{equation}
\hat O_\theta(\rr)=\ii\left[\bs\Phi^*(\rr)\cdot\hat{\bs\Delta}(\rr)-\bs\Phi(\rr)\cdot\hat{\bs\Delta}^\dagger(\rr)\right],
\label{eq:sm_OAphi}
\end{equation}
with $\hat O_\theta(\bqbar)=\int d^2r\,\e{\ii\bqbar\cdot\rr}\hat O_\theta(\rr)$. In main-text Fig.~5(d,f), the upper and lower branches both carry density and phase weight, reflecting the mixing of longitudinal lattice motion with condensate-phase fluctuations.

\begin{table}[!t]
\caption{Probe channels, operators, and associated collective modes}
\label{tab:sm_probes}
\begin{ruledtabular}
\begin{tabular}{lcc}
Channel & Operator & Couples to\\
\hline
In-phase density & $\rho_e+\rho_h$ & LA phonon\\
Charge density & $\rho_e-\rho_h$ & Gapless branches (weak response)\\
Mass current & $m_e j_{\perp,e}+m_h j_{\perp,h}$ & TA phonon\\
Excitonic phase & $\hat O_\theta$ & phase (Goldstone) mode
\end{tabular}
\end{ruledtabular}
\end{table}

\section{Thermodynamic Criterion for the supersolid}
\label{sec:sm_criterion}

In this section, we discuss how the supersolid emerges from the self-doping instability of the dipolar Wigner crystal~\cite{Feng2026,Dong2026}. In the electron--hole bilayer, a vacancy in the electron layer and a vacancy in the hole layer bind through interlayer attraction to form a neutral excitonic vacancy.

\subsection{Thermodynamic criterion}
\label{sec:sm_criterion_def}

We consider $N$ electron--hole pairs in a fixed area $S$ forming a crystal with $\Nuc$ unit cells, and denote the energy of the system by $E(N,\Nuc)$. There are two ways to remove one electron--hole pair.

In the first way, an electron--hole pair is removed and the system relaxes to a commensurate dWC with a larger lattice constant. In the thermodynamic limit, the energy released is
\begin{equation}
\mucr = \frac{\partial[n\mathcal{E}_{\dWC}(n)]}{\partial n}
=\lim_{\substack{N,S\to\infty\\N/S=n}}
\bigl[E(N,N)-E(N-1,N-1)\bigr],
\label{eq:sm_mucr}
\end{equation}
where $\mathcal{E}_{\dWC}(n)$ is the energy per electron--hole pair, and both energies in the difference are evaluated at the same area $S$.

In the second way, an electron--hole pair is removed while keeping the lattice fixed, leaving one vacancy in each layer. In the thermodynamic limit, the energy released is
\begin{equation}
\xi_X=\lim_{\substack{N,S\to\infty\\N/S=n}}
\bigl[E(N,N)-E(N-1,N)\bigr].
\label{eq:sm_xiX}
\end{equation}
The difference between the two removal energies is
\begin{equation}
\Delta_X =\mucr-\xi_X .
\label{eq:sm_DX0}
\end{equation}
Note that $\Delta_X$ compares states with the same carrier number at fixed $S$. Thus the dWC is unstable toward vacancy doping when $\xi_X>\mucr$, or equivalently $\Delta_X<0$.

If the two vacancies remain far apart, the electron and the hole are removed from the tops $\xi_e^-$ and $\xi_h^-$ of their occupied Hartree--Fock bands. In the frozen-orbital approximation, the energy released is
\begin{equation}
\xi_N=\xi_e^-+\xi_h^- .
\label{eq:sm_xiN}
\end{equation}
Interlayer attraction lowers the energy of the final state with two vacancies and therefore increases the removal energy. 
For an excitonic vacancy with momentum $\PP$, we denote the removal energy by $\xi_X(\PP)$. Evaluated in the dilute limit of the coherent supersolid, this energy incorporates both the formation of bound electron--hole vacancies and the energy gain from their condensation.
Because $\xi_X(\PP)$ is the energy released upon removal, the energetically preferred vacancy momentum maximizes $\xi_X(\PP)$. We therefore define
\begin{equation}
\xi_X=\max_{\PP}\xi_X(\PP).
\label{eq:sm_xiX_max}
\end{equation}

We write it as
\begin{equation}
    \xi_X = \xi_N+E_b,
\end{equation}
where $E_b$ is the binding energy of the excitonic vacancy. With $\Delta_N=\mucr-\xi_N$, the cost of two unbound vacancies at fixed density, the criterion reads
\begin{equation}
\Delta_X=\Delta_N-E_b<0 :
\label{eq:sm_DX_Eb}
\end{equation}
the dWC becomes unstable when the binding energy of an excitonic vacancy exceeds the cost of two unbound vacancies. Near a continuous onset, the dilute excitonic vacancies condense at the momentum maximizing $\xi_X(\PP)$. At fixed physical carrier density, the energy per electron--hole pair has the expansion
\begin{equation}
\mathcal{E}(x)=\mathcal{E}_{\dWC}+\Delta_X x+\frac12U_Xx^2+\dots,
\qquad x=1-\nu .
\label{eq:sm_dilute}
\end{equation}
The coefficient $U_X$ includes the interaction of the excitonic vacancies and the adjustment of the lattice. For $U_X>0$, the equilibrium vacancy fraction grows continuously from zero as $x_*\approx-\Delta_X/U_X$ when $\Delta_X$ becomes negative.

\subsection{\texorpdfstring{Calculation of $\mucr$ and $\xi_X$}{Calculation of mu-cr and xi-X}}
\label{sec:sm_criterion_numerics}

We first evaluate the criterion at the parameters studied in the main text ($\lambda=1.5$, $m_h/m_e=0.5$, $r_s=20$, and $D/a=20$, with an $18\times18$ momentum mesh and 37 $\bG$ vectors). The chemical potential $\mucr$ follows from the density dependence of the dWC energy at fixed microscopic Hamiltonian, while $\xi_N$ follows from the occupied band edges.

The HFB supersolid solutions at different $\nu$ determine $\xi_X$ through their dilute-vacancy limit. Equation~\eqref{eq:sm_dilute} identifies $\Delta_X$ with the initial slope of $\mathcal{E}_{\text{SS}}(x)$. The exciton chemical potential $2\mu_X(x)$ obtained from HFB SS solutions measures the energy released by removing an electron--hole pair at fixed lattice. Both quantities determine the same removal energy as $x\to0$,
\begin{equation}
{
\xi_X=\mucr-\left.\frac{\partial \mathcal{E}_{\text{SS}}(x)}{\partial x}\right|_{x=0}
=\lim_{x\to0}2\mu_X(x) .}
\label{eq:sm_slope_fit}
\end{equation}
At $d/a=0.385$, the dWC gives $\mucr=-220.40\mRy$ and $\xi_N=-334.34\mRy$.
In the dilute-vacancy limit of SS($K$), the HFB energy and the exciton chemical potential give $\xi_X=-220.71\mRy$ and $-220.73\mRy$, respectively. The two values are obtained by extrapolating $\mucr-[\mathcal{E}_{\text{SS}}(x)-\mathcal{E}_{\dWC}]/x$ and $2\mu_X(x)$, respectively, to $x=0$. To extract the dilute-vacancy limit reliably, we evaluate $\mathcal{E}_{\dWC}$ in the same plane-wave basis as the $K$-supersolid, with hole momenta measured from $K$. This avoids a spurious energy mismatch between the two calculations, which would be amplified by division by $x$ as $x\to0$. These values imply $E_b\approx113.6\mRy$, just below $\Delta_N=113.9\mRy$, so that $\Delta_X\approx0.310\mRy$. At the representative separation $d/a=0.365$ of the main text, the same procedure gives $\mucr=-220.96\mRy$ and $\xi_X=-218.16\mRy$ from the HFB energy ($-218.19\mRy$ from $2\mu_X$), hence $\Delta_X=-2.80\mRy$. The TDHFB calculation of the excitonic-vacancy excitation in the dWC gives $\Delta_X=-2.82\mRy$.

\subsection{Excitonic vacancies in the TDHFB spectrum of the dWC}
\label{sec:sm_criterion_tdhf}
The TDHFB spectrum of the dWC determines $\xi_X(\PP)$ from the dWC state alone. In the dWC, $\Phi=0$ and the carrier numbers of the two layers are separately conserved, so each HFB band state is either an electron state or a hole state. 
The gRPA equation~\eqref{eq:sm_grpa} describes transitions from an occupied HFB state $i$ at momentum $\bkbar$ to an empty HFB state $m$ at momentum $\bkbar+\bqbar$.
In the dWC it separates into two decoupled sectors. In the density sector, $m$ and $i$ belong to the same carrier. These transitions conserve $N_e$ and $N_h$ and contain the phonons (Sec.~\ref{sec:sm_criterion_results}). In the excitonic sector, $m$ and $i$ belong to different carriers. These transitions remove or add one electron and one hole ($h_{\PP-\bk}e_{\bk}$ or $e^\dagger_{\bk}h^\dagger_{\PP-\bk},\bq=-\PP$ in the carrier basis) and give the electron--hole pair removal and addition energies.

For excitations that remove an electron and a hole, the forward amplitudes $X_{mi}$ of Eq.~\eqref{eq:sm_grpa} describe removing an electron with momentum $\bk$ and a hole with momentum $\PP-\bk$ from the occupied bands. The backward amplitudes $Y_{mi}$ are associated with electron--hole pair addition into the empty bands. 

Removing or adding an electron--hole pair changes both carrier numbers. The corresponding excitation energies are measured relative to the exciton chemical potential $2\mu_X$,
\begin{equation}
\hbar\omega^{\rm rem}_{\PP}=2\mu_X-\xi_X(\PP),\qquad
\hbar\omega^{\rm add}_{\PP}=\xi^+_X(\PP)-2\mu_X,
\label{eq:sm_pair_poles}
\end{equation}
where $\xi^+_X(\PP)$ is the energy required to add an electron--hole pair at fixed lattice. The positive-norm modes have frequency $\omega^{\rm rem}_{\PP}$ and the conjugate addition modes have frequency $-\omega^{\rm add}_{\PP}$. We compute a few TDHFB eigenvalues of the dWC in the excitonic-coherence channel with the smallest $|\hbar\omega|$. Without the induced excitonic coherence term, removing one electron and one hole creates two independent vacancies, whose excitation energies form a continuum. At fixed $\PP$, its threshold is $2\mu_X-\max_{\bk}[\xi_e(\bk)+\xi_h(\PP-\bk)]$, with the maximum taken over the occupied bands. Interlayer attraction produces a excitonic-vacancy pole below this continuum.

The excitonic-vacancy formation energy is lowest at $K$ along the computed momentum path [main-text Fig.~3(b)]. At $d/a=0.385$, the TDHFB calculation gives $\xi_X(K)=-220.70\mRy$, consistent with the two HFB estimates of $-220.71\mRy$ and $-220.73\mRy$ obtained in Sec.~\ref{sec:sm_criterion_numerics}, and yields a positive formation energy $\Delta_X=0.299\mRy$. We denote by $d_X$ the layer separation at which $\Delta_X=0$. As the layer separation decreases, $\Delta_X$ crosses zero at $d_X=0.383a$, matching the dWC-to-SS transition obtained from the HFB calculations [main-text Fig.~3(a)], and reaches $-0.418\mRy$ at $d/a=0.38$. By comparison, the energy required to add an electron--hole pair, measured relative to $\mucr$, remains above $13\mRy$ at all computed momenta for $0.345\le d/a\le0.385$. Thus, the SS onset corresponds to the vanishing formation energy of excitonic vacancies, while adding an unbounded electron--hole pair remains energetically costly.

\subsection{Phase boundary from the criterion}
\label{sec:sm_criterion_boundary}

Main-text Fig.~3 compares the two determinations of $\Delta_X$ at a single hole mass. Figure~\ref{fig:sm_criterion_boundary} repeats the comparison along the whole dWC edge of the $\lambda=1.5$ phase diagram, for nine hole masses between $m_h/m_e=0.1$ and $1$. At every computed point, the TDHFB calculation of the excitonic-vacancy excitation at $K$ and the HFB energy extrapolation in Eq.~\eqref{eq:sm_slope_fit} yield the same formation energy $\Delta_X$ [Fig.~\ref{fig:sm_criterion_boundary}(a)]. Their zero crossings agree to within $6\times10^{-4}a$. The crossing $d_X$ moves from $0.383a$ at $m_h/m_e=0.5$ to $0.281a$ at $m_h/m_e=0.1$.

\begin{figure}[!t]
\centering
\includegraphics[width=0.76\textwidth]{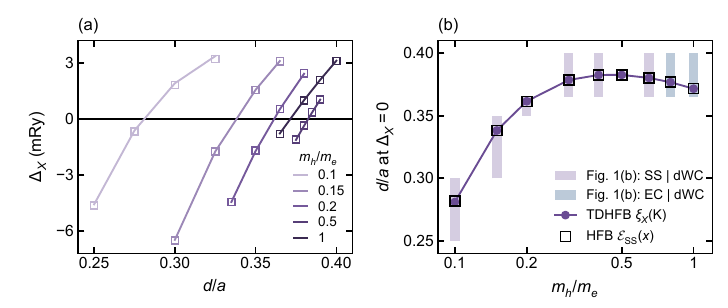}
\caption{{dWC phase boundary from the excitonic-vacancy criterion at $\lambda=1.5$.
(a) $\Delta_X$ versus $d/a$ from TDHFB (lines) and HFB (squares) for five representative mass ratios (the remaining four lie between $m_h/m_e=0.5$ and $1$).
(b) Critical separation $d_X/a$ where $\Delta_X=0$, obtained from $\xi_X(K)$ in the TDHFB spectrum (dots) and from the HFB energy $\mathcal{E}_{\text{SS}}(x)$ (squares). Vertical bars bracket the neighboring grid points of main-text Fig.~1(b) across the SS--dWC (purple) or EC--dWC (blue) boundary.}}
\label{fig:sm_criterion_boundary}
\end{figure}

For every mass, $d_X$ lies between the two neighboring grid points at which the lowest-energy state of main-text Fig.~1(b) changes to the dWC [Fig.~\ref{fig:sm_criterion_boundary}(b)]. At $m_h/m_e=0.5$, where the grid is finest, these are $d/a=0.380$ and $0.385$. For $m_h/m_e\ge0.8$, the HFB calculations instead find a direct transition between the dWC and the uniform EC. $\Delta_X$ is a property of the dWC and the criterion locates the edge of the dWC-SS phase boundary.

\subsection{\texorpdfstring{Phonons of the dWC across $d_X$}{Phonons of the dWC across d\_X}}
\label{sec:sm_criterion_results}

The phonons of the dWC follow from the density sector of the TDHFB matrix, in which the transitions connect HFB states of the same carrier species.
This sector provides a separate test of the rigidity of the dipolar Wigner crystal. Figure~\ref{fig:sm_dwc_phonons} shows the acoustic branches at six layer separations, including four below $d_X$. At all sampled nonzero momenta, the density-block Hessian is positive and the frequencies remain real. Between $d/a=0.385$ and $0.345$, the acoustic frequencies decrease by at most $0.547\mRy$.

The excitonic-vacancy energy therefore crosses zero while the phonons on the computed paths remain stable. This supports a dWC-to-SS transition driven by excitonic vacancy condensate, in which the triangular density lattice is retained while its lattice constant adjusts.

\begin{figure}[t]
\centering
\includegraphics[width=0.84\textwidth]{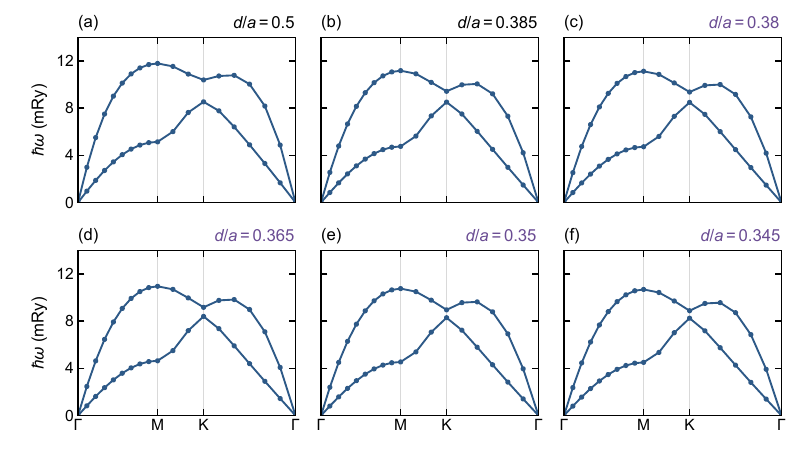}
 \caption{{Acoustic phonon dispersions of the dWC at $\lambda=1.5$ and $m_h/m_e=0.5$ across the critical separation $d_X=0.383a$. Panels (a,b) lie in the stable dWC regime ($\Delta_X>0$), while panels (c)--(f) (purple labels) lie below $d_X$ ($\Delta_X<0$). %
}}
\label{fig:sm_dwc_phonons}
\end{figure}

\section{Condensate symmetry, band geometry, and stability}
\label{sec:sm_pair_symmetry}
\label{sec:sm_extra} %

In this section, we first define the internal angular momentum of an electron--hole pair, including the contributions from relative motion and the constituent electron and hole orbitals. We then use this definition to characterize the internal pairing symmetry and examine the spatial phase patterns of the condensates in Figs.~\ref{fig:sm_bilocal_pairing} and \ref{fig:sm_handedness}. Next, we discuss the HFB band structure and quantum geometry underlying the SS($\Gamma$) and SS($K$) phases in Fig.~\ref{fig:sm_ssgamma_states}, ~\ref{fig:sm_ssgamma_texture} and ~\ref{fig:sm_numerical_checks}(a,b). Finally, we assess the local stability and numerical convergence of the supersolid solutions in Figs.~\ref{fig:sm_numerical_checks}(c,d).

\subsection{Rotation symmetry and angular momentum of the condensates}
\label{sec:sm_pair_orbitals}
\label{sec:sm_pair_crystal}
In this subsection, we define the rotation labels of uniform and supersolid condensates and relate them to the internal angular momentum of an electron--hole pair.

We use the two-coordinate coherence $\Phi_a(\rr,\boldsymbol\rho)$ of \eqnref{eq:sm_bilocal}, with the electron at $\rr+\boldsymbol\rho/2$ and the hole at $\rr-\boldsymbol\rho/2$. The index $a=0,1$ labels the two orbital components of the electron spinor in \eqnref{eq:sm_spinor}, corresponding to the $s_e$ and $p_{-,e}$ orbitals, respectively. The electron orbitals and the hole orbital carry the following orbital angular momenta along the $z$ axis, perpendicular to the layers:
\begin{equation}
\ell_{e,a}=-a\hbar,\qquad \ell_h=0.
\label{eq:sm_pair_constituent_angular}
\end{equation}
For a supersolid, we choose the coordinate origin at a lattice site where the electron density is maximal, marked by the circle ($1a$) in Fig.~\ref{fig:sm_handedness}(a) (also see Main text Fig.2(c,d)); for a uniform condensate, the origin is arbitrary. Let $\mathsf R_\psi$ be the $2\times2$ matrix for a counterclockwise rotation through angle $\psi$ in the plane, and let $\widehat{\mathcal R}_{\rr_0}(\psi)$ be the corresponding operator rotating the particles and their orbitals about $\rr_0$. It acts on the annihilation fields as
\begin{equation}
\widehat{\mathcal R}_{\rr_0}(\psi)\hat e_a(\rr)\widehat{\mathcal R}_{\rr_0}^{\dagger}(\psi)
=\e{\ii\ell_{e,a}\psi/\hbar}\hat e_a\big(\rr_0+\mathsf R_\psi(\rr-\rr_0)\big),
\label{eq:sm_pair_rotate_electron}
\end{equation}
\begin{equation}
\widehat{\mathcal R}_{\rr_0}(\psi)\hat h(\rr)\widehat{\mathcal R}_{\rr_0}^{\dagger}(\psi)
=\hat h\big(\rr_0+\mathsf R_\psi(\rr-\rr_0)\big).
\label{eq:sm_pair_rotate_hole}
\end{equation}
The threefold rotation is $C_3=\mathsf R_{2\pi/3}$ in coordinate space and $\widehat C_{3,\rr_0}=\widehat{\mathcal R}_{\rr_0}(2\pi/3)$ on the many-body state. The spinor in \eqnref{eq:sm_spinor} satisfies
\begin{equation}
u_a(\mathsf R_\psi\bk)=\e{-\ii\ell_{e,a}\psi/\hbar}u_a(\bk).
\label{eq:sm_pair_spinor_covariance}
\end{equation}
Consequently, in this Bloch gauge the orbital phases in \eqnref{eq:sm_pair_rotate_electron} are opposite to those in \eqnref{eq:sm_pair_spinor_covariance}. Under a rotation about the origin through an angle $\psi$, the projected electron and hole annihilation operators at momentum $\bk$ transform into the corresponding operators at momentum $\mathsf R_\psi\bk$:
\begin{equation}
\widehat{\mathcal R}_{\mathbf0}(\psi)e_{\bk}\widehat{\mathcal R}_{\mathbf0}^{\dagger}(\psi)=e_{\mathsf R_\psi\bk},
\label{eq:sm_pair_rotate_band}
\end{equation}
\begin{equation}
\widehat{\mathcal R}_{\mathbf0}(\psi)h_{\bk}\widehat{\mathcal R}_{\mathbf0}^{\dagger}(\psi)=h_{\mathsf R_\psi\bk}.
\label{eq:sm_pair_rotate_hole_band}
\end{equation}

To derive the rotation law of the coherence matrix, we first write \eqnref{eq:sm_carrier_blocks} in terms of the physical electron and hole momenta,
\begin{equation}
\mathbf p_e=\bkbar+\bG+\frac{\PP}{2},\quad
\mathbf p_h=-\bkbar+\bG'+\frac{\PP}{2}.
\label{eq:sm_pair_rotation_hole_momentum}
\end{equation}
Let $\ket{\mathrm{HFB}}$ denote the normalized self-consistent HFB many-body state of the condensate. In the following two-momentum notation, the coherence is the same matrix element as in \eqnref{eq:sm_carrier_blocks}:
\begin{equation}
\Phi(\mathbf p_e,\mathbf p_h)
=\langle\mathrm{HFB}|h_{\mathbf p_h}e_{\mathbf p_e}|\mathrm{HFB}\rangle
=\Phi_{\bG\bG'}(\bkbar).
\label{eq:sm_pair_physical_momentum_coherence}
\end{equation}
The state obtained by rotating $\ket{\mathrm{HFB}}$ counterclockwise through angle $\psi$ about the coordinate origin is
\begin{equation}
\ket{\mathrm{HFB}^{\rm rot}}=\widehat{\mathcal R}_{\mathbf0}(\psi)\ket{\mathrm{HFB}}.
\label{eq:sm_pair_rotated_hfb_state}
\end{equation}
We denote the coherence evaluated in this rotated state by
\begin{equation}
\Phi^{\rm rot}(\mathbf p_e,\mathbf p_h)
=\langle\mathrm{HFB}^{\rm rot}|h_{\mathbf p_h}e_{\mathbf p_e}|\mathrm{HFB}^{\rm rot}\rangle.
\label{eq:sm_pair_rotated_coherence_definition}
\end{equation}
Substituting \eqnref{eq:sm_pair_rotated_hfb_state} into \eqnref{eq:sm_pair_rotated_coherence_definition} and using the inverse rotations of Eqs.~\eqref{eq:sm_pair_rotate_band} and \eqref{eq:sm_pair_rotate_hole_band} gives
\begin{equation}
\begin{aligned}
\Phi^{\rm rot}(\mathbf p_e,\mathbf p_h)
&=\langle\mathrm{HFB}|\widehat{\mathcal R}_{\mathbf0}^{\dagger}(\psi)
 h_{\mathbf p_h}e_{\mathbf p_e}
 \widehat{\mathcal R}_{\mathbf0}(\psi)|\mathrm{HFB}\rangle\\
&=\Phi(\mathsf R_{-\psi}\mathbf p_e,\mathsf R_{-\psi}\mathbf p_h).
\end{aligned}
\label{eq:sm_pair_rotated_momentum_coherence}
\end{equation}
Equation~\eqref{eq:sm_pair_rotated_momentum_coherence} gives the transformation of the momentum-space excitonic coherence under a rotation about the origin.

We now impose that the rotation leaves the normal densities unchanged and changes the coherence only by one overall phase. With $\alpha$ a real phase angle independent of both momenta, this symmetry condition is
\begin{equation}
\Phi^{\rm rot}(\mathbf p_e,\mathbf p_h)=\e{-\ii\alpha}\Phi(\mathbf p_e,\mathbf p_h).
\label{eq:sm_pair_rotated_state}
\end{equation}
Evaluating \eqnref{eq:sm_pair_rotated_momentum_coherence} at the rotated momenta and applying \eqnref{eq:sm_pair_rotated_state} yields
\begin{equation}
\Phi(\mathsf R_\psi\mathbf p_e,\mathsf R_\psi\mathbf p_h)
=\e{\ii\alpha}\Phi(\mathbf p_e,\mathbf p_h).
\label{eq:sm_pair_momentum_covariance}
\end{equation}
For $C_3$, three successive rotations return both momenta to their initial values. Since the condensate coherence is nonzero, \eqnref{eq:sm_pair_momentum_covariance} then requires $\e{3\ii\alpha}=1$. The rotation label $j$ is therefore defined by
\begin{equation}
\alpha=\frac{2\pi j}{3},\qquad j\in\{0,\pm1\}\pmod3.
\label{eq:sm_pair_threefold_label}
\end{equation}
For a uniform condensate with continuous rotational symmetry up to an overall phase, the phase angle for an arbitrary rotation through $\psi$ is
\begin{equation}
\alpha(\psi)=j\psi,\qquad j\in\mathbb Z,
\label{eq:sm_pair_continuous_label}
\end{equation}
where $j\hbar$ is the total internal angular momentum of an electron--hole pair. For a $C_3$-symmetric supersolid, $j$ is defined only modulo three and specifies the condensate's phase under a threefold rotation about the chosen center. For $\psi=2\pi/3$, Eq.~\eqref{eq:sm_pair_continuous_label} reduces to Eq.~\eqref{eq:sm_pair_threefold_label}, with $j$ understood modulo three. Its value for the HFB ground state is determined from the rotational transformation of the self-consistently calculated excitonic coherence. 

We next return to real space by substituting the momenta of Eqs.~\eqref{eq:sm_pair_rotation_hole_momentum} into \eqnref{eq:sm_bilocal}, which gives
\begin{equation}
\Phi_a(\rr,\boldsymbol\rho)
=\frac1S\sum_{\mathbf p_e,\mathbf p_h}
 u_a(\mathbf p_e)\Phi(\mathbf p_e,\mathbf p_h)
 \e{\ii(\mathbf p_e+\mathbf p_h)\cdot\rr}
 \e{\ii(\mathbf p_e-\mathbf p_h)\cdot\boldsymbol\rho/2}.
\label{eq:sm_pair_physical_momentum_fourier}
\end{equation}
Combining the Fourier representation in \eqnref{eq:sm_pair_physical_momentum_fourier} with the spinor transformation in \eqnref{eq:sm_pair_spinor_covariance} and the excitonic coherence transformation in \eqnref{eq:sm_pair_momentum_covariance}, we obtain the real-space rotation law
\begin{equation}
\begin{aligned}
\Phi_a(\mathsf R_\psi\rr,\mathsf R_\psi\boldsymbol\rho)
&=\e{-\ii\ell_{e,a}\psi/\hbar}\e{\ii j\psi}\Phi_a(\rr,\boldsymbol\rho)\\
&=\e{\ii(j+a)\psi}\Phi_a(\rr,\boldsymbol\rho).
\end{aligned}
\label{eq:sm_pair_origin_rotation_law}
\end{equation}
Equation~\eqref{eq:sm_pair_origin_rotation_law} applies to arbitrary rotation angles for a uniform condensate with continuous rotational symmetry, and to integer multiples of $2\pi/3$ for a $C_3$-symmetric supersolid.
In \eqnref{eq:sm_pair_origin_rotation_law}, the phase factor $\e{-\ii\ell_{e,a}\psi/\hbar}$ arises from the electron orbital angular momentum, while $\e{\ii j\psi}$ is determined by the condensate's rotation label $j$.

For a uniform condensate at $\PP=0$, define the scalar band coherence
\begin{equation}
\phi(\bk)=\langle h_{-\bk}e_{\bk}\rangle.
\label{eq:sm_pair_uniform_amplitude}
\end{equation}
Its relation to the folded coherence matrix in \eqnref{eq:sm_carrier_blocks} and to the two orbital components is
\begin{equation}
\Phi_{\bG\bG'}(\bkbar)=\phi(\bkbar+\bG)\delta_{\bG',-\bG},
\label{eq:sm_pair_uniform_phi}
\end{equation}
\begin{equation}
\phi_a(\bk)=u_a(\bk)\phi(\bk).
\label{eq:sm_pair_orbital_projection}
\end{equation}
For a uniform condensate, the electron and hole momenta are opposite. Applying \eqnref{eq:sm_pair_momentum_covariance} with the phase specified by \eqnref{eq:sm_pair_continuous_label} therefore gives
\begin{equation}
\phi(\mathsf R_\psi\bk)=\e{\ii j\psi}\phi(\bk).
\label{eq:sm_pair_uniform_rotation}
\end{equation}
Equation~\eqref{eq:sm_pair_uniform_rotation} fixes the dependence of $\phi(\bk)$ on the polar angle $\theta_{\mathbf k}$ of $\bk$:
\begin{equation}
\phi(\bk)=f_j(k)\e{\ii j\theta_{\mathbf k}},\qquad j\in\mathbb Z,
\label{eq:sm_pair_uniform_harmonic}
\end{equation}
where $f_j(k)$ is the radial amplitude determined numerically from the self-consistent HFB solution. The relative-motion angular-momentum operator is
\begin{equation}
\hat L_{\rm rel}=-\ii\hbar\partial_{\theta_{\mathbf k}}.
\label{eq:sm_pair_relative_generator}
\end{equation}
On the two-component orbital pair amplitude, the internal angular-momentum operator is the $2\times2$ differential operator
\begin{equation}
\hat J_{\rm int}=\hat L_{\rm rel}I_2+\begin{pmatrix}0&0\\0&-\hbar\end{pmatrix},
\label{eq:sm_pair_rotation_generator}
\end{equation}
where $I_2$ is the identity in the electron orbital space and the hole orbital contribution vanishes. Substituting \eqnref{eq:sm_spinor} and \eqnref{eq:sm_pair_uniform_harmonic} into \eqnref{eq:sm_pair_orbital_projection} gives
\begin{equation}
\phi_0(k,\theta_{\mathbf k})=\frac{f_j(k)}{\mathcal N_k}\e{\ii j\theta_{\mathbf k}},\quad
\phi_1(k,\theta_{\mathbf k})=\frac{\lambda ak f_j(k)}{\mathcal N_k}\e{\ii(j+1)\theta_{\mathbf k}},
\label{eq:sm_pair_second_harmonic}
\end{equation}
where the radial normalization is
$\mathcal N_k=\sqrt{1+\lambda^2a^2k^2}$.
Acting with $\hat J_{\rm int}$ from \eqnref{eq:sm_pair_rotation_generator} on the two-component excitonic coherence given by \eqref{eq:sm_pair_second_harmonic}, we obtain
\begin{equation}
\hat J_{\rm int}\begin{pmatrix}\phi_0(\bk)\\\phi_1(\bk)\end{pmatrix}
=\hbar\begin{pmatrix}j\,\phi_0(\bk)\\{[(j+1)-1]}\,\phi_1(\bk)\end{pmatrix}
=j\hbar\begin{pmatrix}\phi_0(\bk)\\\phi_1(\bk)\end{pmatrix}.
\label{eq:sm_pair_angular_sum}
\end{equation}
Thus, both orbital components carry total internal angular momentum $j\hbar$, with their relative-motion and constituent orbital contributions summarized in Table~\ref{tab:sm_angular}. These contributions are not generally conserved separately; their sum is conserved and labels the uniform condensate.

For the uniform condensate, the real-space excitonic coherence is independent of the midpoint $\rr$. Fourier transforming the orbital components gives
\begin{equation}
\Phi_a(\boldsymbol\rho)=\int\frac{d^2k}{(2\pi)^2}\,\e{\ii\bk\cdot\boldsymbol\rho}\phi_a(\bk).
\label{eq:sm_pair_uniform_realspace_fourier}
\end{equation}
The angular integral is evaluated using
\begin{equation}
\int_0^{2\pi}\frac{d\theta_{\mathbf k}}{2\pi}
\e{\ii k\rho\cos(\theta_{\mathbf k}-\theta_{\boldsymbol\rho})}\e{\ii m\theta_{\mathbf k}}
=\ii^m J_m(k\rho)\e{\ii m\theta_{\boldsymbol\rho}},
\label{eq:sm_pair_bessel}
\end{equation}
where $m$ is an integer, $\rho$ and $\theta_{\boldsymbol\rho}$ are the magnitude and polar angle of $\boldsymbol\rho$, and $J_m$ is the Bessel function of the first kind. Applying \eqnref{eq:sm_pair_bessel} to the Fourier transform in \eqnref{eq:sm_pair_uniform_realspace_fourier}, with the orbital components from Eqs.\eqref{eq:sm_pair_second_harmonic}, gives
\begin{equation}
\begin{aligned}
&\Phi_0(\boldsymbol\rho)=\ii^j\e{\ii j\theta_{\boldsymbol\rho}}
\int_0^\infty\frac{k\,dk}{2\pi}\,\frac{f_j(k)}{\mathcal N_k}J_j(k\rho),\\
&\Phi_1(\boldsymbol\rho)=\ii^{j+1}\e{\ii(j+1)\theta_{\boldsymbol\rho}}
\int_0^\infty\frac{k\,dk}{2\pi}\,\frac{\lambda ak\,f_j(k)}{\mathcal N_k}J_{j+1}(k\rho).    
\end{aligned}
\label{eq:sm_pair_uniform_realspace_p}
\end{equation}

\begin{table}[!t]
\caption{Angular momenta of the two orbital components of the excitonic coherence for band winding $j$.}
\label{tab:sm_angular}
\begin{ruledtabular}
\begin{tabular}{lcccc}
Orbital pair & $L_{\rm rel}/\hbar$ & $\ell_e/\hbar$ & $\ell_h/\hbar$ & $J_{\rm int}/\hbar$\\
\hline
$s_e$--$s_h$ & $j$ & $0$ & $0$ & $j$\\
$p_{-,e}$--$s_h$ & $j+1$ & $-1$ & $0$ & $j$
\end{tabular}
\end{ruledtabular}
\end{table}

In a supersolid, a rotation moves both the midpoint and relative displacement. With $\hat L_{\rr}$ the angular momentum of the midpoint about $\rr_0$ and $\hat L_{\boldsymbol\rho}$ that of the relative displacement, the pair rotation generator is
\begin{equation}
\hat J_z=\hat L_{\rr}+\hat J_{\rm int}=\hat L_{\rr}+\hat L_{\boldsymbol\rho}+\hat\ell_e+\hat\ell_h.
\label{eq:sm_total_Jz}
\end{equation}
Here $\hat\ell_e$ and $\hat\ell_h$ have the orbital angular-momentum eigenvalues given in \eqnref{eq:sm_pair_constituent_angular}. For a supersolid, $j$ labels the threefold rotation generated by $\hat J_z$ in \eqnref{eq:sm_total_Jz}, which includes both midpoint and internal angular momentum. For a state preserving threefold rotation about $\rr_0$ up to an overall phase, the real-space rotation law is
\begin{equation}
\Phi_a\big(\rr_0+C_3(\rr-\rr_0),C_3\boldsymbol\rho\big)
=\e{2\pi\ii(j+a)/3}\Phi_a(\rr,\boldsymbol\rho),\qquad j\in\{0,\pm1\}\pmod3.
\label{eq:sm_bilocal_c3}
\end{equation}
To resolve the internal structure, expand the relative angle at each midpoint:
\begin{equation}
\Phi_a(\rr,\boldsymbol\rho)=\sum_{m\in\mathbb Z}\Phi_{am}(\rr,\rho)\e{\ii m\theta_{\boldsymbol\rho}},\quad
\Phi_{am}(\rr,\rho)=\int_0^{2\pi}\frac{d\theta_{\boldsymbol\rho}}{2\pi}
\e{-\ii m\theta_{\boldsymbol\rho}}\Phi_a(\rr,\boldsymbol\rho).
\label{eq:sm_bilocal_harmonics}
\end{equation}
Substituting \eqnref{eq:sm_bilocal_c3} into \eqnref{eq:sm_bilocal_harmonics} gives
\begin{equation}
\Phi_{am}\big(\rr_0+C_3(\rr-\rr_0),\rho\big)
=\e{2\pi\ii(j+a-m)/3}\Phi_{am}(\rr,\rho).
\label{eq:sm_pair_harmonic_rotation}
\end{equation}
At the rotation center, \eqnref{eq:sm_pair_harmonic_rotation} reduces to
\begin{equation}
\left[\e{2\pi\ii(j+a-m)/3}-1\right]\Phi_{am}(\rr_0,\rho)=0.
\label{eq:sm_pair_harmonic_at_center}
\end{equation}
For a nonzero $\Phi_{am}(\rr_0,\rho)$, the phase factor must equal unity, which requires
\begin{equation}
m-a\equiv j\pmod3.
\label{eq:sm_pair_center_selection}
\end{equation}

We next consider the spatial phase winding of the local excitonic coherence $\Phi_a(\rr,\mathbf0)$. Setting $\boldsymbol\rho=0$ in \eqnref{eq:sm_bilocal_c3}, the winding $w_a$ of the local order parameter around a counterclockwise loop centered at $\rr_0$ that avoids zeros of $\Phi_a(\rr,\mathbf0)$ obeys
\begin{equation}
w_a\equiv j+a\pmod3.
\label{eq:sm_pair_spatial_winding}
\end{equation}

\begin{figure}[!t]
\centering
\includegraphics[width=\textwidth]{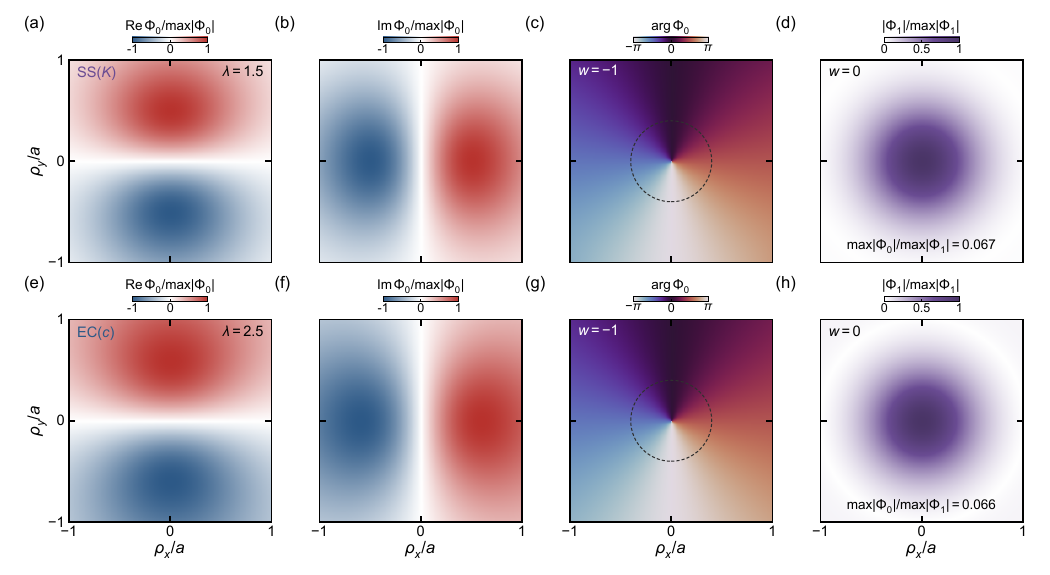}
\caption{Internal structure of the excitonic coherence $\Phi_a(\rr,\boldsymbol\rho)$ [Eq.~\eqref{eq:sm_bilocal}] versus relative displacement $\boldsymbol\rho$ for $a=0$ ($s_e$) and $a=1$ ($p_{-,e}$) at $m_h/m_e=0.5$ and $d/a=0.365$. (a)--(d) SS($K$) at $\lambda=1.5$ and $\nu=0.79$ with $\rr$ at a lattice site. (e)--(h) Uniform EC($c$) at $\lambda=2.5$. In each state, the global gauge sets $\Phi_1(\rr,\mathbf 0)>0$, and components are normalized by their maxima over $|\rho_x|,|\rho_y|\le a$. Dashed circles at $\rho=0.4a$ show the contour for the counterclockwise winding numbers $w$ ($-1$ for $\Phi_0$ and $0$ for $\Phi_1$).}
\label{fig:sm_bilocal_pairing}
\end{figure}

The rotation center must also be specified. Let $j_0$ be the label about a lattice site chosen as the origin, and let $\rr_c$ be another threefold center, so that $(I_2-C_3)\rr_c$ is a lattice translation. Combining \eqnref{eq:sm_bilocal_c3} with the translation law \eqnref{eq:sm_bilocal_bloch} gives the label about $\rr_c$:
\begin{equation}
j_c = j_0+\frac{3}{2\pi}\PP\cdot(I_2-C_3)\rr_c\pmod3.
\label{eq:sm_pair_center_label}
\end{equation}
In \eqnref{eq:sm_pair_center_label}, $I_2$ is the identity acting on planar coordinates. For SS($\Gamma$), \eqnref{eq:sm_pair_center_label} gives the same rotation label at different rotation centers since $\PP=0$. For SS($K$), consider the lower and upper triangle centers, marked by the diamond ($1b$) and square ($1c$) in Fig.~\ref{fig:sm_handedness}(a,b), and denoted by $\rr_-$ and $\rr_+$, respectively:
\begin{equation}
\rr_-=\left(0,-\frac{a_c}{\sqrt3}\right),\quad
\rr_+=\left(0,+\frac{a_c}{\sqrt3}\right).
\label{eq:sm_pair_upper_triangle_center}
\end{equation}
In the lattice convention of the main text, changing the rotation center from the lattice site to these triangle centers introduces the translations $(I_2-C_3)\rr_\pm=\pm\aa_2$.
The condensate quasimomentum satisfies  $\KK\cdot\aa_2=\frac{2\pi}{3}$.
Consequently, \eqnref{eq:sm_pair_center_label} gives the rotation labels $j_\pm$ about the two triangle centers:
\begin{equation}
j_\pm = j_0\pm1\pmod3.
\label{eq:sm_pair_K_triangle_center_labels}
\end{equation}
For the representative SS($K$) state shown in Fig.~\ref{fig:sm_handedness}(a,b), with $j_0=-1$ at the lattice site ($1a$), the rotation labels are therefore $+1$ at the lower triangle center ($1b$) and $0$ at the upper triangle center ($1c$). Through \eqnref{eq:sm_pair_spatial_winding}, these center-dependent labels determine the allowed spatial phase windings of the two orbital components.

\begin{figure}[!t]
\centering
\includegraphics[width=\textwidth]{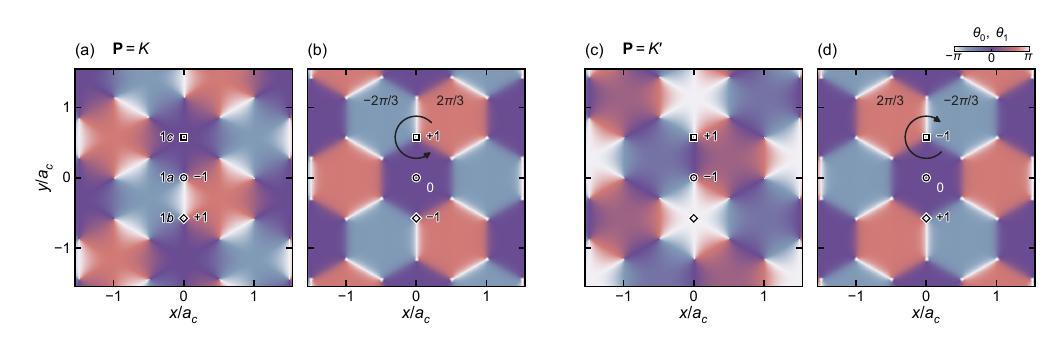}
\caption{Spatial phase patterns of the local excitonic coherence $\Phi_a(\rr,\mathbf 0)$ for the degenerate SS($K$) [(a,b)] and SS($K'$) [(c,d)] states at $\lambda=1.5$, $m_h/m_e=0.5$, $d/a=0.365$, and $\nu=0.79$.
(a,c) Phase $\theta_0$ of $\Phi_0$ ($s_e$). (b,d) Phase $\theta_1$ of $\Phi_1$ ($p_{-,e}$).
The gauge sets $\theta_1=0$ at the central site, and colors fade to white below $3\%$ of each component's maximum amplitude.
Circles, diamonds, and squares mark the $C_{3z}$ centers $1a$, $1b$, and $1c$ with their counterclockwise winding numbers.
In (b,d), site labels give $\theta_1$ on the upper triangle, and the arrow indicates increasing $\theta_1$ around $1c$.}
\label{fig:sm_handedness}
\end{figure}

Each harmonic $\Phi_{am}$ carries a definite internal angular momentum. We label this angular-momentum channel by the integer $\ell$, defined through
\begin{equation}
J_{\rm int}=(m-a)\hbar=\ell\hbar.
\label{eq:sm_pair_internal_channel}
\end{equation}
To quantify its contribution at a lattice site $\rr_0$, we define the normalized weight
\begin{equation}
W_\ell(\rr_0,\rho_{\max})=
\frac{\sum_{a=0}^{1}\int_0^{\rho_{\max}}\rho\,d\rho\,|\Phi_{a,\ell+a}(\rr_0,\rho)|^2}
{\sum_{a=0}^{1}\sum_{m\in\mathbb Z}\int_0^{\rho_{\max}}\rho\,d\rho\,|\Phi_{am}(\rr_0,\rho)|^2}.
\label{eq:sm_bilocal_weights}
\end{equation}
The weights sum to unity over integer $\ell$. At the rotation center, \eqnref{eq:sm_pair_center_selection} restricts nonzero weights to channels satisfying $\ell\equiv j\pmod3$. We use $\rho_{\max}=a_c$ for the results below.

\subsection{Angular momentum and spatial patterns of the EC and SS phases}
\label{sec:sm_pair_assignments}

In this subsection, we focus on the angular momentum and spatial patterns of the condensate phases, EC and SS, in the phase diagram of main-text Fig.~1(c) [Fig.~\ref{fig:sm_phase_atlas}(e)] at fixed $d/a=0.365$, restricting the mass ratio $m_h/m_e$ to regions where a condensate is energetically favored. Within these regions, increasing $\lambda$ gives access to EC($n$), SS($\Gamma$), SS($K$), and the reentrant EC($c$). We characterize their internal structure through the relative-coordinate phase windings of the two orbital components, $\Phi_0$ and $\Phi_1$, associated with the $s_e$ and $p_{-,e}$ electron orbitals, respectively.

The uniform EC($n$) has $j=0$. Its nonzero components $\Phi_0$ and $\Phi_1$ have relative-motion windings $m=0$ and $m=1$, respectively, giving $J_{\rm int}=0$ in both components; at $\lambda=0$, only $\Phi_0$ is present. The reentrant EC($c$) has $j=-1$, with windings $m=-1$ in $\Phi_0$ and $m=0$ in $\Phi_1$, giving $J_{\rm int}=-\hbar$. For a supersolid, $j$ instead specifies the total $C_3$ rotation label about a chosen center. At a lattice site, a $j=0$ SS($\Gamma$) state permits harmonics $m=0\pmod3$ in $\Phi_0$ and $m=1\pmod3$ in $\Phi_1$, containing the harmonics of EC($n$). A $j=-1$ SS($K$) state permits $m=-1\pmod3$ in $\Phi_0$ and $m=0\pmod3$ in $\Phi_1$, containing those of EC($c$). Unlike continuous rotational symmetry in the uniform condensates, $C_3$ symmetry allows additional harmonics differing by multiples of three for the SS phases.

The uniform EC($c$) has total internal angular momentum $J_{\mathrm{int}}=-\hbar$, while the representative SS($K$) has the corresponding $C_3$ rotation label $j=-1\pmod3$ about a lattice site. This correspondence motivates comparing their two orbital components in Fig.~\ref{fig:sm_bilocal_pairing}, which depicts the amplitude and phase distributions of their two orbital components as functions of the relative displacement $\boldsymbol\rho$. Panels (a--d) show $\Phi_0(\mathbf0,\boldsymbol\rho)$ and $\Phi_1(\mathbf0,\boldsymbol\rho)$ for SS($K$) at $\lambda=1.5$ and $\nu=0.79$, with the midpoint fixed at the lattice-site origin; panels (e--h) show $\Phi_0(\boldsymbol\rho)$ and $\Phi_1(\boldsymbol\rho)$ for the uniform EC($c$) at $\lambda=2.5$. Both calculations use $m_h/m_e=0.5$, $r_s=20$, $d/a=0.365$, $D/a=20$, an $18\times18$ momentum mesh, and 37 plane waves. In both states, the phase of $\Phi_0$ winds by $-2\pi$ around $\boldsymbol\rho=0$, whereas $\Phi_1$ has no phase winding. For the uniform EC($c$), these patterns arise from the harmonics $(a,m)=(0,-1)$ and $(1,0)$, respectively, both carrying $J_{\mathrm{int}}=-\hbar$. The representative SS($K$) has additional symmetry-allowed harmonics, but the same two harmonics dominate at the lattice-site midpoint $\rr=\mathbf0$: their weights integrated over $0\leq\rho\leq a_c$ are $2.56\%$ and $97.43\%$, respectively, giving $W_{-1}=99.99\%$. 
Thus the representative supersolid closely retains the internal chiral structure of EC($c$), with most of the local coherence carried by the $p_{-,e}$ component.

Compared with SS($\Gamma$), SS($K$) additionally breaks $C_{2z}$ symmetry. A $C_{2z}$ rotation exchanges the condensate momenta $K$ and $K'$, producing two symmetry-related, degenerate ground states, SS($K$) and SS($K'$). Figure~\ref{fig:sm_handedness} illustrates this additional twofold degeneracy through the spatial phases of $\Phi_a(\rr,\mathbf0)$. The independently obtained self-consistent solutions are related by $C_{2z}$, and their energies agree within $5\times10^{-5}\,\mathrm{mRy}$ per electron--hole pair. 
Their distinction is visible in the three-sublattice phase pattern of $\Phi_1(\rr,\mathbf0)$: the phase winds counterclockwise around the upper triangle center $1c$ for SS($K$) [Fig.~\ref{fig:sm_handedness}(b)] and clockwise for SS($K'$) [Fig.~\ref{fig:sm_handedness}(d)]. The $C_{2z}$ operation interchanges the upper and lower triangle centers $1c$ and $1b$, whose rotation labels in \eqnref{eq:sm_pair_K_triangle_center_labels} impose different spatial winding constraints through \eqnref{eq:sm_pair_spatial_winding}.

Both SS($K$) and SS($K'$) nevertheless retain $j=-1$ about a lattice site. A $C_{2z}$ rotation changes the spatial pattern without reversing the internal angular momentum. Their shared internal chirality is favored by the chiral orbital structure of the $\lambda$-jellium electron band, which already breaks time-reversal symmetry.

\subsection{The SS($\Gamma$) phase}
\label{sec:sm_ssgamma}
\label{sec:sm_pair_pockets}

The SS($\Gamma$) phase can be viewed as a condensate with the pairing symmetry of EC($n$) and additional crystalline order. It retains the lattice-site rotation label $j=0$, while the carrier densities and excitonic coherence become spatially modulated. Its condensate quasimomentum is $\PP=\mathbf0$, so $\Phi_a(\rr,\boldsymbol\rho)$ is periodic in the midpoint $\rr$ under primitive lattice translations [Fig.~\ref{fig:sm_ssgamma_texture}(c)--(h)]. In the phase diagram of Fig.~\ref{fig:sm_phase_atlas}(e), SS($\Gamma$) occurs at $\lambda=0.25$. 
At $m_h/m_e=0.5$ and $d/a=0.365$, Fig.~\ref{fig:sm_ssgamma_texture}(a) shows that the SS($\Gamma$) energy is minimized near $\nu=0.905$, lying $0.265\mRy$ per electron--hole pair below the commensurate dWC and $2.75\mRy$ below the uniform EC($n$). At the same filling, the normal mdWC remains above the uniform EC($n$), demonstrating the importance of excitonic coherence for stabilizing the crystal. Figure~\ref{fig:sm_ssgamma_texture}(b) shows that the relaxed energy increases quadratically under condensate-momentum shifts along either $x$ or $y$. The two curves nearly coincide, yielding an approximately isotropic counterflow stiffness of $0.048\mRy$. Across the sampled SS($\Gamma$) states, the stiffness ranges from $0.001$ to $0.05\mRy$ [Fig.~\ref{fig:sm_phase_atlas}(g)].

Fig.~\ref{fig:sm_ssgamma_texture}(c--h) shows the real-space densities and local orbital coherences of SS($\Gamma$) at $\nu=0.905$. Both carrier densities form a triangular lattice [Fig.~\ref{fig:sm_ssgamma_texture}(c,d)]. The amplitudes in Figs.~\ref{fig:sm_ssgamma_texture}(f,h) show that the $s_e$ component $\Phi_0(\rr,\mathbf0)$ dominates over the $p_{-,e}$ component $\Phi_1(\rr,\mathbf0)$. 
The $s_e$ component $\Phi_0(\rr,\mathbf0)$ has a nearly uniform phase and remains finite throughout the unit cell[Fig.~\ref{fig:sm_ssgamma_texture}(e)], whereas the $p_{-,e}$ component $\Phi_1(\rr,\mathbf0)$ has winding $+1$ at the lattice sites $1a$ and triangle centers $1b$ and $1c$ [Fig.~\ref{fig:sm_ssgamma_texture}(g)]. These windings are consistent with $j=0$: the spatial rotation phase cancels the electron's $p_-$ orbital contribution according to \eqnref{eq:sm_pair_spatial_winding}. Since $\PP=\mathbf0$, all three centers have the same rotation label [\eqnref{eq:sm_pair_center_label}]. The three winding-$+1$ vortices per primitive cell are balanced by three winding-$-1$ antivortices at the inequivalent nearest-neighbor bond midpoints, one of which is marked by a cross in Fig.~\ref{fig:sm_ssgamma_texture}(g). This zero net winding follows from the Poincar\'e--Hopf theorem: the periodic unit cell forms a torus with zero Euler characteristic, so the winding numbers of the isolated zeros of $\Phi_1$ must sum to zero.

Figures~\ref{fig:sm_ssgamma_states}(a--c) compare the quasiparticle spectra of SS($\Gamma$), the commensurate dWC, and the uniform EC($n$), respectively. All three states are gapped. The SS($\Gamma$) gap is $146\mRy$, comparable to the gaps of both the dWC and EC($n$). 
Thus the ground state energy and quasiparticle gap comparisons above establish that this coexistence is favorable among the calculated competing states.

To understand why SS($\Gamma$) forms rather than SS($K$), we compare the vacancy pockets of their underlying normal crystals. Figure~\ref{fig:sm_ssgamma_states}(d) shows the normal mdWC at the SS($\Gamma$) parameters and filling $\nu=0.905$, with excitonic coherence constrained to vanish. Its electron and hole-creation branches cross the chemical potential near the Brillouin-zone corners, producing electron and hole vacancy pockets near $K$ and $K'$ [Fig.~\ref{fig:sm_ssgamma_states}(e)]. An electron vacancy near $K$ can therefore pair with a hole vacancy near $K'=-K$, giving zero total quasimomentum and favoring SS($\Gamma$). At the larger $\lambda$ associated with the representative SS($K$), the electron vacancy pocket instead lies near $\Gamma$, while the hole pockets remain near $K,K'$ [main-text Fig.~4(d,e)]. Pairing these vacancies gives total quasimomentum $K$ or $K'$, favoring SS($K$) or SS($K'$). The different condensate momenta thus follow from the different locations of the electron vacancy pockets.

\begin{figure}[!t]
\centering
\includegraphics[width=\textwidth]{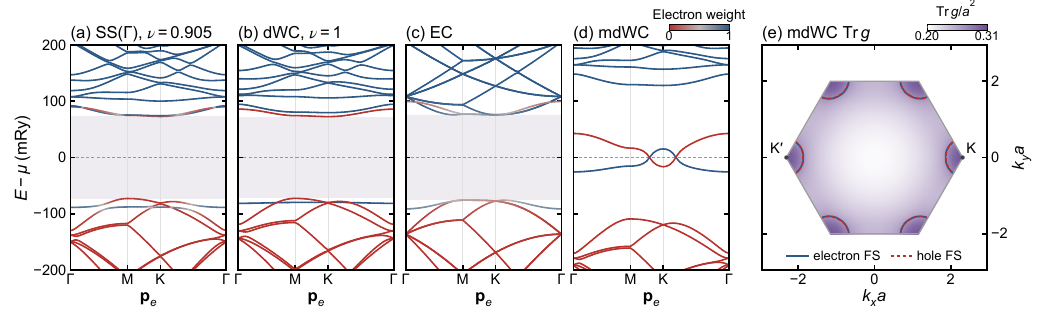}
\caption{Quasiparticle spectra and quantum geometry at the SS($\Gamma$) point ($\lambda=0.25$, $m_h/m_e=0.5$, $d/a=0.365$).
(a)--(c) HFB quasiparticle bands of SS($\Gamma$) ($\nu=0.905$), commensurate dWC ($\nu=1$), and uniform EC($n$), colored by electron weight with gaps shaded.
(d) Bands of the normal metallic dWC (mdWC, $\Phi=0$) at $\nu=0.905$, showing unmixed electron (blue) and hole-creation (red) branches.
(e) Trace of the quantum metric $\mathrm{Tr}\,g$ of the lowest mdWC electron band, overlaid with the electron (solid) and hole (dashed) Fermi surfaces.}
\label{fig:sm_ssgamma_states}
\end{figure}

\begin{figure}[!t]
\centering
\includegraphics[width=\textwidth]{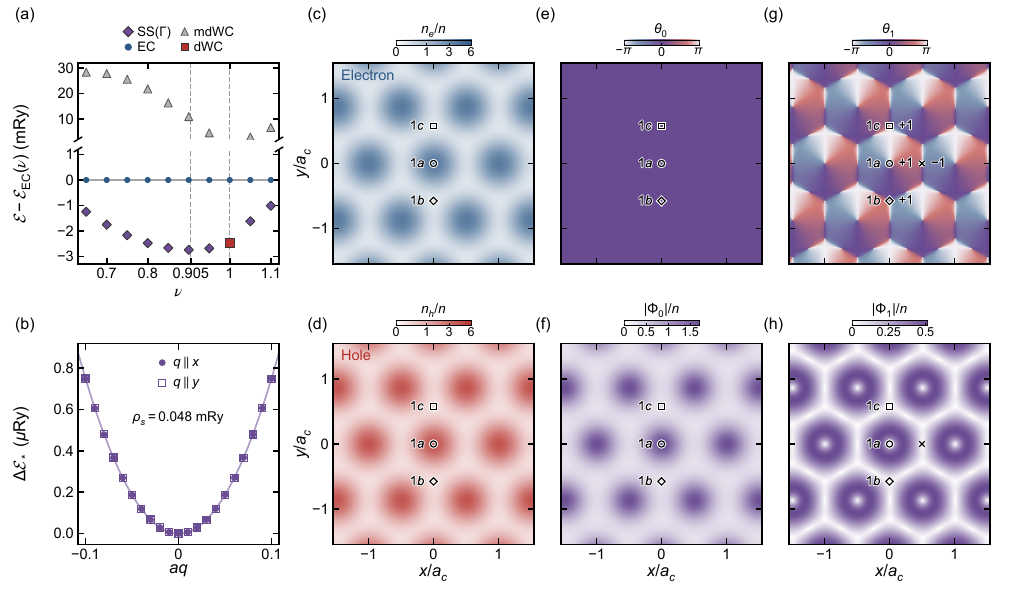}
\caption{Energetics and real-space structure of SS($\Gamma$) at $\lambda=0.25$, $m_h/m_e=0.5$, and $d/a=0.365$.
(a) Energy per pair $\mathcal{E}$ of each phase relative to the EC at the same filling $\nu$ (dashed lines: $\nu=0.905$ and $\nu=1$).
(b) Relaxed twist energy per pair, $\Delta\mathcal{E}_*=[E_*(\qq)-E_*(\mathbf 0)]/N$, for twists $\qq$ along $x$ and $y$ at $\nu=0.905$, with the fit $(\pi/2)\rho_s(aq)^2$.
(c,d) Electron and hole densities at $\nu=0.905$, normalized by the mean density $n$.
(e,g) Phases $\theta_0$ and $\theta_1$ of $\Phi_0$ ($s_e$) and $\Phi_1$ ($p_{-,e}$). The gauge sets $\theta_0=0$ at the central site, and colors fade to white below $3\%$ of each component's maximum amplitude.
(f,h) Magnitudes $|\Phi_0|/n$ and $|\Phi_1|/n$.
Circles, diamonds, and squares mark the $C_{3z}$ centers $1a$, $1b$, and $1c$ with their counterclockwise winding numbers. The cross marks a bond midpoint, where $\Phi_1$ winds by $-1$.}
\label{fig:sm_ssgamma_texture}
\end{figure}
\newpage
\subsection{Quantum geometry of the underlying normal crystals}
\label{sec:sm_pair_geometry}

We compare the quantum geometric property of the normal metallic dipolar Wigner crystals underlying the representative SS($\Gamma$) and SS($K$) states. The quantum metric $g_{ij}$ and Berry curvature $\Omega$ discussed here characterize the lowest electron band of the self-consistent normal crystal, calculated with excitonic coherence constrained to vanish while retaining the interlayer Coulomb interaction. Both states have $m_h/m_e=0.5$ and $d/a=0.365$, with $\lambda=0.25$, $\nu=0.905$ for the SS($\Gamma$) parameters and $\lambda=1.5$, $\nu=0.79$ for the SS($K$) parameters.

At the SS($\Gamma$) parameters, Fig.~\ref{fig:sm_ssgamma_states}(e) shows that the quantum-metric trace $\mathrm{Tr}\,g$ varies weakly across the Brillouin zone, between $0.20a^2$ and $0.30a^2$. It is largest near the electron vacancy pockets at $K,K'$ and smallest at $\Gamma$. The corresponding Berry curvature, shown in Fig.~\ref{fig:sm_numerical_checks}(a), is small throughout the Brillouin zone, with its magnitude below $0.07a^2$. Thus, the corner vacancy pockets coincide with modest maxima of the quantum metric, without a pronounced concentration of Berry curvature.

At the SS($K$) parameters, the electron vacancy pocket instead surrounds $\Gamma$. The quantum metric is sharply peaked inside this pocket [main-text Fig.~4(e)], and Fig.~\ref{fig:sm_numerical_checks}(b) shows that the Berry curvature is concentrated in the same region, reaching approximately $50a^2$ at $\Gamma$. Compared with the normal crystal at the SS($\Gamma$) parameters, this state therefore exhibits a pronounced concentration of both quantum metric and Berry curvature within the electron vacancy pocket. These results complement the main-text discussion by showing that the vacancy states underlying the representative SS($K$) carry the strongest quantum geometry of the lowest electron crystal band.

\subsection{Local stability and numerical convergence}
\label{sec:sm_pair_numerical_tests}

We test the local stability and numerical convergence of the representative SS($K$) state at $\lambda=1.5$, $m_h/m_e=0.5$, $d/a=0.365$, and $\nu=0.79$. Figure~\ref{fig:sm_numerical_checks}(c) shows the lowest eigenvalue $s_{\min}(\bqbar)$ of the TDHFB energy Hessian $\mathcal S(\bqbar)$ [Eq.~\eqref{eq:sm_hessian}] over a $30\times30$ momentum grid, using $N_G=37$ plane waves per layer. At $\Gamma$, the three symmetry modes have zero eigenvalues, while all other eigenvalues are positive. At every sampled finite momentum, $s_{\min}(\bqbar)$ is positive. 
These results establish local stability against the fluctuations resolved by this calculation.

Figure~\ref{fig:sm_numerical_checks}(d) examines the convergence of the energy difference between SS($K$) and the commensurate dWC with respect to the momentum mesh and plane-wave cutoff. With $N_G=37$, SS($K$) lies below the dWC by $0.389$, $0.397$, and $0.400\mRy$ per electron--hole pair for $N\times N$ momentum meshes with $N=18$, $30$, and $60$, respectively. Increasing the plane-wave basis to $N_G=61$ changes this energy difference by less than $0.001\mRy$. The energy advantage of SS($K$) therefore persists under both momentum-mesh and plane-wave refinement.

\begin{figure*}[!t]
\centering
\includegraphics[width=\textwidth]{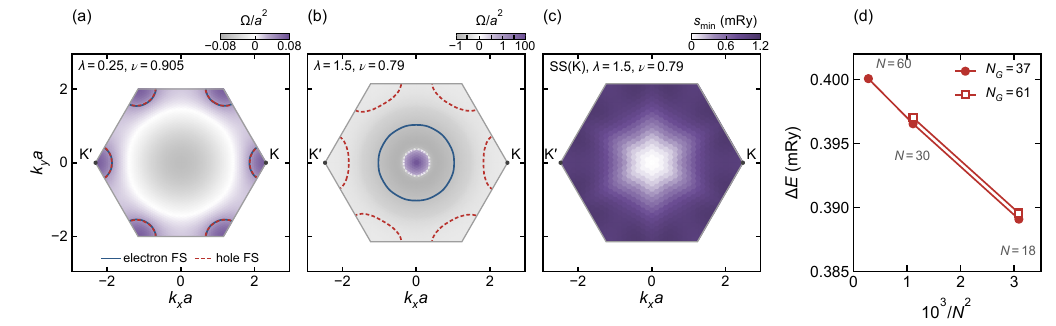}
\caption{Berry curvature, local stability, and numerical convergence at $m_h/m_e=0.5$ and $d/a=0.365$. (a,b) Berry curvature $\Omega$ of the lowest mdWC electron band on a $60\times60$ momentum mesh, overlaid with the electron (solid) and hole (dashed) Fermi surfaces, for (a) $\lambda=0.25$, $\nu=0.905$ (linear scale) and (b) $\lambda=1.5$, $\nu=0.79$ (symmetric logarithmic scale, linear for $|\Omega|<0.1\,a^2$). (c) Lowest eigenvalue $s_{\min}(\bqbar)$ of the TDHFB energy Hessian $\mathcal S(\bqbar)$ [Eq.~\eqref{eq:sm_hessian}] for SS($K$) at $\lambda=1.5$, $\nu=0.79$ ($N=30$, $N_G=37$) across the first Brillouin zone. (d) Energy gain $\Delta E=\mathcal{E}_{\dWC}-\mathcal{E}_{\mathrm{SS}(K)}$ per electron--hole pair versus $1/N^2$ for $N_G=37$ and $61$ at $\lambda=1.5$.}
\label{fig:sm_numerical_checks}
\end{figure*}

\end{document}